\documentclass[11pt]{article}
\pdfoutput=1
\usepackage[T1]{fontenc}
\usepackage{lmodern}
\usepackage[protrusion=true,expansion=true]{microtype}
\usepackage{amsmath,amssymb,amsfonts,amsthm}
\usepackage{subcaption}
\usepackage{graphicx}
\usepackage{setspace}
\usepackage{fullpage}
\usepackage{xspace}
\usepackage{pgfplots}
\usepackage{framed}
\usepackage{thmtools}
\usepackage{thm-restate}
\usepackage{tabu}
\usepackage{fancyhdr}
\usepackage{comment}
\usepackage{booktabs}
\pgfplotsset{compat=1.5}

\usepackage[utf8]{inputenc}
\usepackage[margin=1in]{geometry}
\usepackage{amsmath, amssymb, amsthm}
\usepackage{algorithm}
\usepackage{algpseudocode}
\usepackage{hyperref}
\usepackage[nameinlink,capitalize]{cleveref}
\usepackage{xcolor}

\definecolor{darkred}{RGB}{139, 0, 0} 
\definecolor{darkcerulean}{rgb}{0.03, 0.27, 0.49}
\definecolor{forestgreenweb}{rgb}{0.13, 0.55, 0.13}

\usepackage{hyperref}
\hypersetup{
    colorlinks=true,   
    linkcolor=forestgreenweb, 
    citecolor=darkcerulean, 
    urlcolor=darkcerulean,  
    filecolor=darkcerulean  
}

\newtheorem{theorem}{Theorem}[section]
\newtheorem{lemma}[theorem]{Lemma}

\newtheorem{definition}[theorem]{Definition}
\newtheorem{remark}[theorem]{Remark}

\newcommand{\Var}{\operatorname{Var}}
\newcommand{\eps}{\varepsilon}
\newcommand{\poly}{\operatorname{poly}}
\newcommand{\PPr}[1]{\ensuremath{\mathbf{Pr}\left[#1\right]}}

\newcommand{\Ex}[1]{\ensuremath{\mathbb{E}\left[#1\right]}}

\renewcommand{\O}[1]{\ensuremath{\mathcal{O}\left(#1\right)}}
\newcommand{\tO}[1]{\ensuremath{\tilde{\mathcal{O}}\left(#1\right)}}
\newcommand{\mdef}[1]{#1}

\def \calE    {\mdef{\mathcal{E}}}

\def \calR    {\mdef{\mathcal{R}}}

\def \be    {\mdef{\mathbf{e}}}

\DeclareMathOperator*{\median}{median}

\DeclareMathOperator*{\argmax}{argmax}
\DeclareMathOperator*{\polylog}{polylog}

\newcommand{\samson}[1]{\textcolor{purple}{{\bf (Samson:} {#1}{\bf ) }} \marginpar{\tiny\bf
             \begin{minipage}[t]{0.5in}
               \raggedright S:
            \end{minipage}}}

\fancypagestyle{pg}
{
\lhead{}
\rhead{}
\cfoot{--\ \thepage\ --}

}

\AtBeginDocument{%
  \DeclareFontShape{T1}{lmr}{m}{scit}{<->ssub*lmr/m/scsl}{}%
}

\providecommand{\email}[1]{\href{mailto:#1}{\nolinkurl{#1}\xspace}}
\usepackage{tikz}
\usetikzlibrary{arrows.meta,positioning}
\providecommand{\calR}{\mathcal{R}}

\title{Tight Bounds for Distributed Norm Estimation}
\author{
David P. Woodruff\thanks{Carnegie Mellon University and Google Research. E-mail: \email{dwoodruf@andrew.cmu.edu}. 
David P. Woodruff is supported in part by Office of Naval Research award number N000142112647 and a Simons Investigator Award.}
\and
Shenghao Xie\thanks{Carnegie Mellon University. E-mail: \email{shenghax@andrew.cmu.edu}. Shenghao Xie is supported in part by Office of Naval Research award number N000142112647 and a Simons Investigator Award.}
\and
Samson Zhou\thanks{Texas A\&M University. E-mail: \email{samsonzhou@gmail.com}. 
Samson Zhou is supported in part by NSF CCF-2335411.}
}
\date{\today}

\begin{document}

\maketitle

\begin{abstract}
We study distributed norm estimation, where the goal is to output a $(1+\varepsilon)$-approximation to the $L_p$ norm of a dataset distributed across $k$ servers. Prior work has settled the communication complexity of the problem in the number $k$ of servers and the accuracy parameter $\varepsilon$ for $p=1$ and for $p\ge2$: for $p=1$, Huang, Yi, and Zhang [PODS 2012] gave matching upper and lower bounds of $\tilde{\Theta}(k+\sqrt{k}/\varepsilon)$ communication; for $p>1$, Woodruff and Zhang [STOC 2012] established a lower bound of $\Omega(k+k^{p-1}/\varepsilon^2)$, which was recently matched by Esfandiari, Kacham, Mirrokni, Woodruff, and Zhong [STOC 2024] and later extended to the distributed monitoring setting by Huang, Xiong, Zhu, and Wei [STOC 2025], but only for $p\ge2$. The regime $p\in(1,2)$ has nevertheless remained unresolved, where the best known protocols use $\tilde{\mathcal{O}}(k+k^{p-1}/\varepsilon^{10p^2/(p-1)})$ communication, due to Woodruff and Zhang, and $\tilde{\mathcal{O}}(k^p/\varepsilon^2)$, due to Kannan, Vempala, and Woodruff [COLT 2014]. We close this gap by giving a near-optimal distributed protocol with $\tilde{\mathcal{O}}(k+k^{p-1}/\varepsilon^2)$ communication, matching the lower bound by Woodruff and Zhang. Together with the previous results, this resolves the communication complexity of estimating every $L_p$ norm in the distributed model.

We then extend our techniques to achieve protocols for norm estimation that use (1) $\tilde{\mathcal{O}}(k+k^{p-1}/\varepsilon^2)$ communication in the distributed monitoring model and (2) $\tilde{\mathcal{O}}(k/\varepsilon+k^{p-1}/\varepsilon^2)$ communication in the adversarially robust distributed monitoring model, the latter being the first nontrivial robust protocol in this regime. At the heart of our approach is a novel telescoping approach that iteratively performs bias reduction, which may be of independent interest.
\end{abstract}

\section{Introduction}
\label{sec:introduction}

The \emph{distributed model of computation} has become a central model for large-scale data analysis, as modern applications often require data to be collected and stored across multiple machines.
A standard formulation is the coordinator model, where there are $k$ servers and a central coordinator, with a two-way communication channel connecting the coordinator and every server.
Each server $j\in[k]$ holds a non-negative frequency vector $f(j)\in\mathbb{R}^n$, and the goal of the coordinator is to aggregate information from the servers to compute or approximate a statistic of the global vector $f = \sum_{j\in[k]} f(j)$. 
We focus on minimizing the total communication over the network, measured in bits, since it is often the main bottleneck in such systems, e.g., due to power constraints in sensor networks \cite{EstrinGHK99, juang2002energy, madden2005tinydb} or bandwidth constraints in distributed systems \cite{ribeiro2006bandwidth, ribeiro2006bandwidth2}. 
Motivated by the increasing prevalence of distributed systems, this static model and its continuous variant, the \emph{distributed monitoring model}, in which each server instead receives its vector through a stream of updates and the coordinator must report the statistic at all times, have received significant study \cite{DilmanR02, BabcockO03, CormodeGMR05, KeralapuraCR06, ArackaparambilBC09, CormodeMY11, TirthapuraW11, CormodeMYZ12, HuangYZ12, WoodruffZ12, YiZ13, ChenZ17, WuGZ20, EsfandiariKMWZ24, HuangXZW25, Lin0W0Z26}.

\paragraph{$L_p$ norm estimation.}
In this paper, we focus on estimating the $L_p$ norm of the global vector, where the goal is to output a $(1+\eps)$-approximation to $\|f\|_p=\left(\sum_{i=1}^{n}f_i^p\right)^{1/p}$. 
The problem is central in sublinear algorithms and has a wide range of applications: for $p\in(1,2)$, it has been used in computer networking to identify port-scanning attacks through entropy estimation \cite{LakhinaCD05, XuZB05, HarveyNO08, WoodruffZ21b} and to measure the entropy of origin-destination flows \cite{ZhaoLOSWX07}; for $p=1$, it has been used in network traffic monitoring \cite{FeigenbaumKSV02} and low-rank approximation and linear regression \cite{FeldmanMSW10}; and for $p=2$, it has been used to estimate join and self-join sizes \cite{AlonGMS02} and to detect network anomalies \cite{KrishnamurthySZC03, ThorupZ04}. 
$L_p$ norm estimation is closely related to the frequency moment estimation problem, where the goal is to estimate $\|f\|_p^p$, since for constant $p>0$ a $(1+\eps)$-approximation to either quantity yields one for the other after an appropriate rescaling of $\eps$.
Thus, beginning with the seminal work of \cite{AlonMS99}, a rich body of literature has studied $L_p$ norm estimation in various sublinear models, e.g., \cite{Indyk00, ChakrabartiKS03, Bar-YossefJKS04, Woodruff04, IndykW05, Li08, KaneNW10, KaneNPW11, AndoniKO11, CormodeMY11, WoodruffZ12, KannanVW14, BlasiokDN17, WoodruffZ21a, WoodruffZ21b, EsfandiariKMWZ24, JayaramWZ24, HuangXZW25, Lin0W0Z26}.

For the distributed setting, \cite{CormodeMY11} initiated the study of $L_p$ norm estimation, presenting a protocol that uses $\tO{\frac{n^{1-2/p}\poly(k)}{\poly(\eps)}}$ total communication for $p\ge2$ ($\tO{\cdot}$ hides the $\polylog\left(\frac{nk}{\eps}\right)$ factors), as well as $\tO{\frac{k^2}{\poly(\eps)}}$ for $p=2$. 
These bounds were subsequently improved by \cite{WoodruffZ12} to $\tO{k+\frac{k^{p-1}}{\eps^{\O{p}}}}$, showing in particular that no polynomial dependence on $n$ is necessary, in contrast to the space required in the streaming model \cite{ChakrabartiKS03}.
Unfortunately, the $\frac{1}{\eps^{\O{p}}}$ dependence here is rather large, to the effect of $\frac{1}{\eps^{10p^2/(p-1)}}$.
In the same work, \cite{WoodruffZ12} also gave a lower bound of $\Omega\left(k+\frac{k^{p-1}}{\eps^2}\right)$ communication for all $p>1$, which applies to the static coordinator model and therefore to distributed monitoring as well.
Toward bridging this gap for $p\in(1,2]$, \cite{KannanVW14} gave a protocol using $\tO{\frac{k^p}{\eps^2}}$ communication, which is optimal in $\eps$ but suboptimal in its dependence on the number $k$ of servers.
Therefore, the best known upper bound for $p\in(1,2)$ is polynomially far from the lower bound in its dependence on either $\eps$ or $k$.

On the other hand, for every $p\ge2$, the problem is settled: \cite{EsfandiariKMWZ24} gave a static protocol using $\tO{\frac{k^{p-1}}{\eps^2}}$ communication, matching the lower bound of \cite{WoodruffZ12} up to polylogarithmic factors, and follow-up work \cite{HuangXZW25,Lin0W0Z26} obtained near-optimal protocols for continuous monitoring and for the adversarially robust setting at the same cost. 
Moreover, at $p=1$, the moment is additive across the servers, so the problem reduces to distributed count tracking, which can be solved in the distributed monitoring model using $\tO{k+\frac{\sqrt{k}}{\eps}}$ communication \cite{HuangYZ12}, and which admits adversarially robust protocols at essentially the same cost \cite{XiongZH23, CohenSS25,Lin0W0Z26}.
This bound is also tight up to polylogarithmic factors \cite{HuangYZ12}.
Given this progress at $p\ge2$ and at $p=1$, settling the remaining range $1<p<2$ is of particular importance, as this would complete the picture for estimating \emph{every} $L_p$ norm in the distributed setting.
Thus a natural question is:
\begin{center}
What is the communication complexity of $F_p$ moment and $L_p$ norm estimation for $1<p<2$ in the coordinator model? In particular, what are the dependencies across both the number $k$ of servers and the accuracy parameter $\eps$?
\end{center}

\subsection{Our Contributions}
\label{sec:our:contri}
We resolve this question by giving static and continuous distributed algorithms for $1<p<2$ that match the lower bound in \cite{WoodruffZ12} up to polylogarithmic factors, as well as the first nontrivial adversarially robust protocol in this range. 
Our first result concerns the static coordinator model.

\begin{theorem}[Informal version of \Cref{thm:main_static}]
\label{thm:informal-static}
Let $1<p<2$ and $0<\eps<1$.
In the static distributed model, there is an algorithm that outputs a $(1+\eps)$-approximation to the $L_p$ norm with probability at least $\frac23$, using expected communication $\tO{k+\frac{k^{p-1}}{\eps^2}}$.
\end{theorem}
\Cref{thm:informal-static} matches the lower bound of \cite{WoodruffZ12} up to polylogarithmic factors, and improves on both previous bounds simultaneously, i.e., improving the $\frac{1}{\eps^{10p^2/(p-1)}}$ dependence of \cite{WoodruffZ12} and the extra factor of $k$ in \cite{KannanVW14}. 
More importantly, together with the results at $p=1$ and $p\ge2$ discussed above, the communication complexity of $L_p$ norm estimation, is now determined in both $k$ and $\eps$ up to polylogarithmic factors, essentially resolving the line of study originally initiated by \cite{CormodeMY11}. 
Specifically, our result shows that this problem requires $\widetilde{\Theta}\left(k+\frac{k^{p-1}}{\eps^2}\right)$ bits of communication for $p>1$.

We stress that our bound does not follow from adapting the protocols for $p\ge2$, which contact all $k$ servers in each of the $\Theta(\frac{1}{\eps^2})$ instances of estimators they maintain, at a cost of $\frac{k}{\eps^2}$ that is affordable only when $p \ge 2$.
In the range $1<p<2$, our estimator suffers from a prohibitive, constant-fractional bias due to the limited communication budget.
Our main technical contribution is a bias-reduction framework that removes this bias gradually while retaining the desired communication, by running the oracle at a geometric sequence of accuracies and estimating only the successive differences.
We believe this framework is of independent interest since estimation bias is a common obstacle in designing sublinear streaming and distributed algorithms.
As evidence, it also yields a simple and space-efficient streaming algorithm for $L_p$ norm estimation with $p>2$, which we describe in \Cref{app:streaming_bias_reduction}.

Our second result achieves a near-optimal protocol for the $L_p$ norm estimation problem in the distributed monitoring model, in which the global frequency vector is induced by a length $m=\poly(n)$ insertion-only distributed stream, i.e., an update $(i,j)$ arrives at each time and increases the local coordinate $i$ on server $j$ by $1$, and the algorithm must output an accurate estimate at all times.

\begin{theorem}[Informal version of \Cref{thm:main_continuous}]
\label{thm:informal-monitoring}
Let $1<p<2$ and $0<\eps<1$.
In the distributed monitoring model, there is an algorithm that outputs a $(1+\eps)$-approximation to the $L_p$ norm at all times with probability at least $\frac23$, using expected communication $\tO{k+\frac{k^{p-1}}{\eps^2}}$.
\end{theorem}


The distributed monitoring model is at least as hard as the static coordinator model, since a protocol that maintains an estimate at all times can in particular be run on a stream that presents each server's vector in full and then queried once at the end.
Therefore, the $\Omega\left(k+\frac{k^{p-1}}{\eps^2}\right)$ lower bound of \cite{WoodruffZ12} also applies here, and \Cref{thm:informal-monitoring} is optimal up to polylogarithmic factors, meaning that continuously maintaining the norm is not harder than estimating it once in terms of the dependence on $k$ and $\frac{1}{\eps}$. 
Notably, we also close the gap for $F_p$ moment and $L_p$ norm estimation in the distributed monitoring model, implying $\widetilde{\Theta}\left(k+\frac{k^{p-1}}{\eps^2}\right)$ bits of communication for all $p>1$.
We summarize our main results and the best previous results in \Cref{fig:bounds}.

\begin{figure}[!htb]
\centering
\renewcommand{\arraystretch}{1.6}
\begin{tabular}{|c|c|c|c|}
\hline
\textbf{Range of $p$} & \textbf{Communication} & \textbf{Reference} & \textbf{Remark}\\
\hline\hline
$p>1$ & $\Omega\left(k+\frac{k^{p-1}}{\eps^2}\right)$ & \cite{WoodruffZ12} & Lower bound\\
\hline
\hline
$1<p\le2$ & $\min\left\{\tO{k+\frac{k^{p-1}}{\eps^{10p^2/(p-1)}}},\tO{\frac{k^p}{\eps^2}}\right\}$ & \cite{WoodruffZ12,KannanVW14} & Prior upper bound\\
\hline
$p\ge2$ & $\tO{\frac{k^{p-1}}{\eps^2}}$ & \cite{EsfandiariKMWZ24,HuangXZW25} & Prior upper bound\\
\hline
$1<p<2$ & $\tO{k+\frac{k^{p-1}}{\eps^2}}$ & \Cref{thm:informal-monitoring} & \textbf{Our upper bound}\\
\hline
\end{tabular}
\caption{Communication bounds for $(1+\eps)$-approximation of the $L_p$ norm with $p>1$ in the distributed monitoring model.
We write $\tO{\cdot}$ to suppress $\polylog\left(\frac{nk}{\eps}\right)$ factors.}
\label{fig:bounds}
\end{figure}

\paragraph{Adversarial robustness.}
The preceding distributed monitoring result assumes that the stream is fixed in advance, independently of the algorithm's internal randomness.
However, recent work observed that this assumption fails in many applications, where future updates may depend on the past outputs, for instance, an attacker probing a traffic monitor, a query optimizer whose future queries depend on earlier algorithmic estimates, or a data-collection pipeline that repeatedly reacts to a dataset.
The probabilistic guarantee of a non-robust algorithm is no longer valid under these scenarios, as the data source might learn the internal random numbers and fail the algorithm.
Accordingly, \cite{BenEliezerJWY20} introduced the adversarially robust streaming model, which has since garnered a significant amount of attention \cite{AvdiukhinMYZ19, Ben-EliezerY20, HassidimKMMS20, AlonBDMNY21, BravermanHMSSZ21, KaplanMNS21, WoodruffZ21b, AjtaiBJSSWZ22, BeimelKMNSS22, Ben-EliezerEO22, Ben-EliezerJWY22, ChakrabartiGS22, AssadiCGS23, AttiasCSS23, CherapanamjeriS23, DinurSWZ23, GribelyukLWYZ24, WoodruffZ24, GribelyukLWYZ25, AndoniHKO25, gribelyuk2026adversarialb, gribelyuk2026adversarial, cohen2026adaptive}. 
We refer the reader to \cite{woodruff2026adversarial} for a detailed summary.
In particular, \cite{XiongZH23,CohenSS25,Lin0W0Z26} studied adversarial robustness in the distributed monitoring setting.
Here the input is generated by an adaptive source that interacts with the algorithm over the course of the stream: at each time step, the source selects a coordinate and a server to update, the algorithm processes this update and reports its current estimate, and finally, the source observes that estimate before choosing the next update, so it may use this information when defining the next input.
The algorithm must therefore be correct at all times against the adaptive data source.

As observed in \cite{XiongZH23}, the adaptiveness breaks the existing analysis of many randomized distributed monitoring protocols, and hence a new estimation framework is needed to obtain an adversarially robust result. 
In this work, we obtain the first nontrivial adversarially robust distributed monitoring algorithm for $L_p$ norm estimation for $1<p<2$, as stated below:

\begin{theorem}[Informal version of \Cref{thm:robust_fp}]
\label{thm:informal-robust}
Let $1<p<2$ and $0<\eps<1$.
In the adversarially robust distributed monitoring model, there is an algorithm that outputs a $(1+\eps)$-approximation to the $L_p$ norm at all times with probability at least $\frac23$, using expected communication $\tO{\frac{k}{\eps}+\frac{k^{p-1}}{\eps^2}}$.
\end{theorem}

Note that an algorithm that works for adversarially robust settings automatically extends to non-robust settings, so the $\Omega\left(k+\frac{k^{p-1}}{\eps^2}\right)$ lower bound of \cite{WoodruffZ12} also applies for adversarially robust settings, and \Cref{thm:informal-robust} is tight in the $\frac{k^{p-1}}{\eps^2}$ term.
For comparison, the sketch-switching approach of \cite{BenEliezerJWY20, Lin0W0Z26} maintains $\Theta\left(\frac1\eps\right)$ independent copies of an oblivious protocol, and would therefore give a robust protocol with communication $\tO{\frac{k}{\eps}+\frac{k^{p-1}}{\eps^3}}$, which is suboptimal in the dependence on $\frac{1}{\eps}$.

The additional $\frac{k}{\eps}$ term is inherited from the structure of the difference-estimator framework \cite{WoodruffZ21b,Lin0W0Z26} that we use in our construction.
The framework partitions the stream into blocks with geometrically decreasing sizes and runs a separate difference estimator on each, so that a block over which the moment changes only slightly may be estimated with a correspondingly coarse accuracy.
As no efficient $F_p$ difference estimator was known for $1<p<2$, we give a novel construction based on the max-stability of exponential random variables.
Applying the same bias-reduction framework as in \Cref{thm:informal-static} then yields the optimal $\frac{k^{p-1}}{\eps^2}$ term, which demonstrates the framework's generality.
In \Cref{app:base_difference_lower_bound}, we show that even a base-level difference estimator, which is allowed the coarsest (constant-factor) accuracy, still requires $\Omega(k)$ communication.
Since the framework creates $\Theta(\frac1\eps)$ such instances per round, the $\frac{k}{\eps}$ term seems unavoidable for any algorithm that instantiates the framework in a black-box manner, and removing it would require a new approach, e.g., one that shares state across blocks rather than treating each difference estimator separately, or an entirely new framework.
We consider this an important future direction.

\subsection{Technical Overview}
In this section, we describe the high-level intuition for our algorithm, highlighting our technical novelties, as well as a number of connections that may be of independent interest. 

\subsubsection{Static Algorithm}
\label{sec:static_technical_overview}
We first introduce the core subroutines in our static distributed algorithm. 
Recall that in this model, each server obtains a fixed frequency vector $f(j)$, and the goal is to estimate the $L_p$ norm $\|f\|_p$ (denoted as $F$ below) of the sum vector $f = \sum_{j\in[k]} f(j)$.

\paragraph{Embedding $L_p$ to $L_\infty$.}
We first recall the exponential scaling method to reduce $L_p$ norm estimation to the task of finding the maximum coordinate, which is common in streaming and distributed algorithms for $L_p$ norm estimation and $L_p$ sampling \cite{AndoniKO11,Andoni17,JayaramW18, EsfandiariKMWZ24,WoodruffXZ25,Lin0W0Z26}.
Formally, let $f=[f_1,f_2,\ldots,f_n]$. 
We scale each coordinate by an independent (standard) exponential random variable $\be_i$, i.e., $g_i = \frac{f_i}{\be_i^{1/p}}$ for each $i \in [n]$.
Due to the max-stability property of exponential random variables, $X := \max_i g_i$ is equal in distribution to $\frac{F}{E^{1/p}}$, where $E$ is another exponential variable independent of $\be_1, \ldots, \be_n$. 
This relates the $L_p$ norm of $f$ to the $L_\infty$ norm of $g$, so it is natural to use $X$ as an estimator of $F$.
However, the variance of $X$ is hard to control, as the expectation of $\frac{1}{E^{2/p}}$ is unbounded for $1<p<2$.
Instead, previous works~\cite{Li08,WoodruffZ21b,Lin0W0Z26} have observed that both the expectation and the variance of $\frac{1}{E^{1/3p}}$ are finite, which suggests taking a geometric mean over three independent exponential scalings. 
For example, if $Y$ is defined to be the proper constant scaling of $\sqrt[3]{X_1 X_2 X_3}$, then it can be shown that $Y$ is an unbiased estimator of $F$ with variance $\O{F^2}$.
Thus, averaging $\O{\frac{1}{\eps^2}}$ independent estimators $Y$ gives a $(1 + \eps)$-approximation to $F$. 

It remains to accurately compute $Y$ with small communication, which is non-trivial as each $g_i$ is distributed across $k$ servers. 
A natural approach is to identify the heavy coordinates of $g$, which is a distributed $L_p$-heavy-hitter task. 
For instance, one can use an approximate-max oracle with the following guarantee: given an accuracy parameter $\alpha\in(0,1)$, it returns an unbiased estimate of every coordinate of $g$ with variance $\O{\alpha^2(g^*)^2}$, where $g^*=\max_i g_i$, using $\tO{\frac{k^{p-1}}{\alpha^2}}$ bits of communication. 
Such an oracle estimates the max $g^*$ at accuracy $\alpha$ and can be built by an $L_1$-of-$L_p$ sampling procedure, whose description we defer to \Cref{sec:static}. 
Unfortunately, due to the variance in the estimates, this only produces a set of size $\polylog(n)$ candidates that can be the maximum, and querying each of the $k$ servers for the exact value of these coordinates across all $\O{\frac{1}{\eps^2}}$ instances would require a prohibitive $\frac{k}{\eps^2}$ communication. 
In fact, this is one of our main challenges for $L_p$ norm estimation, as we cannot afford $k$ communication for every one of the $\Theta(\frac{1}{\eps^2})$ instances.

\paragraph{Accurate oracles leave no budget for variance reduction.}
Rather than querying $k$ servers to obtain the exact value of $Y$, a natural first attempt would be to estimate each coordinate with a small error. 
Indeed, recall that the approximate-max oracle approximates each coordinate in $g$ up to an additive error $\alpha g^*$.  
Thus, one could try taking $\Theta(\frac{1}{\eps^2})$ independent instances of $Y$ and estimate every maximum to accuracy $\alpha = \Theta(\eps)$, making the approximation error negligible. 
However, a single $\eps$-accurate algorithm already costs $\tO{\frac{k^{p-1}}{\eps^2}}$ communication, and so repeating it $\Theta(\frac{1}{\eps^2})$ times gives a prohibitive $\frac{1}{\eps^4}$ dependence. 
On the contrary, if we insist on communication proportional to $\frac{1}{\eps^2}$ and run only a constant number of independent instances, then the approximation error is indeed negligible, but the intrinsic variance $\O{F^2}$ of the geometric mean estimator $Y$, coming from the random exponential scaling, is too large.

\paragraph{Coarse oracles introduce a large bias.}
To ensure a small variance using our target communication, one could consider taking $\Theta(\frac{1}{\eps^2})$ independent instances, and instead of identifying the maximum coordinate, simply estimate its value up to accuracy $\alpha=\Theta(1)$. 
Indeed, if we were able to achieve an unbiased estimate to each maximum $g^*$ with variance roughly $(g^*)^2$, we could still simply take the average of $\O{\frac{1}{\eps^2}}$ independent instances to estimate $F$. 
However, for a fixed vector $g$, the values of the largest coordinate and the second largest coordinate could be arbitrarily close to each other, so an algorithm with additive error $\Theta(1)\cdot g^*$ could not distinguish them. 
Note that although the first max of $g$ gives an unbiased estimator to $F$, if the algorithm erroneously instead produces an unbiased estimate to the second max, the resulting quantity used as an estimate to the max could have bias as large as $\O{F}$ for each instance. 
Then even if we reduce the variance to $\O{\eps^2(g^*)^2}\approx\O{\eps^2F^2}$ by averaging across $\Theta(\frac{1}{\eps^2})$ instances, we still suffer from the $\Omega(F)$ bias due to misclassification, failing to give a $(1+\eps)$-estimation. 
Finally, one might wonder if we could identify instances when misclassification occurs and adaptively call an algorithm with a finer accuracy if the gap is small. 
However, it takes $k$ communication to broadcast the new accuracy to all servers, so it is unclear how this can be implemented efficiently across the $\Theta(\frac{1}{\eps^2})$ instances.

\paragraph{Bias-variance trade-off suggests correcting the bias.}
The two attempts above are the two extremes of the bias-variance trade-off: an $\eps$-accurate oracle has a negligible bias, but consumes the entire communication budget in one instance and thus leaves no room for variance reduction, while a constant-accuracy oracle is cheap enough to repeat $\Theta(\frac{1}{\eps^2})$ times, reducing the variance to $\O{\eps^2F^2}$, but its misclassification of the maximum leaves a bias of $\O{F}$.
Note that it is difficult to reduce the variance in the first approach since a single instance already requires expensive communication.
On the other hand, if we can correct the bias to within a negligible scale without blowing up the communication, then the variance is in fact no longer the obstruction for the second approach.

In particular, suppose that we knew the value of the bias term, then we could simply subtract it from the average of the $\frac{1}{\eps^2}$ instances, and the resulting estimator would be unbiased while retaining the variance $\O{\eps^2F^2}$, giving a $(1+\eps)$-approximation.
Therefore, it suffices to estimate the bias, rather than to estimate the maximum of every instance accurately.
Computing the bias directly is difficult, since it depends on the misclassification pattern of the oracle over randomness in the exponential scaling.
Instead, it suffices to construct another group of estimators whose average has the same expectation, and then subtract that average.
Here we need to be careful, since subtracting a random quantity introduces a new variance term, which must also be $\O{\eps^2F^2}$.

\paragraph{Coupling two accuracy levels.}
Now, we take two accuracies $\beta<\alpha$ and consider the difference $Y_\beta-Y_\alpha$ of the two approximate-max oracle outputs, whose biases are $b_\beta$ and $b_\alpha$, respectively.
As this difference has expectation $b_\beta-b_\alpha$, adding this difference to the estimate at accuracy $\alpha$ replaces the bias at accuracy $\alpha$ by the bias at accuracy $\beta$.
If $\beta=\Theta(\eps)$, the remaining bias is $\O{\eps F}$, as desired.

The key observation is that we should run the two oracles on the \emph{same} exponential scaling $\be$.
If the two oracles were run on independent scalings $\be$ and $\be'$, they would be approximating two different numbers $Y(\be)$ and $Y(\be')$, and the difference of these two independent exponential scalings alone already has variance $\O{F^2}$.
The variance of the correction would then be $\O{F^2}$ regardless of the accuracies $\alpha$ and $\beta$, and averaging it down would again need $\Theta(\frac{1}{\eps^2})$ instances, which is prohibitive as we eventually want $\beta$ to be $\Theta(\eps)$, requiring $\frac{k^{p-1}}{\eps^2}$ bits of communication for each instance.
By contrast, once $\be$ is fixed, both oracles are approximating the same value $Y(\be)$, the finer one to within error $\O{\beta F}$ and the coarser one to within $\O{\alpha F}$.
Thus, the randomness in the exponential in the two oracles cancels out by taking the difference, and the scale of their difference is therefore only $\O{\alpha F}$ by triangle inequality, so the correction only has variance $\O{\alpha^2F^2}$ due to the randomness in $L_1$-of-$F$ sampling, which is small when choosing $\alpha$ wisely.

We stress that the correction estimator is obtained from fresh implementations of the approximate-max oracle at the coupled accuracy levels, and that we never inspect the original $\Theta(\frac{1}{\eps^2})$ instances to locate the ones whose first and second maxima are close.
This is what allows us to avoid the $k$ communication needed to broadcast a finer accuracy to all servers.

\paragraph{Reducing the bias gradually via telescoping.}
Given this tool, one may try to correct the whole bias in one step, i.e., we first run $\frac{1}{\eps^2}$ instances of the approximate-max oracle with base accuracy $\alpha_0=\Theta(1)$, and then run the above bias estimator by coupling the constant accuracy $\alpha_0$ with the target accuracy $\Theta(\eps)$.
This indeed replaces the $\O{F}$ bias by an $\O{\eps F}$ bias, but the variance of the correction is too large.
Although both oracles approximate the same value $Y(\be)$, the coarse one incurs a $\Theta(F)$ error in the worst case, so by our above discussion, the difference still has variance $\O{F^2}$, and estimating the bias up to an additive error $\O{\eps F}$ requires $\Theta(\frac{1}{\eps^2})$ independent pairs.
Moreover, the subtraction is one-to-one, in the sense that each constant-accuracy oracle must be paired with an $\eps$-accurate oracle on the same exponential scaling.
Thus, we are forced to make $\Theta(\frac{1}{\eps^2})$ calls to the $\eps$-accurate oracle, and the communication is again $\tO{\frac{k^{p-1}}{\eps^4}}$.

The way around this obstruction is to avoid correcting the entire bias in one step.
Instead, we set a geometric sequence of accuracies $\alpha_\ell=2^{-\ell}\alpha_0$ for $\ell\in\{0,1,\ldots,L\}$, where $\alpha_L=\Theta(\eps)$ and $L=\O{\log\frac{1}{\eps}}$, and for each $\ell\ge1$ we couple the two neighboring accuracies $\alpha_{\ell-1}$ and $\alpha_\ell$ on a shared exponential scaling.
The reason this helps is that a correction between neighboring accuracies reduces the bias while retaining a tolerable variance.
On the one hand, the level-$\ell$ correction replaces the bias $b_{\alpha_{\ell-1}}$ by the bias $b_{\alpha_\ell}$, and since $\alpha_\ell=\frac{\alpha_{\ell-1}}{2}$, the remaining bias shrinks by half in each step, so that after $L$ steps only the bias of a $\Theta(\eps)$-accurate oracle is left.
On the other hand, both oracles in the level-$\ell$ pair now approximate $Y(\be)$ to within $\O{\alpha_{\ell-1}F}$, so the variance is only $\O{\alpha_{\ell-1}^2F^2}$, which shrinks as the levels get finer.

Formally, we draw $M_0$ independent instances at accuracy $\alpha_0$, returning estimates $Y^{(1)}_{\alpha_0},\ldots,Y^{(M_0)}_{\alpha_0}$.
For each level $\ell\in[L]$, we draw $M_\ell$ independent exponential triples $\be^{(\ell,1)},\ldots,\be^{(\ell,M_\ell)}$ and run both oracles on each of them, returning estimates $Y_{\alpha_\ell}^{(\ell,s)}-Y_{\alpha_{\ell-1}}^{(\ell,s)}$.
Then, the overall estimator is defined as:
\[
\hat{Y}=\frac{1}{M_0}\sum_{s=1}^{M_0}Y^{(s)}_{\alpha_0}
+\sum_{\ell=1}^{L}\frac{1}{M_\ell}\sum_{s=1}^{M_\ell}
\left(Y_{\alpha_\ell}^{(\ell,s)}-Y_{\alpha_{\ell-1}}^{(\ell,s)}\right),
\]
where within each pair the fine and the coarse oracles share the same exponential triple, and different pairs use independent triples and independent $L_1$-of-$L_p$ sampling randomness.
The expectations then telescope, i.e.,
\[
\Ex{\hat{Y}}=F + b_{\alpha_0}+\sum_{\ell=1}^{L}\left(b_{\alpha_\ell}-b_{\alpha_{\ell-1}}\right)=F + b_{\alpha_L},
\]
so the bias of $\hat{Y}$ is $b_{\alpha_L}=\O{\eps F}$, that of the finest oracle alone, even though we call the finest oracle only $M_L$ times, which is set to be $\tO{1}$ later.

It remains to choose the number of instances in each level so that the corrections stay within our variance and communication budgets.
Since one pair at level $\ell$ has variance $\O{\alpha_{\ell-1}^2F^2}$, taking $M_\ell=\Theta\left(\frac{L\alpha_{\ell-1}^2}{\eps^2}\right)$ pairs brings the variance of level $\ell$ down to $\O{\frac{\eps^2F^2}{L}}$, while one pair at level $\ell$ costs $\tO{\frac{k^{p-1}}{\alpha_\ell^2}}$ bits, so that level $\ell$ uses $\tO{\frac{k^{p-1}}{\eps^2}}$ bits of communication in total.
The base level uses $M_0=\Theta(\frac{1}{\eps^2})$ instances, each of cost $\tO{k^{p-1}}$, which reduces the intrinsic $\O{F^2}$ variance of $Y$ to $\O{\eps^2F^2}$ within the same budget.
Summing over the $L=\O{\log\frac{1}{\eps}}$ levels, the total communication is $\tO{\frac{k^{p-1}}{\eps^2}}$ and the total variance is $\O{\eps^2F^2}$, giving a $(1+\eps)$-approximation.

\paragraph{Extension to the distributed monitoring model.}
The oracle above is static, in the sense that each server sees its entire local vector before deciding which entries to report.
The static approximate-max oracle is based on $L_1$-of-$L_p$ sampling, which samples an entry $g_i(j)$ with probability proportional to $\frac{f_i(j)^p}{A\be_i}$, where $A=\sum_{i,j}f_i(j)^p$, so that entries are reported in proportion to their contribution to the $L_1$-of-$L_p$ norm, giving our desired coordinate-wise estimation guarantee.
In the monitoring model, this probability changes after every update.
However, rerunning the sampler at all times is clearly impossible, and simply retaining the original sample is insufficient, since the mass of an entry may grow far beyond the mass it was sampled with.
Moreover, resampling an entry whenever its frequency grows by a $(1+\Theta(\alpha))$-factor would incur an extra $\frac{1}{\alpha}$ factor.
We instead treat every unit insertion as its own sampling opportunity, assigning an update that increases a local frequency from $x-1$ to $x$ the marginal $p$-mass $x^p-(x-1)^p$, and sampling it with probability proportional to this quantity.
This sampling strategy prioritizes later insertions into a heavy coordinate, since they contribute more to the global $L_p$ norm.
The resulting continuous oracle has the same guarantee as its static counterpart, so our bias-reduction framework applies as a black box, giving our distributed monitoring algorithm.

\paragraph{Connection to multilevel Monte Carlo method.}
Our bias reduction via telescoping can be viewed as a form of a multilevel Monte Carlo (MLMC) method~\cite{Gil08}, where the goal is to estimate the expectation of a functional of a stochastic differential equation, and the levels are the step sizes of a time discretization.
A finer discretization has a smaller bias but a higher cost per sample, and the key idea there is to simulate the fine and the coarse paths on the same Brownian motion, so that the variance of their difference decays with the level and only a few fine samples are needed.
Our method has a different physical meaning: the levels are defined by the accuracy of the approximate-max oracle rather than a step size, the shared randomness is the exponential scaling rather than a Brownian path, the bias comes from misclassifying the maximum coordinate rather than from a discretization error, and the resource we optimize is communication rather than simulation time.

We believe our bias-reduction framework is of independent interest in general streaming problems.
The barrier we face is common: the final estimator is an average of $\frac{1}{\eps^2}$ copies of a base (unbiased) estimator with constant relative variance, and each copy is not computable exactly, but only through an approximation algorithm which introduces extra bias.
For example, in the standard, non-distributed streaming model, if one estimates the maximum of the scaled vector by \textsc{CountSketch} (this method was used by \cite{Andoni17}), then the approximation error causes misclassification of the first and second max, so again one may risk calling \textsc{CountSketch} at $\eps$-accuracy in all $\frac{1}{\eps^2}$ instances, incurring a $\frac{1}{\eps^4}$ space overhead.
To the best of our knowledge, previous streaming and distributed algorithms did not reduce bias by telescoping over accuracy.
We apply our bias-reduction framework to streaming $L_p$ norm estimation for $p>2$, where telescoping over the accuracy of \textsc{CountSketch} gives a one-pass turnstile algorithm using $\O{n^{1-2/p}\eps^{-2}\log^2 n\log^2\frac{1}{\eps}}$ bits of space, showing the effectiveness of our framework.
This is tight in both $n$ and $\eps$, losing only a $\log n \log^2\frac{1}{\eps}$ factor compared to the lower bound of \cite{li2013tight}, and it avoids the complicated polynomial moment estimator of \cite{Ganguly15}.

Another appealing feature of our bias-reduction framework is that it parallelizes.
Every instance, at every level, is generated independently and is never revisited: we do not inspect the bias of the coarse oracles to decide which ones to refine, and no instance ever waits on the outcome of another.
Moreover, the sample counts $M_\ell$ for every level are fixed in advance, so all instances can be run simultaneously and their outputs combined by a single average at the end.
This is particularly desirable in the distributed setting, where coordination is expensive.
As mentioned above, adapting the accuracy of an instance would require the coordinator to broadcast a new parameter to all $k$ servers, at a cost of $\O{k}$ per instance, which is exactly what we cannot afford for $\frac{1}{\eps^2}$ instances for $1<p<2$.
In contrast, our algorithm broadcasts only the total mass $A$ and the global random seed, once and for all, after which every server decides locally what to report in every instance.
Hence the $\O{k}$ term is paid a single time rather than once per instance.

\subsubsection{Adversarially Robust Algorithm}
\label{sec:robust_technical_overview}

In this section, we present our adversarially robust distributed monitoring algorithm.
Here, we instead consider the $F_p$ estimation problem, which is functionally equivalent to the $L_p$ norm estimation problem, to be consistent with the difference-estimator framework in \cite{WoodruffZ21b,Lin0W0Z26}.
Essentially, we discuss our novel ideas in constructing the $F_p$ difference estimator for $1<p<2$.

\paragraph{The difference-estimator framework.}
A straightforward way to obtain robustness is sketch switching \cite{BenEliezerJWY20}, which runs several independent sketches and switches to a fresh one whenever the estimated value grows by a $(1+\eps)$-factor.
This is robust because the output is held fixed between two switches.
The randomness of the current sketch has never been exposed to the adversary before, so the adaptive adversary remains oblivious to it, and the sketch is frozen whenever its estimate is revealed.
However, it loses a $\frac{1}{\eps}$ multiplicative factor in communication.

We therefore use the difference-estimator framework of \cite{WoodruffZ21b,Lin0W0Z26}, where the key observation is that a small increment does not need a small relative error, so we do not need a fresh, expensive sketch to track each $(1+\eps)$-factor growth.
In this framework, a ``double detector'' flags whenever the value doubles, splitting the stream into $\O{\log n}$ rounds.
Within a round, we freeze the prefix vector $u$ at the beginning of the round and estimate the difference $D_p(u,v)=F_p(u+v)-F_p(u) := \|u+v\|_p^p - \|u\|_p^p$
between $u$ and subsequent updates $v$, where $F_p(u+v)\le 2F_p(u)$.
If $D_p(u,v)\approx\gamma F_p(u)$, then a $\left(1+\frac{\eps}{\gamma}\right)$-approximation to the difference already gives an additive $\eps F_p(u)$ error.
Let $\beta=\O{\log\frac{1}{\eps}}$ and $\gamma_r=2^{\beta-r}\eps$ for $1\le r\le\beta$, and let $v_{\le r}$ denote the updates in the round through the end of block $r$.
The framework then decomposes the increment into the binary expression:
\[
F_p(u+v) = F_p(u) + \sum_{r=1}^{\beta} D_p\left(u+v_{\le r-1}, v_{\le r}-v_{\le r-1}\right),
\]
where the $r$-th term satisfies $D_p\left(u+v_{\le r-1}, v_{\le r}-v_{\le r-1}\right)\approx\gamma_r F_p(u)$, and based on the above observation, is estimated to within a $\left(1+\frac{\eps}{\gamma_r\beta}\right)$-factor.
Note that we call the level-$r$ difference estimator $\O{\frac{1}{\gamma_r}}$ times within a round, so if one level-$r$ instance uses $\tO{k+\frac{\gamma_r k^{p-1}}{\eps^2}}$ communication, then level $r$ costs $\tO{\frac{k}{\gamma_r}+\frac{k^{p-1}}{\eps^2}}$ in total, and summing over the $\beta=\O{\log\frac{1}{\eps}}$ levels gives $\tO{\frac{k}{\eps}+\frac{k^{p-1}}{\eps^2}}$.
The framework also inherits adversarial robustness: every instance receives fresh randomness and is frozen once an estimate depending on its seed is revealed.
We refer the reader to \Cref{sec:robust_framework} and \Cref{fig:robust_difference_framework} for a comprehensive illustration.

\paragraph{Sampling-based method does not work.}
We stress that although the above framework can be applied as a black box, the main challenge lies in constructing a valid difference estimator.
To this end, our goal is to build an $F_p$ difference estimator for $D := D_p(u,v) \approx \gamma F_p(u)$ with $\tO{k+\frac{\gamma k^{p-1}}{\eps^2}}$ bits of communication.
The standard formulation used in \cite{WoodruffZ21b, Lin0W0Z26} is a sampling-based method, which relies on the well-known $L_p$ sampler that returns a coordinate $i\in[n]$ with probability $\frac{f_i^p}{\|f\|_p^p}$.
Their construction samples an index $i$ from a mixture of the $L_p$ distributions of $u$ and of $v$, so that the sample recovers the coordinates contributing significantly to $D$.
Then the algorithm computes the coordinate-wise difference $\left(u_i+v_i\right)^p-u_i^p$ of the sampled coordinate and rescales it by the sampling probability, giving an unbiased estimate of $D$.

The second step is the major obstacle for $1<p<2$.
The coordinate-wise difference requires the values $u_i$ and $v_i$, which are sums across the servers, so the coordinator must query all $k$ of them, and in the continuous case it must keep maintaining these values as the stream proceeds.
Thus one instance costs $\Theta(k)$ bits of communication beyond its sampling cost, and since a single instance has variance $\tO{F_p(u)^2}$, we still need $\tO{\frac{1}{\eps^2}}$ of them to achieve the desired additive error $\eps F_p(u)$, for a total of $\frac{k}{\eps^2}$ bits, which is prohibitive.
This is precisely the barrier we already met in the static problem: we cannot afford $k$ communication for each of the $\tO{\frac{1}{\eps^2}}$ instances.

\paragraph{Our construction: difference estimator via max-stability.}
We therefore introduce a new construction for $F_p$ difference estimators, which is again based on exponential scaling and max-stability.
Specifically, define $d_i := (u_i+v_i)^p-u_i^p$, then we have $\max_i \frac{d_i}{\be_i} = \frac{D}{E}$ in distribution.
Hence, this embeds $D$, which can be viewed as the $F_1$-moment of the vector $[d_1, \ldots, d_n]$, into the $L_\infty$-norm of the scaled vector in exactly the way the scaled maximum embeds $F_p$, and the same geometric mean estimator gives an exact unbiased estimator of $D$.
We then aim to design a difference-aware version of $L_1$-of-$L_p$ sampling to identify the max of the scaled vector, and the only $\O{k}$ cost is a single broadcast at initialization.

Recall that $L_1$-of-$L_p$ sampling samples an entry with probability proportional to $f_i(j)^p$, so a natural first attempt is to consider the local difference score $\left(u_i(j)+v_i(j)\right)^p-u_i(j)^p$.
However, the global difference is taken between two coordinates distributed across $k$ servers, and a local difference does not see a prefix stored at one server interacting with a suffix stored at another.
For example, consider one coordinate and two servers with $u_i(1)=1, v_i(1)=0, u_i(2)=0$ and $v_i(2)=\gamma$.
Server $1$ has local score zero and is never sampled, but the prefix value of server $1$ turns the update at server $2$ into a $(1+\gamma)^p-1=\Theta(\gamma)$ global increment.
Moreover, the reconstructed estimator can only report $\gamma^p$ since it only samples server $2$, while the true global difference is $\Theta(\gamma)$, and since $p>1$ these two scales are far apart for small $\gamma$.

We repair this by adding a scaled amount of prefix mass, and take the score
\[
w_{ij}=\gamma u_i(j)^p+\left(u_i(j)+v_i(j)\right)^p-u_i(j)^p.
\]
In the hard instance above, server $1$ now receives score $\gamma$, so the prefix responsible for the cross-server interaction is no longer invisible, and the score captures the local entry's contribution to the global difference.
The factor $\gamma$ is essential, since using the full prefix $u_i(j)^p$ would make the total score as large as $F_p(u)$, whereas the sum of local difference terms is smaller than $D \approx \gamma F_p(u)$, downplaying the effect of the increment in the suffix $v_i(j)$.
Intuitively, the prefix need not be reconstructed as accurately as in a full $F_p$ computation, because it matters only through a suffix whose total effect is at most $\gamma F_p(u)$.

Finally, we remark that the above difference-aware $L_1$-of-$L_p$ sampling approach gives an approximate-max oracle for the scaled difference vector, which can be combined with our bias-reduction framework in \Cref{sec:static_technical_overview}, yielding a static difference estimator with the guarantee demanded by the difference-estimator framework.
Likewise, the continuous difference estimator follows by sampling the increments rather than the current values, in the same manner as discussed in \Cref{sec:static_technical_overview}.
We note that both extensions that build the $F_p$ difference estimator are obtained by reusing the two ideas developed for the $F_p$ estimation problem, demonstrating their generality.

\subsection{Preliminaries}

Let $[n]$ denote the set $\{1, 2, \dots, n\}$ for any positive integer $n$.
We use $\poly(n)$ to represent a polynomial in $n$ of some sufficiently large constant degree, which can be tuned via the algorithm's parameters, and we use $\polylog(n)$ for $\poly(\log n)$.
The notation $\tO{f}$ hides polylogarithmic factors in $n$, $k$ and $1/\eps$, meaning $\tO{f} = \O{f \cdot \polylog(nk/\eps)}$.
We say an event holds \emph{with high probability} if it occurs with probability at least $1 - 1/\poly(n)$.
We use the standard polynomial-precision convention: the stream length,
every represented magnitude, and the inverse of every positive represented
quantity are at most $\poly(n)$, and all values use $\O{\log n}$ bits.
For a vector $f \in \mathbb{R}^n$, its $L_p$-norm is defined as $\|f\|_p = (\sum_{i=1}^n f_i^p)^{1/p}$.
We write $a\asymp b$ if the two quantities bound each other up to a multiplicative constant factor and $a\asymp_p b$ if the constant depends exclusively on $p$.

\paragraph{Coordinator model.} 
We adopt the standard asynchronous coordinator model~\cite{DolevF92}. The system consists of $k$ distinct servers and one central coordinator. 
Servers possess private sources of randomness and cannot communicate with one another directly; instead, they interact exclusively with the coordinator over private, bidirectional channels. 
The communication protocol operates asynchronously using self-delimiting messages, ensuring the receiving party can unambiguously identify the end of a transmission. 
Message exchanges alternate strictly between a server and the coordinator. 
Based on its local transcript $p_i$, any server $i \in [k]$ knows precisely when it is authorized to speak. 
Conversely, when the coordinator holds the turn, it may broadcast to any arbitrary subset of the servers. 
The protocol concludes once the coordinator computes and outputs the final result.
This model also captures the \emph{message-passing model}, up to a multiplicative factor of two and an additive $\lceil\log_2 k\rceil$ bits per message, since any message from server $j$ to server $j'$ can now be routed through the coordinator, along with additional instructions to forward the message to server $j'$. 

The overall communication complexity of a protocol $p = \{p_1, \dots, p_k\}$ is measured by the total number of bits transmitted across all channels prior to termination. Without loss of generality, we can analyze the protocol as proceeding in sequential rounds: the coordinator queries a selected group of servers and waits for their responses before advancing to the next step.

\paragraph{Distributed monitoring model and $L_p$ norm estimation.} 
Our algorithms operate in the distributed monitoring model, which is a streaming variant of this distributed setup. 
Each server $j \in [k]$ receives its local frequency vector $f(j) \in \mathbb{R}^n$ incrementally via an insertion-only data stream. 
Each item in the distributed stream triggers an update to a specific coordinate at a designated server.
Fix a time $t$ and let $f_i(j) \ge 0$ denote the value of coordinate $i$ at server $j$ (here, we omit $t$ in the notation). 
The global frequency of coordinate $i$ across the entire system is $f_i = \sum_{j=1}^k f_i(j)$. 
The objective for the coordinator is to accurately estimate the global $L_p$ norm $F := \|f\|_p$.
We also study this problem in the \emph{static} distributed model, where each server is given a fixed frequency vector, and the goal is to estimate the $L_p$ norm of the sum vector.

\paragraph{Exponential variables.} 
We define the exponential variables, which are heavily used in our algorithms.
\begin{definition}[Exponential random variables]
Let $\be$ be an exponential random variable with rate $\lambda>0$.  The pdf of $\be$ is 
\[p(x)=\lambda e^{-\lambda x}.\]
We say $\be$ is a standard exponential random variable if $\lambda=1$.
\end{definition}

\begin{remark}
\label{rem:exp:tail}
Let $\be$ be an exponential variable with rate $1$.  Let $\calR$ be the
event that
\[
\frac{1}{\poly(n)}<\be<\polylog(n)
\]
for every exponential variable generated in one execution of an algorithm.
Since we generate at most $\poly(n)$ independent exponential variables, the
degrees hidden in the two bounds can be chosen so that
$\PPr{\calR^c}\le\frac{1}{\poly(n)}$ by a union bound.  We analyze the
algorithms conditioned on $\calR$ and include $\calR^c$ in their final
failure probability.  We choose this polynomial degree sufficiently large
that $\PPr{\calR^c}$ is negligible compared with the square of every accuracy
parameter used by the algorithm.  All applications of max-stability and other
exponential-moment identities refer to the original, unconditioned
exponential variables.
\end{remark}

\begin{lemma}[Max-stability of exponential variables, \cite{Nag06}] \label{lem:max_stability}
    Let $x \in \mathbb{R}_{\ge0}^n$ be a vector, and let $\be_1, \dots, \be_n \sim \operatorname{Exp}(1)$ be independent exponential random variables. For any $p > 0$, define the scaled maximum
    \[
    X = \max_{i \in [n]} \frac{x_i}{\be_i^{1/p}}.
    \]
    Then, $X$ is distributed identically to $\frac{\|x\|_p}{E^{1/p}}$, where $E \sim \operatorname{Exp}(1)$ is an exponential random variable. Furthermore, the index $i^* = \argmax_{i \in [n]} \frac{x_i}{\be_i^{1/p}}$ that achieves this maximum satisfies 
    \[
    \PPr{i^* = i} = \frac{x_i^p}{\|x\|_p^p}
    \]
    for all $i \in [n]$, and the index $i^*$ is independent of the maximum value $X$.
\end{lemma}

We next show a property of the exponential variable that will be used to bound the communication.
\begin{lemma}
\label{lem:exp:min:1}
    Let $\be \sim \operatorname{Exp}(1)$ be an exponential random variable, and let $c > 0$ be a constant. Then:
    \[
    \Ex{\min\left(1, \frac{c}{\be}\right)} \le \O{c\left(1+\log_+\left(\frac{1}{c}\right)\right)}.
    \]
\end{lemma}
\begin{proof}
    We split the expectation at $x = c$:
    \[
    \Ex{\min\left(1, \frac{c}{\be}\right)} = \int_0^\infty \min\left(1, \frac{c}{x}\right) e^{-x} \,dx = \int_0^c 1 \cdot e^{-x} \,dx + \int_c^\infty \frac{c}{x} e^{-x} \,dx.
    \]
We bound these two integrals separately. We assume $c < 1$ (as the bound trivially holds as $\O{c}$ when $c \ge 1$ since the probability is bounded by $1$).
For the first integral, we have
\[\int_0^c e^{-x} \,dx = \left[ -e^{-x} \right]_0^c = 1 - e^{-c} \le c,\]
where the last step is by $e^{-c} \ge 1 - c$ for all $c \ge 0$.
For the second integral, we split at $x=1$:
    \[
    \int_c^\infty \frac{c}{x} e^{-x} \,dx = c \left( \int_c^1 \frac{e^{-x}}{x} \,dx + \int_1^\infty \frac{e^{-x}}{x} \,dx \right).
    \]
For the first part, we have
    \[
    \int_c^1 \frac{e^{-x}}{x} \,dx \le \int_c^1 \frac{1}{x} \,dx = \left[ \log(x) \right]_c^1 = \log(1) - \log(c) = \log\left(\frac{1}{c}\right).
    \]
For the second part, we have
    \[
    \int_1^\infty \frac{e^{-x}}{x} \,dx \le \int_1^\infty e^{-x} \,dx = e^{-1} \le 1.
    \]
Therefore, we have
    \[
    \int_c^\infty \frac{c}{x} e^{-x} \,dx \le c \left( \log\left(\frac{1}{c}\right) + 1 \right).
    \]
Summing the upper bounds of the first and second integrals, we obtain the final result.
\end{proof}

\paragraph{Geometric mean estimator.}
We formally define the geometric mean estimator introduced in \cite{Lin0W0Z26}.
Let $\be_1, \be_2, \be_3$ be independent exponential random variables with rate $1$ and let $W_1 = \frac{1}{\be_1}$, $W_2 = \frac{1}{\be_2}$, and $W_3 = \frac{1}{\be_3}$. 
Let $W = \sqrt[3]{W_1 \cdot W_2 \cdot W_3}$.  They show that $\Ex{W^{1/p}} = C_{\text{root}}$ for $C_{\text{root}}=\Gamma\left(1-\frac{1}{3p}\right)^3$ and $\Ex{W^{2/p}} = \O{1}$.
Using this bound and the max-stability property of exponential variables (c.f., \Cref{lem:max_stability}), an unbiased estimator for $L_p$ is constructed as follows:

\begin{theorem}[Geometric Mean Estimator for $L_p$, \cite{Lin0W0Z26}] \label{thm:fp_geometric_mean_est}
    Let $f \in \mathbb{R}_{\ge0}^n$ be a vector and $F = \|f\|_p = \left(\sum_{i=1}^n f_i^p\right)^{1/p}$. For $m \in \{1, 2, 3\}$, let $\be^{(m)} \sim \operatorname{Exp}(1)^n$ be independent collections of standard exponential random variables, and define the scaled maxima:
    \[
    X_m = \max_{i \in [n]} \frac{f_i}{\left(\be_i^{(m)}\right)^{1/p}} \sim \frac{\|f\|_p}{E_m^{1/p}},
    \]
    where $E_m$ is an independent exponential variable.
    Then we define:
    \[
    Y = \left( X_1 X_2 X_3\right)^{1/3}.
    \]
    We follow this unnormalized definition of $Y$ from now on for simplicity, which is different from the overview.
    Then the geometric mean estimator $\frac{Y}{C_{\text{root}}}$ is an unbiased estimator of the $L_p$ norm $F$, i.e., $\Ex{\frac{Y}{C_{\text{root}}}}=F$, and it satisfies $ \Ex{\left(\frac{Y}{C_{\text{root}}}\right)^2} \le \O{F^2}$.
\end{theorem}

\paragraph{Algebraic lemmas.}

We introduce two elementary inequalities used repeatedly below.  For an integer
$a\ge0$, define the marginal $p$-mass
\[
\Delta_p(a)=\left(a+1\right)^p-a^p.
\]

\begin{lemma}[Inverse marginal mass]
\label{lem:inverse_marginal}
For integers $a,b\ge0$, the following statements hold.
\begin{itemize}
    \item \textbf{Part 1:}
    \[
    \sum_{x=a}^{a+b-1}\Delta_p(x)=\left(a+b\right)^p-a^p.
    \]

    \item \textbf{Part 2:}
    \[
    \sum_{x=a}^{a+b-1}\frac{1}{\Delta_p(x)}\le\O{b^{2-p}}.
    \]
\end{itemize}
\end{lemma}

\begin{proof}
\textbf{Part 1} telescopes.  For \textbf{Part 2}, $\Delta_p(0)=1$, and the
mean value theorem gives
$\Delta_p(x)\ge\Omega{\left(x+1\right)^{p-1}}$ for $x\ge1$.  Therefore,
\[
\sum_{x=a}^{a+b-1}\frac{1}{\Delta_p(x)}
\le\O{\sum_{x=a}^{a+b-1}\left(x+1\right)^{1-p}}
\le\O{\left(a+b\right)^{2-p}-a^{2-p}}.
\]
Subadditivity of $x\mapsto x^{2-p}$ bounds the last difference by
$b^{2-p}$ and proves the claim.
\end{proof}

\begin{lemma}[Power-sum inequality]
\label{lem:power_sum}
For $0<q\le1$ and non-negative $a_1,\ldots,a_k$,
\[
\sum_{j=1}^k a_j^q
\le k^{1-q}\left(\sum_{j=1}^k a_j\right)^q.
\]
\end{lemma}

\begin{proof}
This follows by applying Jensen's inequality to the concave function
$x\mapsto x^q$.
\end{proof}


\section{Static Algorithm}
\label{sec:static}

In this section, we present our algorithm for the static distributed model.
In \Cref{sec:static_oracle}, we implement the approximate-max oracle by $L_1$-of-$L_p$ sampling.
Then in \Cref{sec:static_bias_reduction}, we use this oracle inside our bias-reduction framework, obtaining a $(1+\eps)$-approximation to $F$ with $\tO{k+\frac{k^{p-1}}{\eps^2}}$ bits of communication.

We first set up the notation used throughout the section.
Let $A_j=\sum_i f_i(j)^p$ be the local $p$-mass at server $j$, and let $A=\sum_{j=1}^kA_j$ be the total local $p$-mass, which is the normalizer of the $L_1$-of-$L_p$ sampling distribution.
For three independent shared exponential vectors $\be^{(1)},\be^{(2)},\be^{(3)}$, define
\[
g_i^{(m)}(j)=\frac{f_i(j)}{\left(\be_i^{(m)}\right)^{1/p}},
\qquad
g_i^{(m)}=\sum_j g_i^{(m)}(j),
\qquad
X_m=\max_i g_i^{(m)},
\]
so that $g^{(m)}$ is the scaled vector and $X_m$ is its maximum.
Recall from \Cref{thm:fp_geometric_mean_est} that the geometric mean of three such maxima is an unbiased estimator of $\|f\|_p$ up to a fixed constant, and we accordingly write $Y=\prod_{m=1}^3X_m^{1/3}$ for the estimator that our oracle approximates.
If $A=0$, then $f$ is the zero vector and the algorithms return zero, so below we assume $A>0$.

\subsection{The Approximate-Max Oracle}
\label{sec:static_oracle}

As we mentioned in \Cref{sec:static_technical_overview}, the coordinator cannot afford to learn any scaled coordinate $g_i^{(m)}$ exactly, since each is distributed across all $k$ servers.
\Cref{alg:rootmax} instead estimates the scaled maximum by $L_1$-of-$L_p$ sampling: each server reports an entry with probability $\min\left\{1, \frac{k^{p-1} g_i(j)^p}{\alpha^2 A}\right\}$, where $\alpha$ is the approximation accuracy, and then the coordinator takes the sum of all sampled entries rescaled by the sampling probability.
The system therefore samples an entry in proportion to its contribution to the $L_1$-of-$L_p$ norm, and the factor $k^{p-1}$ ensures that a coordinate is still recovered when its mass is spread evenly across all $k$ servers, ensuring the correctness of the estimator.
Moreover, the sum of sampling probabilities is $\O{\frac{k^{p-1}}{\alpha^2}}$, giving the desired communication.

We note that our algorithm has essentially the same idea as the $L_1$-of-$L_p$ sampling in \cite{Lin0W0Z26} (c.f. Lemma 2.4).
The only difference is that they used a level-set argument to discretize the sampling probability, which introduced an additional bias term, while ours samples with the exact probability.
Additionally, we prove a second-moment bound on the approximation error, which is more convenient for future usage.
We present the formal algorithm in \Cref{alg:rootmax}.

\begin{algorithm}[!ht]
\caption{Static $L_1$-of-$L_p$ sampling oracle}
\label{alg:rootmax}
\begin{algorithmic}[1]
\State \textbf{Input:} Accuracy parameter $\alpha \in (0,1)$, local vectors
$f(j)$, and optionally a prescribed exponential triple
$\be^{(1)},\be^{(2)},\be^{(3)}$
\State \textbf{Output:} Estimate $Y_\alpha$ of $Y$
\State $\lambda \gets \Theta\left(\frac{k^{p-1}}{\alpha^2}\right)$,
$R \gets \Theta\left(\log\left(\frac{2n}{\alpha}\right)\right)$.
\State If no triple is prescribed, generate three independent shared vectors
$\be^{(m)}\sim\operatorname{Exp}(1)^n$
\For{$m\in\{1,2,3\}$}
\For{$r\in [R]$}
    \State Server $j$ reports $(m,r,i,f_i(j))$ with probability
    $\displaystyle p_{ij}^{(m)}=\min\left\{1,
    \frac{\lambda f_i(j)^p}{A\be_i^{(m)}}\right\}$
    \State Coordinator forms
    $\displaystyle Z_{i,r}^{(m)}=
    \sum_{j:(i,j)\text{ reported}}
    \frac{f_i(j)}{p_{ij}^{(m)}\left(\be_i^{(m)}\right)^{1/p}}$
\EndFor
\State $\displaystyle \widetilde U_\alpha^{(m)}\gets
\left(\max_i\median_{r\in[R]}Z_{i,r}^{(m)}\right)^{1/3}$
\EndFor
\State \textbf{Return:} $\displaystyle
Y_\alpha\gets\prod_{m=1}^3\widetilde U_\alpha^{(m)}$
\end{algorithmic}
\end{algorithm}

We next prove the error bound of \Cref{alg:rootmax} via a standard variance analysis.
\begin{lemma}[Error bound] \label{lem:oracle_error}
Conditioned on $\calR$, we have
\[
\Ex{|\widetilde{U}_\alpha-X^{1/3}|^2\mid\calR}
\le \O{\alpha^2F^{2/3}}.
\]
\end{lemma}
\begin{proof}
Fix an exponential vector
$\be$ satisfying $\calR$.  Conditioned on $\be$,
the estimator is unbiased, and its variance is bounded by
\[
\Ex{Z_{i,r}\mid\be}=g_i,
\qquad
\Var(Z_{i,r}\mid\be)
\le \sum_{j:p_{ij}<1} \frac{g_i(j)^2}{p_{ij}}
\le \frac{A}{\lambda} \sum_{j=1}^k g_i(j)^{2-p}.
\]
By \Cref{lem:power_sum} with $q=2-p$,
$\sum_jg_i(j)^{2-p}\le k^{p-1}g_i^{2-p}$.  Therefore,
\[
\Var(Z_{i,r}\mid\be)
\le \frac{A}{\lambda} \sum_{j=1}^k g_i(j)^{2-p}
\le \frac{A k^{p-1}}{\lambda} g_i^{2-p}
\le \frac{A k^{p-1}}{\lambda} X^{2-p}.
\]
Let $V:=\frac{A k^{p-1}}{\lambda} X^{2-p}$.
By Chebyshev's inequality, $Z_{i,r}$ deviates from its expected value $g_i$ by more than $\sqrt{3V}$ with probability at most $1/3$. 
Taking the median over
$R=\Theta\left(\log\left(\frac{2n}{\alpha}\right)\right)$ repetitions,
a standard Chernoff bound gives
\[\PPr{\left.\left|\median_{r \in [R]} Z_{i,r} - g_i\right|^2 \ge 3V\,\right|\,\be } \le \frac{1}{\poly(n)}.\]
Next, let $\overline{g}_i:=\median_{r \in [R]} Z_{i,r}$ and let $\calE$ denote the failure event that there exists some coordinate $i \in [n]$ such that $|\overline{g}_i - g_i|^2 \ge 3V$. By a union bound over all $n$ coordinates, we have $\PPr{\calE\mid\be} \le \frac{1}{\poly(n)}$.
Then, we have
\[
\begin{aligned}
\Ex{\max_i |\overline{g}_i - g_i|^2\mid\be}
={}&
\Ex{\max_i |\overline{g}_i - g_i|^2 \mid \neg \calE,\be}
\PPr{\neg \calE\mid\be}\\
&+
\Ex{\max_i |\overline{g}_i - g_i|^2 \mid \calE,\be}
\PPr{\calE\mid\be}.
\end{aligned}
\]
Since the fixed $\be$ satisfies $\calR$, every scaled value is
polynomially bounded.
Moreover, the polynomial-precision convention gives, whenever $f_i(j)>0$,
\[
p_{ij}
=
\min\left\{1,\frac{\lambda f_i(j)^p}{A\be_i}\right\}
\ge\frac{1}{\poly(n)}.
\]
Hence every inverse-probability sampled contribution $g_i(j)/p_{ij}$, and therefore
$\max_i|\overline g_i-g_i|^2$, is at most $\poly(n)$.  The same convention and
$A>0$ imply $V\ge\frac{1}{\poly(n)}$.  By choosing the constant in $R$
sufficiently large,
\[
\Ex{\max_i|\overline g_i-g_i|^2\mathbf 1_{\calE}\mid\be}
\le
\poly(n)\cdot\PPr{\calE\mid\be}
\le V.
\]
It follows that
\[
\Ex{\max_i |\overline{g}_i - g_i|^2\mid\be}
\le \O{\frac{A k^{p-1}}{\lambda} X^{2-p}}.
\]
Recall that $\widetilde{U}_\alpha = (\max_i \overline{g}_i)^{1/3}$ and
$X=\max_i g_i$. Using $|a^{1/3} - b^{1/3}| \le \frac{|a-b|}{b^{2/3}}$
for $a,b > 0$, we have
\[
\Ex{|\widetilde{U}_\alpha - X^{1/3}|^2\mid\be}
\le\O{\frac{A k^{p-1}}{\lambda} X^{2/3-p}}.
\]
Substituting $\lambda = \Theta\left(\frac{k^{p-1}}{\alpha^2}\right)$, we get:
\[ \Ex{|\widetilde{U}_\alpha - X^{1/3}|^2\mid\be }
\le \O{\alpha^2 A X^{2/3-p}}. \]
Finally, we take expectations over the exponential variables $\be$ conditioned
on $\calR$.  Max-stability is applied under the original, unconditioned law:
$X = \frac{F}{E^{1/p}}$, where $E$ is a standard exponential variable.
Therefore,
    \[ \Ex{X^{2/3-p}} = F^{2/3-p}\Gamma\left(2 - \frac{2}{3p}\right)=\O{F^{2/3-p}}. \]
Since $\PPr{\calR}=1-o(1)$ and $X^{2/3-p}$ is non-negative,
\[
\Ex{X^{2/3-p}\mid\calR}
\le\frac{\Ex{X^{2/3-p}}}{\PPr{\calR}}
=\O{F^{2/3-p}}.
\]
Note that by non-negativity of the coordinates, we have $A \le F^p$.
Thus, we conclude that 
\[\Ex{|\widetilde{U}_\alpha - X^{1/3}|^2\mid\calR}
\le \O{\alpha^2 A F^{2/3-p}}\le \O{\alpha^2 F^{2/3}}.
\]\end{proof}

We analyze the communication of \Cref{alg:rootmax}.
\begin{lemma}[Communication cost] \label{lem:oracle_comm}
    One oracle call requires $\tO{\frac{k^{p-1}}{\alpha^2}}$ reported entries in expectation.
\end{lemma}
\begin{proof}
Consider one exponential copy.  Its sampling probability is
\[
p_{ij}=\min\left\{1,\frac{\lambda g_i(j)^p}{A}\right\}
=\min\left\{1,\frac{\lambda f_i(j)^p}{A\be_i}\right\}.
\]
By \Cref{lem:exp:min:1}, we have
\[\Ex{\sum_{i,j} p_{ij}} = \sum_{i,j} \Ex{p_{ij}} \le \sum_{i,j} \O{ \frac{\lambda f_i(j)^p}{A} \left( 1 + \log_+\left( \frac{A}{\lambda f_i(j)^p} \right) \right) }.\]
 Assuming $\lambda \ge 1$, we can upper bound $\log_+\left(\frac{A}{\lambda f_i(j)^p}\right) \le \log\left(\frac{A}{f_i(j)^p}\right)$. Then we have
\[\Ex{\sum_{i,j} p_{ij}} \le \O{ \lambda \sum_{i,j} \frac{f_i(j)^p}{A} + \lambda \sum_{i,j} \frac{f_i(j)^p}{A} \log\left( \frac{A}{f_i(j)^p} \right) }.\]
For the first term, note that $A = \sum_{i,j} f_i(j)^p$ by definition, so it equals $\lambda$. For the second term, note that the sequence $q_{ij} = \frac{f_i(j)^p}{A}$ forms a discrete probability distribution as $q_{ij} \ge 0$ and $\sum_{i,j} q_{ij} = 1$. By the maximum principle of Shannon entropy, we have $\sum_{i,j} q_{ij} \log\left(\frac{1}{q_{ij}}\right)\le\log(nk)$. Thus, we have
    \[
    \Ex{\sum_{i,j} p_{ij}} \le \O{ \lambda + \lambda \log(nk) } = \O{\lambda \log(nk)}.
    \]
Finally, the algorithm performs
$R=\Theta\left(\log\left(\frac{2n}{\alpha}\right)\right)$ independent
repetitions, and we have $\lambda = \Theta\left(\frac{k^{p-1}}{\alpha^2}\right)$, yielding the expected communication bound:
\[R \cdot \O{\lambda \log(nk)} = \O{\lambda \log n \log(nk)} = \tO{\frac{k^{p-1}}{\alpha^2}}.\]
The three exponential copies change this bound only by a constant factor.
\end{proof}

Combining \Cref{lem:oracle_error} and \Cref{lem:oracle_comm}, we have the following main theorem for \Cref{alg:rootmax}:
\begin{theorem} 
\label{thm:oracle}
Under the original exponential distribution, $Y$ satisfies
$\Ex{Y}=C_{\text{root}}F$ and
$\Ex{\left(Y\right)^2}\le\O{F^2}$.  Conditioned on $\calR$,
\Cref{alg:rootmax} returns $Y_\alpha$ satisfying
$\Ex{|Y_\alpha-Y|^2\mid\calR}\le\O{\alpha^2F^2}$.
Its expected communication is $\tO{\frac{k^{p-1}}{\alpha^2}}$ bits.
\end{theorem}

\begin{proof}
By \Cref{lem:max_stability}, independently for every $m$,
$X_m\stackrel{d}{=}\frac{F}{E_m^{1/p}}$.  Hence the definition of
$C_{\text{root}}$ gives $\Ex{Y}=C_{\text{root}}F$, while
$\Ex{\left(Y\right)^2}
=\Gamma\left(1-\frac{2}{3p}\right)^3F^2=\O{F^2}$.
For the approximation claim, write
$a_m=\widetilde U_\alpha^{(m)}$ and $b_m=X_m^{1/3}$.  The identity
\[
a_1a_2a_3-b_1b_2b_3
=(a_1-b_1)a_2a_3+b_1(a_2-b_2)a_3+b_1b_2(a_3-b_3)
\]
changes one copy at a time.  By \Cref{lem:oracle_error},
$\Ex{|a_m-b_m|^2\mid\calR}\le\O{\alpha^2F^{2/3}}$.  Also,
$\Ex{a_m^2\mid\calR}\le\O{F^{2/3}}$ by the same lemma and
max-stability in \Cref{lem:max_stability}.  Conditioned on $\calR$, the three exponential copies remain independent.  Applying $|x+y+z|^2\le3(x^2+y^2+z^2)$ to the
preceding identity proves
$\Ex{|Y_\alpha-Y|^2\mid\calR}\le\O{\alpha^2F^2}$.
The communication claim is \Cref{lem:oracle_comm}.
\end{proof}

\subsection{Bias Reduction via Telescoping}
\label{sec:static_bias_reduction}

We now combine the approximate-max oracle in \Cref{sec:static_oracle} with our bias-reduction framework to obtain the final algorithm for the static model.
Recall from \Cref{sec:static_technical_overview} that averaging many constant-accuracy calls reduces the variance but leaves a bias as large as $\Omega(F)$, while an $\eps$-accurate call is too expensive to repeat, so \Cref{alg:static_bias_reduction} instead sets a geometric sequence of accuracies $\alpha_0>\alpha_1>\cdots>\alpha_L$ with $\alpha_L=\Theta(\eps)$, and estimates the successive differences between neighboring levels.
The algorithm begins with $M_0$ independent calls at the constant accuracy $\alpha_0$, whose average has variance $\O{\eps^2F^2}$ but carries the bias of the coarsest oracle.
At each level $\ell\ge1$, it then draws $M_\ell$ fresh exponential triples and runs both the level-$\ell$ and the level-$(\ell-1)$ oracle on each of them, and their difference reduces the bias by half and incurs additional variance only $\O{\alpha_{\ell-1}^2F^2}$.
The sample counts $M_\ell=\Theta\left(\frac{L\alpha_{\ell-1}^2}{\eta^2}\right)$ decrease as the levels become finer, so every level fits in the same communication budget.
Finally, we note that the coordinator broadcasts the total mass $A$ and the shared random seed once, before any oracle call, so that the additive $\O{k}$ cost is paid only once.
We present the formal algorithm in \Cref{alg:static_bias_reduction}.

\begin{algorithm}[!ht]
\caption{Algorithm for bias reduction via telescoping}
\label{alg:static_bias_reduction}
\begin{algorithmic}[1]
\State \textbf{Input:} Vector $f(j)\in \mathbb{R}^n$ at each server $j \in [k]$
\State \textbf{Output:} Estimate $\widehat{F}$ of the $L_p$ norm of the sum vector $f=\sum_{j\in[k]}f(j)$
\State $\eta \gets \Theta\left(\eps\right)$. Define accuracy levels $\alpha_\ell = 2^{-\ell-2}$ for $\ell \in \{0,\ldots,L\}$, where $L = \min\{\ell : \alpha_\ell \le \eta\}$. Set the sample counts as $M_0 = \Theta(\eta^{-2})$ and $M_\ell =\Theta\left(\frac{L \alpha_{\ell-1}^2}{\eta^2}\right)$.
\State Coordinator requests $A_j = \sum_i f_i(j)^p$ from all servers, and then broadcasts $A = \sum_{j} A_j$ and a shared random seed to all servers
\State Run $M_0$ independent copies of \Cref{alg:rootmax} at accuracy
$\alpha_0$ to obtain $Y_{\alpha_0}^{(1)},\ldots,Y_{\alpha_0}^{(M_0)}$
\For{$\ell \in \{1,\ldots,L\}$}
\State For each $s\in[M_\ell]$, generate one exponential triple and run
fine and coarse copies of \Cref{alg:rootmax} at accuracies $\alpha_\ell$ and
$\alpha_{\ell-1}$ using that same triple
\State Set $\Delta_\ell^{(s)}\gets
Y_{\alpha_\ell}^{(s)}-Y_{\alpha_{\ell-1}}^{(s)}$
\EndFor
\State Define the telescoping estimate as:
\[ \widehat{\mu} = \frac{1}{M_0} \sum_{s=1}^{M_0} Y_{\alpha_0}^{(s)} + \sum_{\ell=1}^L \frac{1}{M_\ell} \sum_{s=1}^{M_\ell} \Delta_\ell^{(s)} \]
\State \textbf{Return:} $\widehat{F} = \max\left\{0, \frac{\widehat{\mu}}{C_{\text{root}}}\right\}$
\end{algorithmic}
\end{algorithm}

We now present the main theorem for \Cref{alg:static_bias_reduction}.
\begin{theorem}[Static $L_p$ norm estimator for $1<p<2$] \label{thm:main_static}
    In the static distributed model, \Cref{alg:static_bias_reduction} outputs a $(1 + \eps)$-approximation to the $L_p$ norm with constant probability. The expected communication is bounded by $\tO{k + \frac{k^{p-1}}{\eps^2}}$.
\end{theorem}
\begin{proof}
\textbf{Accuracy:} We condition throughout the accuracy analysis on $\calR$.
Because $\calR$ is the intersection of separate restrictions on independently
generated exponential variables, this conditioning preserves independence
between the samples used by \Cref{alg:static_bias_reduction}.  By the definition of $\Delta_\ell$ and linearity of
conditional expectation, the expected value of the estimator in
\Cref{alg:static_bias_reduction} evaluates to a telescoping sum:
\[
\Ex{\widehat{\mu}\mid\calR} = \Ex{Y_{\alpha_0}\mid\calR} + \sum_{\ell=1}^L \left( \Ex{Y_{\alpha_\ell}\mid\calR} - \Ex{Y_{\alpha_{\ell-1}}\mid\calR} \right) = \Ex{Y_{\alpha_L}\mid\calR}.
\]
By \Cref{thm:oracle}, the exact geometric mean estimator satisfies
$\Ex{Y}=C_{\text{root}}F$ and
$\Ex{\left(Y\right)^2}\le\O{F^2}$ under the unconditional distribution.
Writing $\rho=\PPr{\calR^c}$, Cauchy--Schwarz gives
\[
\left|\Ex{Y\mid\calR}-C_{\text{root}}F\right|
\le
\frac{C_{\text{root}}F\rho+
\sqrt{\Ex{\left(Y\right)^2}\rho}}{1-\rho}
=o(\eta F),
\]
where the polynomial degree in \Cref{rem:exp:tail} is chosen sufficiently
large.
Next, to bound the bias of $\widehat{\mu}$, apply \Cref{thm:oracle} to the
level-$L$ estimator: $\Ex{|Y_{\alpha_L}-Y|^2\mid\calR}
\le\O{\alpha_L^2F^2}$.
Applying Jensen's inequality, we have
\[
\begin{aligned}
\left| \Ex{\widehat{\mu}\mid\calR} - C_{\text{root}}F \right|
&\le
\left|\Ex{Y_{\alpha_L}-Y\mid\calR}\right|
+\left|\Ex{Y\mid\calR}-C_{\text{root}}F\right|\\
&\le
\sqrt{\Ex{\left|Y_{\alpha_L}-Y\right|^2\mid\calR}}
+o(\eta F)
\le \O{\alpha_L F}+o(\eta F).
\end{aligned}
\]
Since we terminate at level $L$ such that $\alpha_L \le \eta$, this bias is bounded by $\O{\eta F}$.
    
Next, we bound the variance. 
Since the sample instances are generated independently, all covariance terms are zero. 
The total variance is therefore
\[ \Var(\widehat{\mu}\mid\calR) = \Var\left( \left.\frac{1}{M_0}\sum_{s=1}^{M_0} Y_{\alpha_0}^{(s)}\,\right|\,\calR \right) + \sum_{\ell=1}^L \Var\left( \left.\frac{1}{M_\ell}\sum_{s=1}^{M_\ell} \Delta_\ell^{(s)}\,\right|\,\calR \right). \]
For $\ell\ge1$, the fine and coarse copies use the same $Y$.
Therefore, \Cref{thm:oracle} and $|a-b|^2\le2a^2+2b^2$ give
\[
\Ex{|\Delta_\ell|^2\mid\calR}
\le2\Ex{|Y_{\alpha_\ell}-Y|^2\mid\calR}
+2\Ex{|Y_{\alpha_{\ell-1}}-Y|^2\mid\calR}
\le\O{\alpha_{\ell-1}^2F^2}.
\]
Substituting our chosen sample count $M_\ell =\Theta\left(\frac{L \alpha_{\ell-1}^2}{\eta^2}\right)$, we have
\[\Var\left( \left.\frac{1}{M_\ell}\sum_{s=1}^{M_\ell} \Delta_\ell^{(s)}\,\right|\,\calR \right) \le \frac{1}{M_\ell} \O{\alpha_{\ell-1}^2 F^2} \le \O{\frac{\eta^2}{L \alpha_{\ell-1}^2} \cdot \alpha_{\ell-1}^2 F^2} = \O{\frac{\eta^2 F^2}{L}}.\]
Moreover, the base level $\ell=0$ uses $M_0 = \Theta(\eta^{-2})$ samples and each estimator has conditioned variance bounded by $\O{F^2}$, contributing $\O{\eta^2 F^2}$. 
Summing the contributions over all $L$ levels gives:
\[\Var(\widehat{\mu}\mid\calR) \le \O{\eta^2 F^2} + \sum_{\ell=1}^L \O{\frac{\eta^2 F^2}{L}} = \O{\eta^2 F^2}.\]
Therefore, conditioned on $\calR$, Chebyshev's inequality gives
$\left|\widehat\mu/C_{\text{root}}-F\right|\le\O{\eta F}$ with constant
probability.  Choosing $\eta=\Theta(\eps)$ gives
a $(1\pm\eps)$-approximation to $F$.
Finally,
\[
\PPr{\text{failure}}
\le
\PPr{\calR^c}+\PPr{\text{failure}\mid\calR}
\le\frac{1}{\poly(n)}+\frac{1}{4}<\frac{1}{3},
\]
giving the desired probabilistic guarantee.

\textbf{Communication:} First, the initial setup requires each server to send its local $p$-th moment $A_j$ to the coordinator, and the coordinator to send back $A$ and the random seed, costing $\tO{k}$ communication. 

In the sampling phase, level $\ell$ uses $M_\ell$ coupled fine and coarse
calls to \Cref{alg:rootmax}.  By \Cref{thm:oracle}, their communication is
bounded by
\[ 
M_\ell \cdot \tO{\frac{k^{p-1}}{\alpha_\ell^2}} = \O{\frac{L \alpha_{\ell-1}^2}{\eta^2}} \cdot \tO{\frac{k^{p-1}}{\alpha_\ell^2}} = \tO{\frac{k^{p-1}}{\eps^2}},
\]
for our choices of $\eta = \Theta(\eps)$ and $L = \O{\log\left(\frac{1}{\eta}\right)} = \O{\log\left(\frac{1}{\eps}\right)}$.
The $M_0=\Theta(\eta^{-2})$ base-level instances contribute
\[
M_0\cdot\tO{k^{p-1}}
=\tO{\frac{k^{p-1}}{\eps^2}}.
\]
Summing across all $L$ levels yields a total sampling complexity of $\tO{\frac{k^{p-1}}{\eps^2}}$. 
Combining with the $\O{k}$ initialization cost, this gives the final expected communication bound of $\tO{k + \frac{k^{p-1}}{\eps^2}}$.
\end{proof}

\section{Distributed Monitoring Algorithm}
\label{sec:continuous}

In this section, we present our algorithm for the distributed monitoring model, where $k$ servers receive an oblivious, insertion-only data stream.
In \Cref{sec:continuous_oracle}, we give a continuous version of the approximate-max oracle, which samples the marginal $p$-mass of each incoming update.
Then in \Cref{sec:continuous_bias_reduction}, we show that this oracle has the same guarantee as its static counterpart, so that our bias-reduction framework applies as a black box, maintaining a $(1+\eps)$-approximation to $F^{(t)}$ at all times with $\tO{k+\frac{k^{p-1}}{\eps^2}}$ bits of communication.

We first describe how the sampling scale is maintained.
Recall that the $L_1$-of-$L_p$ sampling probabilities are normalized by the total local $p$-mass, which at time $t$ is $A^{(t)}=\sum_{i,j}\left(f_i^{(t)}(j)\right)^p$.
Unlike the global moment $F_p^{(t)}$, this quantity is additive across the servers, so it can be tracked with $\tO{k}$ bits of communication by a distributed count-tracking algorithm \cite{HuangYZ12}.
The coordinator thus maintains a value $\overline{A}$ satisfying $\overline{A}\le A^{(t)}<2\overline{A}$, and begins a new round whenever $A^{(t)}$ grows by a constant factor, so that there are only $\O{\log n}$ rounds throughout a stream of polynomial length.
We emphasize that all instances at all accuracy levels share this single round decomposition, so the $\O{k}$ synchronization cost is paid once per round rather than once per instance.

As in \Cref{sec:static}, for $m\in\{1,2,3\}$, let $g_i^{(m),(t)}=\frac{f_i^{(t)}}{\left(\be_i^{(m)}\right)^{1/p}}$ and $X_m^{(t)}=\max_i g_i^{(m),(t)}$, and define $Y^{(t)}=\prod_{m=1}^3\left(X_m^{(t)}\right)^{1/3}$, which is the estimator that our continuous oracle approximates at every time $t$.

\subsection{Continuous Marginal-Update Oracle}
\label{sec:continuous_oracle}
The difficulty in performing $L_1$-of-$L_p$ sampling in the monitoring model is that the appropriate sampling
probability changes after every update.  Rerunning the static sampler after
every update is clearly impossible, but simply retaining the original sample
is also insufficient: as a local frequency grows, the sampling probability
that would have been assigned to it by the static algorithm may become much
larger.
A natural fix is to resample an entry whenever its frequency grows by a factor of $1+\Theta(\alpha)$, but then one active entry may send $\Theta\left(\frac{\log m}{\alpha}\right)$ refresh messages, incurring an additional $\frac{1}{\alpha}$ factor in communication.

Instead of maintaining a sample of the current local coordinate, we treat every unit insertion as its own sampling opportunity.
We observe that later insertions into a heavy local coordinate contribute more to the $L_1$-of-$L_p$ norm, and therefore the global $L_p$ norm.
Intuitively, we should sample these updates with a higher probability.
When an update increases a local frequency of coordinate $i$ from $x-1$ to $x$, we assign it the marginal $p$-mass $\Delta_p(x-1):=x^p-(x-1)^p$ and sample it with probability $\min\left\{1,\frac{k^{p-1}\Delta_p(x-1)}{\alpha^2\overline{A}\be_i^{(m)}}\right\}$.
For example, the update from $8$ to $9$ receives score $9^p-8^p$, which is larger than the score of the update from $0$ to $1$.
Therefore, the sampling rule budgets more communication to later updates that are more important.
Note that, when an update is sampled, we only add $\frac{1}{\be_i^{1/p}}$ to $g_i$ during reconstruction, i.e., we only add the contribution of this sampled update but not the entire local coordinate, so the estimator is unbiased.

Recall from \Cref{lem:inverse_marginal} that these marginal masses telescope, and therefore the total sampling mass of the initialization together with all subsequent updates is exactly $A^{(t)}$, which is what allows the oracle to attain the same $\tO{\frac{k^{p-1}}{\alpha^2}}$ communication as in the static setting.
We present the formal algorithm in \Cref{alg:continuous_oracle}.

\begin{algorithm}[!ht]
\caption{Continuous $L_1$-of-$L_p$ sampling oracle (continuous version of \Cref{alg:rootmax})}
\label{alg:continuous_oracle}
\begin{algorithmic}[1]
\State \textbf{Input:} Accuracy parameter $\alpha \in (0,1)$, value
$\overline A$, and optionally a prescribed exponential triple
$\be^{(1)},\be^{(2)},\be^{(3)}$
\State \textbf{Output:} Continuous estimate $Y_\alpha^{(t)}$ of
$Y^{(t)}$
\State $\lambda \gets \Theta\left(\frac{k^{p-1}}{\alpha^2}\right)$,
$R \gets \Theta\left(\log\left(\frac{2n}{\alpha}\right)\right)$
\State If no triple is prescribed, generate three independent shared vectors
$\be^{(m)}\sim\operatorname{Exp}(1)^n$
\For{$m\in\{1,2,3\}$ and $r\in[R]$}
\State At the beginning $t_0$ of the round, server $j$ independently samples
every coordinate $i$ with probability
$\displaystyle p_{ij}^{(m),0}=\min\left\{1,
\frac{\lambda\left(f_i^{(t_0)}(j)\right)^p}
{\overline A\be_i^{(m)}}\right\}$
\State If sampled, send
$\displaystyle \frac{f_i^{(t_0)}(j)}
{p_{ij}^{(m),0}\left(\be_i^{(m)}\right)^{1/p}}$
to initialize $Z_{i,r}^{(m),(t_0)}$
\EndFor
\For{each item $i \in [n]$ received by server $j \in [k]$}
\State Compute the marginal $L_1$-of-$L_p$ norm
$\Delta_p(x-1)=x^p-(x-1)^p$ \Comment{\textcolor{darkred}{The update increases $f_i(j)$ from $x-1$ to $x$}}
\For{$m\in\{1,2,3\}$ and $r\in[R]$}
    \State Independently sample this update with probability
    $\displaystyle p_{i,j,x}^{(m),(t)}=\min\left\{1,
    \frac{\lambda\Delta_p(x-1)}{\overline A\be_i^{(m)}}\right\}$
    \State If sampled, send
    $\displaystyle \left(m,r,i,
    \frac{\left(\be_i^{(m)}\right)^{-1/p}}
    {p_{i,j,x}^{(m),(t)}}\right)$ to the coordinator
    \State Coordinator maintains
    $\displaystyle
    Z_{i,r}^{(m),(t)}=Z_{i,r}^{(m),(t_0)}+
    \sum_{\substack{\text{updates sampled}\\\text{after }t_0}}
    \frac{\left(\be_i^{(m)}\right)^{-1/p}}
    {p_{i,j,x}^{(m),(t)}}$
\EndFor
\EndFor
\State At a query time, set $\displaystyle
\widetilde U_\alpha^{(m),(t)}=
\left(\max_i\median_{r\in[R]}Z_{i,r}^{(m),(t)}\right)^{1/3}$
for every $m$
\State \textbf{Return:} $\displaystyle
Y_\alpha^{(t)}\gets\prod_{m=1}^3\widetilde U_\alpha^{(m),(t)}$
\end{algorithmic}
\end{algorithm}

We next present the theorem statement for our \Cref{alg:continuous_oracle}, which is the continuous version of \Cref{thm:oracle} and thus based on similar analysis.
We only consider the $L_1$-of-$L_p$ sampling algorithm within a round, such that $\overline A$ is a fixed input for each server satisfying $\overline A\le A^{(t)} <2\overline A$.

\begin{theorem}[Continuous version of \Cref{thm:oracle}] \label{thm:continuous_oracle}
At any time $t$, suppose that
$\overline A\le A^{(t)} = \sum_{i,j} \left(f_i^{(t)}(j)\right)^p
<2\overline A$.
Under the original exponential distribution,
$\Ex{Y^{(t)}}=C_{\text{root}}F^{(t)}$ and
$\Ex{\left(Y^{(t)}\right)^2}\le\O{\left(F^{(t)}\right)^2}$.
Conditioned on $\calR$, \Cref{alg:continuous_oracle} guarantees
$\Ex{\left|Y_\alpha^{(t)}-Y^{(t)}\right|^2\mid\calR}
\le\O{\alpha^2\left(F^{(t)}\right)^2}$.  Its expected communication is
$\tO{\frac{k^{p-1}}{\alpha^2}}$.
\end{theorem}
\begin{proof}
Fix an exponential vector
$\be$ satisfying $\calR$.  Let $t_0$ be the beginning of the current round.
The static $L_1$-of-$L_p$ initialization estimates the frequency present at
$t_0$, while the marginal samples estimate every subsequent unit update.
Consequently, we have $\Ex{Z_{i,r}^{(t)}\mid\be}=g_i^{(t)}$.
We next bound the variance.
Recall that we sample each coordinate $g_i(j)$ at the beginning and each update within the round, so we have
\[
\begin{aligned}
\Var\left(Z_{i,r}^{(t)}\mid\be\right)
&\le
\sum_{j:p_{ij}^{0}<1}
\frac{\left(g_i^{(t_0)}(j)\right)^2}{p_{ij}^{0}}
+
\frac{1}{\be_i^{2/p}}
\sum_j
\sum_{\substack{x=f_i^{(t_0)}(j)+1\\p_{i,j,x}^{(t)}<1}}^{f_i^{(t)}(j)}
\frac{1}{p_{i,j,x}^{(t)}}                                                        \\
&\le
\frac{\overline A}{\lambda}\be_i^{1-2/p}
\sum_j\left(
\left(f_i^{(t_0)}(j)\right)^{2-p}
+
\sum_{x=f_i^{(t_0)}(j)+1}^{f_i^{(t)}(j)}
\frac{1}{\Delta_p(x-1)}
\right)            .
\end{aligned}
\]
Applying \textbf{Part 2} of \Cref{lem:inverse_marginal} with
$a=f_i^{(t_0)}(j)$ and $b=f_i^{(t)}(j)-f_i^{(t_0)}(j)$ bounds the inner sum by
$\O{\left(f_i^{(t)}(j)-f_i^{(t_0)}(j)\right)^{2-p}}$, and hence by
$\O{\left(f_i^{(t)}(j)\right)^{2-p}}$.  Therefore,
\[\Var\left(Z_{i,r}^{(t)}\mid\be\right)
\le
\O{\frac{\overline A}{\lambda}\be_i^{1-2/p}
\sum_j\left(f_i^{(t)}(j)\right)^{2-p}} =
\O{\frac{\overline A}{\lambda}
\sum_j\left(g_i^{(t)}(j)\right)^{2-p}}.\]
By \Cref{lem:power_sum} with $q=2-p$,
\[
\sum_j\left(g_i^{(t)}(j)\right)^{2-p}
\le
k^{p-1}\left(g_i^{(t)}\right)^{2-p}.
\]
Since $\overline A\le A^{(t)}$ and
$\lambda=\Theta\left(\frac{k^{p-1}}{\alpha^2}\right)$, it follows that
\[
\Var\left(Z_{i,r}^{(t)}\mid\be\right)
\le
\O{\alpha^2A^{(t)}\left(g_i^{(t)}\right)^{2-p}}.
\]
Thus, we have derived the same conditional variance bound as in the proof of
\Cref{lem:oracle_error}, up to a constant factor.  The same median analysis,
first conditioned on $\be$ and then averaged over $\be$ conditioned on
$\calR$, gives
\[
\Ex{|\widetilde{U}_\alpha^{(t)} - (X^{(t)})^{1/3}|^2\mid\calR}
\le \O{\alpha^2 \left(F^{(t)}\right)^{2/3}}.
\]
The exact moment claims follow from \Cref{lem:max_stability}, exactly as in
\Cref{thm:oracle}.  Finally, applying the same three-copy product calculation from
the proof of \Cref{thm:oracle} gives
$\Ex{|Y_\alpha^{(t)}-Y^{(t)}|^2\mid\calR}
\le\O{\alpha^2(F^{(t)})^2}$.

For communication, let
$s_1,\ldots,s_N$ consist of the initialization scores
$\left(f_i^{(t_0)}(j)\right)^p$ and all marginal scores $\Delta_p(x-1)$ arriving
during the round.  By \textbf{Part 1} of \Cref{lem:inverse_marginal}, these
scores telescope, so
\[
S:=\sum_{a=1}^Ns_a=A^{(t)}<2\overline A,
\qquad
N\le nk+m.
\]
Each marginal difference is sampled with probability
$\min\left\{1,\frac{\lambda s_a}{\overline A\be_{i(a)}}\right\}$.
Since $S<2\overline A$, \Cref{lem:exp:min:1} and the entropy calculation in
the proof of \Cref{lem:oracle_comm} bound the expected number of reports in
one repetition by $\O{\lambda\log(nk+m)}$.
Finally, the algorithm performs
$R=\Theta\left(\log\left(\frac{2n}{\alpha}\right)\right)$ independent repetitions,
and $\lambda = \Theta\left(\frac{k^{p-1}}{\alpha^2}\right)$, yielding
the expected communication bound
\[
R\cdot\O{\lambda\log(nk+m)}
=\tO{\frac{k^{p-1}}{\alpha^2}}.
\]
The three exponential copies change this bound only by a constant factor.
Note that the above term upper bounds the total communication within a round, and thus, it holds for any time $t$ in this round.
\end{proof}

\subsection{Bias Reduction via Telescoping in the Continuous Model}
\label{sec:continuous_bias_reduction}

By \Cref{thm:continuous_oracle}, the continuous approximate-max oracle has exactly the same guarantee as the static one: at every time $t$ it approximates $Y^{(t)}$ with mean-square error $\O{\alpha^2\left(F^{(t)}\right)^2}$, using $\tO{\frac{k^{p-1}}{\alpha^2}}$ bits of communication.
Consequently, our bias-reduction framework applies as a black box, and \Cref{alg:continuous_bias_reduction} is obtained from \Cref{alg:static_bias_reduction} by replacing every static oracle call with a continuous one, using the same accuracy levels $\alpha_\ell$ and sample counts $M_0,M_\ell$ as in \Cref{sec:static_bias_reduction}.
The fine and the coarse copies of a pair still share the same exponential triple, so they still approximate the same $Y^{(t)}$, and the bias and variance analysis of \Cref{thm:main_static} can be extended to the continuous version.

\begin{algorithm}[!ht]
\caption{Algorithm for bias reduction via telescoping (continuous version of \Cref{alg:static_bias_reduction})}
\label{alg:continuous_bias_reduction}
\begin{algorithmic}[1]
\State \textbf{Input:} Vector $f(j)\in \mathbb{R}^n$ at each server $j\in[k]$ induced by a distributed stream
\State \textbf{Output:} Estimate $\widehat{F}^{(t)}$ of the global $L_p$ norm at all times $t$
\State $\eta \gets \Theta\left(\eps\right)$. Define accuracy levels $\alpha_\ell = 2^{-\ell-2}$ for $\ell\in\{0,\ldots,L\}$, where $L = \min\{\ell : \alpha_\ell \le \eta\}$. Set $M_0 = \Theta(\eta^{-2})$ and $M_\ell =\Theta\left(\frac{L \alpha_{\ell-1}^2}{\eta^2}\right)$
\State Coordinator broadcasts the shared random seed for exponential scaling
\State The system keeps a $1.01$-approximation $\widehat{A}^{(t)}$ to $A^{(t)} = \sum_{i,j}\left(f_i^{(t)}(j)\right)^p$ at all times \Comment{\textcolor{darkred}{For instance, run the distributed monitoring count-tracking algorithm in \cite{HuangYZ12}}}
\For{whenever $\widehat{A}^{(t)}$ increases by a factor of $1.5$}
\State Coordinator initiates a new round and informs each server
$\overline{A}=\widehat{A}^{(t)}/1.01$
\State Run $M_0$ independent copies of \Cref{alg:continuous_oracle} at
accuracy $\alpha_0$ to obtain $Y_{\alpha_0}^{(s),(t)}$
\For{$\ell \in \{1,\ldots,L\}$}
    \State For each $s\in[M_\ell]$, run fine and coarse copies of
    \Cref{alg:continuous_oracle} at accuracies $\alpha_\ell$ and
    $\alpha_{\ell-1}$ using the same exponential triple
    \State Set $\Delta_\ell^{(s),(t)}\gets
    Y_{\alpha_\ell}^{(s),(t)}-Y_{\alpha_{\ell-1}}^{(s),(t)}$
\EndFor
\State Define the telescoping estimate as:
\[ \widehat{\mu}^{(t)} = \frac{1}{M_0} \sum_{s=1}^{M_0} Y_{\alpha_0}^{(s),(t)} + \sum_{\ell=1}^L \frac{1}{M_\ell} \sum_{s=1}^{M_\ell} \Delta_\ell^{(s),(t)} \]
\State \textbf{Return:} $\widehat{F}^{(t)} = \max\left\{0, \frac{\widehat{\mu}^{(t)}}{C_{\text{root}}}\right\}$
\EndFor
\end{algorithmic}
\end{algorithm}

We state the formal guarantee of \Cref{alg:continuous_bias_reduction}.
\begin{theorem}[Distributed monitoring $L_p$ norm estimator for $1<p<2$] \label{thm:main_continuous}
    In the distributed monitoring model, there is an algorithm that maintains a $(1 + \eps)$-approximation to the $L_p$ norm at all times $t$ with high probability. The expected communication across the entire stream is bounded by $\tO{k + \frac{k^{p-1}}{\eps^2}}$.
\end{theorem}
\begin{proof}
    \textbf{Accuracy:} Fix an arbitrary time $t$ and condition on $\calR$.
    In every correction, the fine and coarse copies share the same
    $Y^{(t)}$.  Hence \Cref{thm:continuous_oracle} gives
    $\Ex{|\Delta_\ell^{(t)}|^2\mid\calR}
    \le\O{\alpha_{\ell-1}^2(F^{(t)})^2}$, exactly as in the proof of
    \Cref{thm:main_static}.  Therefore, $\widehat{F}^{(t)}$ is a
    $(1+\eps)$-approximation of $F^{(t)}$ with constant probability
    conditioned on $\calR$.
    Taking the median over $\O{\log n}$ independent copies of \Cref{alg:continuous_bias_reduction} amplifies the success probability to $1-\frac{1}{\poly(n)}$, guaranteeing correctness simultaneously for all times $t$ in the stream via a union bound, assuming that the stream length is $m=\poly(n)$.
    Finally, adding $\PPr{\calR^c}\le\frac{1}{\poly(n)}$ preserves the
    claimed unconditional high-probability guarantee.

    \textbf{Communication:} Within each round, the communication bound in
    \Cref{thm:continuous_oracle} and the calculation in the proof of
    \Cref{thm:main_static} give cost
    $\tO{\frac{k^{p-1}}{\eps^2}}$.
    Since the stream has polynomial length, $A^{(t)}=\sum_{i,j}\left(f_i^{(t)}(j)\right)^p$ increases by a factor of $1.4$ only $\O{\log n}$ times throughout the stream.
    Because the system maintains a $1.01$-approximation $\widehat{A}^{(t)}$ to $A^{(t)}$ at all times, $\widehat{A}^{(t)}$ increases by a factor of $1.5$ only $\O{\log n}$ times.
    Thus, there are at most $\O{\log n}$ rounds.
    
    Additionally, it takes $\tO{k}$ communication to run the count-tracking algorithm (c.f., \cite{HuangYZ12}), and it takes another $\tO{k}$ to broadcast the updated $\overline{A}$ at the beginning of each round.
    Thus, the total communication across the entire stream is at most $\tO{k + \frac{k^{p-1}}{\eps^2}}$.
\end{proof}

\section{Adversarially Robust Distributed Monitoring Algorithm}
\label{sec:rob}

In this section, we present our adversarially robust distributed monitoring algorithm.
In \Cref{sec:robust_framework}, we recall the difference-estimator framework of \cite{WoodruffZ21b} and its distributed version \cite{Lin0W0Z26}.
In \Cref{sec:static_difference_estimator}, we construct a static difference estimator for $F_p$ with $1<p<2$, by introducing a difference-aware $L_1$-of-$L_p$ sampling oracle and then applying our bias-reduction framework to it.
In \Cref{sec:continuous_difference_estimator}, we give the corresponding continuous difference estimator.
Finally, in \Cref{sec:robust_algorithm}, we combine the new subroutines with the framework to prove \Cref{thm:informal-robust}.

\subsection{Difference-Estimator Framework}
\label{sec:robust_framework}

We begin by recalling why an oblivious randomized algorithm can fail against an adaptive adversary.
The analysis of a randomized algorithm argues that, for each \emph{fixed} input, its output is accurate with high probability over the algorithm's randomness.
Once the adversary observes the published estimates, the input at time $t$ becomes a function of the algorithm's randomness, so the two are no longer independent and the guarantee is invalid.
For a concrete example, consider an algorithm that discards one entry of its sketch: an adversary who learns which entry was discarded can place all subsequent updates there, and the algorithm never sees them again.

\paragraph{Sketch switching framework.}
The solution of \cite{BenEliezerJWY20} is to hide the randomness by publishing fewer answers.
We assume that the target function $F(\cdot)$ is monotone with respect to each coordinate in the vector.
Here, $F(\cdot)$ is a general function and is not restricted to the $F_p$ moment estimation problem.
Since we only need a $(1+\eps)$-approximation, our output has to change only $\O{\frac1\eps}$ times before the function value doubles.
Sketch switching therefore maintains $\Theta\left(\frac1\eps\right)$ independent instances of an oblivious algorithm, publishes the estimate of the current instance while holding it fixed, and advances to the next instance only when the true value has grown by a $(1+\Theta(\eps))$-factor.
Each instance is thus revealed exactly once and then retired, so the input that any instance ever processes is independent of that instance's own randomness, and the oblivious guarantee applies to it.
The drawback is that all $\Theta\left(\frac1\eps\right)$ copies are maintained simultaneously, so the communication is $\frac1\eps$ times that of the oblivious algorithm.
For $F_p$ estimation with $1<p<2$, this would give a suboptimal $\tO{\frac{k}{\eps}+\frac{k^{p-1}}{\eps^3}}$ bits of communication.

\paragraph{Difference estimator framework.}
\cite{WoodruffZ21b} observed that instances in the sketch switching framework perform redundant work, since each of them estimates the entire moment from scratch up to a $(1+\eps)$-multiplicative factor, even though two consecutively published values differ by only an $\eps$-fraction.
And since we only require an $\eps F$ additive error in total, we in fact only need to estimate their difference up to a constant-multiplicative factor.
Formally, we freeze the frequency vector $u$ at a checkpoint together with an estimate of $F(u)$, and thereafter estimate only the \emph{increment} $F(u+v)-F(u)$ contributed by the updates $v$ after the checkpoint.
Then if the increment is promised to be at most a $\gamma$-fraction of $F(u)$, it suffices to estimate the increment within a relative error of $\frac{\eps}{\gamma}$, ensuring an $\eps F$ additive error.
We now state this formally.

\begin{definition}[Difference estimator, \cite{WoodruffZ21b,Lin0W0Z26}]
\label{def:robust_difference_estimator}
Let $S$ be a distributed insertion-only stream and let $F$ be a nonnegative
monotone function of its global frequency vector.  Fix a splitting time
$t_0$, let $u$ be the frequency vector before $t_0$, and let $v^{(t)}$ be the
frequency vector induced by the updates after $t_0$ and through time $t$.
Let $0<\eta\le1$ and $0<\gamma\le C$, where $C$ is some fixed constant. Suppose that $F\left(u+v^{(t)}\right)-F(u)\le\gamma F(u)$ and $F\left(v^{(t)}\right)\le\gamma F(u)$.
A $(\gamma,\eta)$-difference estimator returns an estimate
$\widehat D^{(t)}$ satisfying
\[
\left|\widehat D^{(t)}-
\left(F\left(u+v^{(t)}\right)-F(u)\right)\right|
\le\eta F(u)
\]
with high probability.  It is called \emph{static} when $v$ is fixed and only
one estimate is requested.  It is called \emph{continuous} when $v^{(t)}$
evolves and the guarantee holds simultaneously at all active query times.
We remark that $\eta$ is taken to be $\frac{\eps}{\polylog \left(\frac{1}{\eps}\right)}$ in the following sections.
\end{definition}


We also need the following double detector that partitions the stream into rounds where the value of $F$ grows by only a constant factor.

\begin{definition}[Double detector, \cite{Lin0W0Z26}]
\label{def:double_detector}
An $\eta$-double detector is a distributed algorithm that partitions a
monotone stream into factor-two rounds.  When the next power-of-two scale is
reached, it must raise a flag at a stopping time $t^\star$ such that, for some
integer $a$,
\[
0.99\cdot2^a
\le F\left(f^{(t^\star)}\right)
\le1.01\cdot2^a,
\]
and at that time it returns a $(1+\eta)$-approximation $Z_a$ to
$F\left(f^{(t^\star)}\right)$ with high probability.  The detector is retired
at the flag, and a fresh detector is used for the next round.
\end{definition}

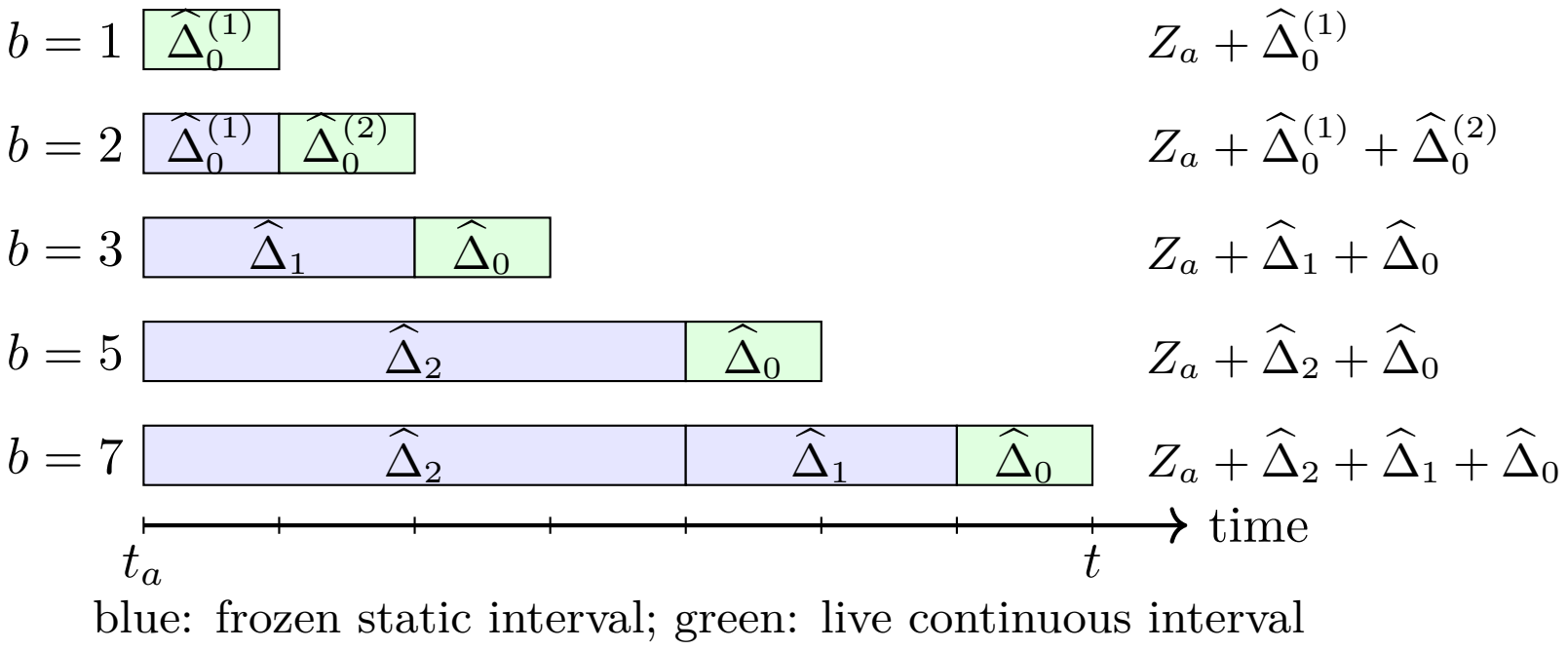
\begin{figure}[!ht]
\centering
\begin{tikzpicture}[x=0.92cm,y=0.72cm,font=\small]
\node[left] at (0,4.66) {$b=1$};
\draw[fill=green!12] (0,4.38) rectangle (1,4.94);
\node[font=\footnotesize] at (0.5,4.66) {$\widehat\Delta_0^{(1)}$};
\node[right,font=\footnotesize] at (7.25,4.66) {$Z_a+\widehat\Delta_0^{(1)}$};

\node[left] at (0,3.68) {$b=2$};
\draw[fill=blue!10] (0,3.40) rectangle (1,3.96);
\node[font=\footnotesize] at (0.5,3.68) {$\widehat\Delta_0^{(1)}$};
\draw[fill=green!12] (1,3.40) rectangle (2,3.96);
\node[font=\footnotesize] at (1.5,3.68) {$\widehat\Delta_0^{(2)}$};
\node[right,font=\footnotesize] at (7.25,3.68) {$Z_a+\widehat\Delta_0^{(1)}+\widehat\Delta_0^{(2)}$};

\node[left] at (0,2.70) {$b=3$};
\draw[fill=blue!10] (0,2.42) rectangle (2,2.98);
\node[font=\footnotesize] at (1,2.70) {$\widehat\Delta_1$};
\draw[fill=green!12] (2,2.42) rectangle (3,2.98);
\node[font=\footnotesize] at (2.5,2.70) {$\widehat\Delta_0$};
\node[right,font=\footnotesize] at (7.25,2.70) {$Z_a+\widehat\Delta_1+\widehat\Delta_0$};

\node[left] at (0,1.72) {$b=5$};
\draw[fill=blue!10] (0,1.44) rectangle (4,2.00);
\node[font=\footnotesize] at (2,1.72) {$\widehat\Delta_2$};
\draw[fill=green!12] (4,1.44) rectangle (5,2.00);
\node[font=\footnotesize] at (4.5,1.72) {$\widehat\Delta_0$};
\node[right,font=\footnotesize] at (7.25,1.72) {$Z_a+\widehat\Delta_2+\widehat\Delta_0$};

\node[left] at (0,0.74) {$b=7$};
\draw[fill=blue!10] (0,0.46) rectangle (4,1.02);
\node[font=\footnotesize] at (2,0.74) {$\widehat\Delta_2$};
\draw[fill=blue!10] (4,0.46) rectangle (6,1.02);
\node[font=\footnotesize] at (5,0.74) {$\widehat\Delta_1$};
\draw[fill=green!12] (6,0.46) rectangle (7,1.02);
\node[font=\footnotesize] at (6.5,0.74) {$\widehat\Delta_0$};
\node[right,font=\footnotesize] at (7.25,0.74) {$Z_a+\widehat\Delta_2+\widehat\Delta_1+\widehat\Delta_0$};

\draw[->,thick] (0,0.08)--(7.7,0.08) node[right] {time};
\foreach \x in {0,...,7} \draw (\x,0.16)--(\x,0);
\node[below] at (0,0.08) {$t_a$};
\node[below] at (7,0.08) {$t$};
\node[align=center,font=\footnotesize] at (4.1,-0.82)
    {blue: frozen static interval; green: live continuous interval};
\end{tikzpicture}
\caption{Binary stitching inside one round in the difference-estimator
frameworks of \cite{WoodruffZ21b,Lin0W0Z26}. Here, $b$ is the counter for completed blocks.}
\label{fig:robust_difference_framework}
\end{figure}

Since $F$ changes by a factor of two only $\O{\log n}$ times over a stream of polynomial length, this yields $\O{\log n}$ rounds, and within round $a$ the reported value $Z_a$ serves as a fixed reference scale.
Within a round, the stream is divided into blocks over which $F$ grows by $\Theta(\eps Z_a)$, and since $F$ only doubles in a round, there are $\O{\frac1\eps}$ such blocks.
Then let $\beta=\O{\log\frac{1}{\eps}}$ and $\gamma_r=2^{\beta-r}\eps$ for $1\le r\le\beta$, and let $v_{\le r}$ denote the updates in the round through the end of block $r$.
Recall that the framework decomposes the increment into the binary expression:
\[
F(u+v) = F(u) + \sum_{r=1}^{\beta} D\left(u+v_{\le r-1}, v_{\le r}-v_{\le r-1}\right),
\]
where the $r$-th term satisfies $D\left(u+v_{\le r-1}, v_{\le r}-v_{\le r-1}\right)\approx\gamma_r Z_a$, i.e., it contains $2^{\beta-r}$ blocks of size $\Theta(\eps Z_a)$, and it is estimated to within a $\left(1+\frac{\eps}{\gamma_r\beta}\right)$-factor.
We illustrate the decomposition in \Cref{fig:robust_difference_framework}.

At the beginning of the round (when $b=1$), a continuous $(\eps,\eta)$-difference estimator is active.
When the increment reaches $\eps Z_a$, the algorithm moves to the next block and broadcasts the end time of block $1$ to all servers.
Next, when $b=2$, the algorithm uses a static $(\eps,\eta)$-difference estimator to estimate the first block $\widehat{\Delta}_0^{(1)}$ and a continuous $(\eps,\eta)$-difference estimator to estimate the second block $\widehat{\Delta}_0^{(2)}$.
Here, the static difference estimator in the first block is called with fresh randomness, since the previous continuous difference estimator revealed its estimate to the adversary and was frozen at the end of $b=1$.
This ensures the robustness of the framework.
When $b=3$, the algorithm performs the aforementioned binary decomposition to call a static $(2\eps,\eta)$-difference estimator and a continuous $(\eps,\eta)$-difference estimator, and cases $b=5$ and $b=7$ follow a similar rule.
We remark that in this framework, only the base-level difference estimator needs to be continuous, so we only need to construct the static version for $\gamma \ge \Theta(\eps)$.

Note that we call the level-$r$ difference estimator $\O{\frac{1}{\gamma_r}}$ times within a round, so if one level-$r$ instance uses $\tO{k+\frac{\gamma_r k^{p-1}}{\eps^2}}$ communication, then level $r$ costs $\tO{\frac{k}{\gamma_r}+\frac{k^{p-1}}{\eps^2}}$ in total, and summing over the $\beta=\O{\log\frac{1}{\eps}}$ levels gives $\tO{\frac{k}{\eps}+\frac{k^{p-1}}{\eps^2}}$.
The framework is robust as every instance receives fresh randomness and is frozen once an estimate depending on its seed is revealed.
Importantly, each instance of difference estimator does not need to be robust, as it is only revealed once in the stream.
All difference estimators are oblivious in the following sections.
Please refer to \cite{WoodruffZ21b,Lin0W0Z26} for the detailed implementation of the difference-estimator framework.

We now state the guarantee of the difference-estimator framework in \Cref{thm:robust_difference_framework}, which is used as a black box in the following sections.
We define the factor-two flip number $\lambda_{1,m}(F)$ as the maximum number of factor-two changes of $F$ during a stream of length $m$, e.g., it is $\O{\log n}$ for the frequency moment estimation problem.

\begin{theorem}[Difference-estimator framework,
\cite{WoodruffZ21b,Lin0W0Z26}]
\label{thm:robust_difference_framework}
Let $0<\eps\le\frac{1}{2}$, let $m=\poly(n)$, and suppose
$\lambda_{1,m}(F)=\O{\log n}$.  Suppose the following three distributed
protocols are available:
\begin{itemize}
    \item an $(\eps,\eta)$-continuous difference estimator with communication
    $\frac{1}{\eps}G_1(n,k,\eps)+G_2(n,k,\eta)$;

    \item for every $\eps\le\gamma$ with $\gamma$ bounded by a fixed absolute
    constant, a $(\gamma,\eta)$-static difference estimator with communication
    $\frac{\gamma}{\eps^2}G_1(n,k,\eta)+G_2(n,k,\eta)$;

    \item an $\eta$-double detector with communication
    $\frac{1}{\eps^2}H_1(n,k,\eta)+H_2(n,k,\eta)$.
\end{itemize}
Then there is an adversarially robust protocol that maintains a
$(1+\eps)$-approximation to $F$ at all times with high probability.  For
$\eta=\Theta\left(\frac{\eps}{\log\left(1/\eps\right)}\right)$, its total
communication is the sum of
\[
\begin{aligned}
&\O{\frac{\log n}{\eps^2}
H_1\left(n,k,\frac{\eps}{100}\right)
+\log n\,H_2\left(n,k,\frac{\eps}{100}\right)}+\\
&\O{\frac{\log n\log^3\left(\frac{1}{\eps}\right)}{\eps^2}
G_1(n,k,\eta)
+\frac{\log n\log\left(\frac{1}{\eps}\right)}{\eps}G_2(n,k,\eta)}.
\end{aligned}
\]
and
\[
\O{\frac{k}{\eps}\log^2 n\log\left(\frac{1}{\eps}\right)}.
\]
We remark that if the three displayed subroutine costs are expected costs, the resulting communication bound is an expected bound as well.
\end{theorem}

In the above formula, the first term is the total communication to perform the double detectors; the second term is the total communication to perform the difference estimators; and the third term is the total communication required for broadcasting the end of each round and each block.
In the following sections, we fix the function $F(\cdot):=F_p(\cdot)$ and show that
$G_1(n,k,\eta)=H_1(n,k,\eta)=\tO{k^{p-1}}
$ and $G_2(n,k,\eta)=H_2(n,k,\eta)=\tO{k}$, leading to our $\tO{\frac{k}{\eps}+\frac{k^{p-1}}{\eps^2}}$ robust algorithm.



\subsection{A Static Difference Estimator}
\label{sec:static_difference_estimator}

We now construct the static difference estimator required by \Cref{thm:robust_difference_framework}.
We begin by defining important notations used in our analysis.
Each server $j\in[k]$ stores $u(j),v(j)\in\mathbb{R}_{\ge 0}^n$.  
Let
\[
u_i=\sum_{j=1}^k u_i(j),
\qquad
v_i=\sum_{j=1}^k v_i(j),
\qquad
F^p=F_p(u)=\sum_{i=1}^n u_i^p,
\]
and let
\[
d_i=\left(u_i+v_i\right)^p-u_i^p,
\qquad
D=D_p(u,v)=\sum_{i=1}^n d_i.
\]
We use $F$ to denote the $L_p$ norm above to be consistent with the previous sections.
For every server-coordinate pair, define the local score
\[
w_{ij}
=
\gamma u_i(j)^p
+\left(u_i(j)+v_i(j)\right)^p-u_i(j)^p,
\qquad
W=\sum_{i=1}^n\sum_{j=1}^k w_{ij}.
\]
Recall that in \Cref{sec:robust_technical_overview}, simply sampling with respect to the local coordinate-wise difference is insufficient to recover all important entries for the difference.
Thus, the score $w_{ij}$ mixes the contribution of the local prefix term $u_i(j)$ and the local coordinate-wise difference.
We first present a lemma that bounds the sum of the scores.

\begin{lemma}[Local score mass]
\label{lem:static_difference_mass}
Suppose $D\le\gamma F^p$.  Then the following statements hold.
\begin{itemize}
    \item \textbf{Part 1:} The local baseline and marginal masses satisfy
    \[
    \sum_{i,j}u_i(j)^p\le F^p,
    \qquad
    \sum_{i,j}
    \left(\left(u_i(j)+v_i(j)\right)^p-u_i(j)^p\right)
    \le D,
    \]
    and
    \[
    \left(u_i(j)+v_i(j)\right)^p-u_i(j)^p\ge v_i(j)^p
    \]
    for every $(i,j)$.

    \item \textbf{Part 2:} The total score satisfies
    \[
    W\le\gamma F^p+D\le2\gamma F^p.
    \]

    \item \textbf{Part 3:} The exact score mass also gives the computable upper bounds
    \[
    \gamma F^p\le k^{p-1}W
    \qquad\text{and}\qquad
    D\le k^{p-1}W.
    \]
\end{itemize}
\end{lemma}

\begin{proof}
The first inequality in \textbf{Part 1} follows from superadditivity of
$x^p$ on $\mathbb{R}_{\ge0}$.
For the second inequality, fix a coordinate $i$ and an ordering of the
servers.  Since $\phi(x)=\left(x+b\right)^p-x^p$ is nondecreasing for every
fixed $b\ge0$, the local marginal at server $j$ is at most
\[
\left(u_i+\sum_{t<j}v_i(t)+v_i(j)\right)^p
-\left(u_i+\sum_{t<j}v_i(t)\right)^p.
\]
Summing over $j$ telescopes to $d_i$, and then summing over $i$ proves the
claim.  The last inequality in \textbf{Part 1} follows from
$\left(x+y\right)^p\ge x^p+y^p$.

\textbf{Part 2} follows immediately from \textbf{Part 1} and $D\le\gamma F^p$.  Finally,
Jensen's inequality gives
\[
F^p
=\sum_i\left(\sum_j u_i(j)\right)^p
\le k^{p-1}\sum_{i,j}u_i(j)^p
\le\frac{k^{p-1}W}{\gamma}.
\]
Multiplying by $\gamma$ and using $D\le\gamma F^p$ proves \textbf{Part 3}.
\end{proof}

The servers compute $W$ once before any oracle calls: each server sends
$\sum_i w_{ij}$ to the coordinator, and the coordinator sums these values and
broadcasts $W$.  This costs $\tO{k}$ communication and is reused at every
accuracy level and in every call of \Cref{alg:static_difference_bias_reduction}.

As we discussed in \Cref{sec:robust_technical_overview}, we build the estimator from the max-stability of exponential variables: after scaling, the maximum of the scaled coordinate-wise differences embeds the increment $D_p(u,v)$ into an $L_\infty$ quantity, in exactly the way that the scaled maximum embeds $F_p$ in \Cref{sec:static}, and the same three-copy geometric mean of these maxima is an unbiased estimator of $D_p(u,v)$.
In particular, for $x,z\ge0$, write
\[
h(x,z)=\left(x+z\right)^p-x^p.
\]
For one fixed exponential vector $\be$, we use throughout the notation
\[
x_i(j)=\frac{u_i(j)}{\be_i^{1/p}},
\qquad
x_i=\sum_jx_i(j)=\frac{u_i}{\be_i^{1/p}},
\]
\[
z_i(j)=\frac{v_i(j)}{\be_i^{1/p}},
\qquad
z_i=\sum_jz_i(j)=\frac{v_i}{\be_i^{1/p}},
\qquad
q_i=h(x_i,z_i)=\frac{d_i}{\be_i}.
\]
That is, $x$ and $z$ are the scaled vectors of the vectors $u,v$, respectively, at the two endpoints of the interval we consider, and $q:=h(x,z)$ is the scaled difference vector.
Then our goal is to estimate $\max_i q_i = \frac{D}{E}$, where $E$ is an independent exponential random variable.
Since we are now estimating the $L_1$ norm of the difference vector, the normalizing constant of the geometric-mean estimator is $C_{\text{geo}}:=\Gamma\left(\frac23\right)^3$, i.e., the constant of \Cref{thm:fp_geometric_mean_est} with $p=1$.

The target is then approximated by a difference-aware version of $L_1$-of-$L_p$ sampling.
To this end, we sample a pair $(i,j)$ with probability proportional to $w_{ij}$, then we compute an estimate for each of the two endpoints $x$ and $z$ by the rescaled sum of the samples, and finally we output $h(\widehat{x},\widehat{z})$.
We present our algorithm in \Cref{alg:static_difference_oracle}.

\begin{algorithm}[!ht]
\caption{Difference-aware $L_1$-of-$L_p$ sampling oracle}
\label{alg:static_difference_oracle}
\begin{algorithmic}[1]
\State \textbf{Input:} Local vectors $u(j),v(j)$, the precomputed scores
$w_{ij}$ and $W$, granularity $\gamma$, and accuracy $0<\alpha\le\gamma$
\State \textbf{Output:} One estimate $Y_\alpha$ of $D_p(u,v)$
\State $\displaystyle
\lambda\gets\Theta\left(\frac{\gamma k^{p-1}}{\alpha^2}\right)$ and let
$R$ be an odd integer in
$\displaystyle
\Theta\left(\log\left(\frac{2n\gamma}{\alpha}\right)\right)$
\For{$m\in\{1,2,3\}$}
    \State Generate a public vector
    $\be^{(m)}\sim\operatorname{Exp}(1)^n$
    \State For every $(i,j)$, set
    \[
    p_{ij}^{(m)}
    =
    \min\left\{
    1,
    \frac{\lambda w_{ij}}{W\be_i^{(m)}}
    \right\}
    \]
    \For{$r\in[R]$}
        \State Each server $j$ independently samples every coordinate $i$
        with probability $p_{ij}^{(m)}$ and, if sampled, reports
        $(m,r,i,u_i(j),v_i(j))$
        \State For every $i$, the coordinator forms
        \[
        \widehat x_{i,r}^{(m)}
        =
        \sum_{j:\,i\text{ sampled at }j}
        \frac{u_i(j)}
        {p_{ij}^{(m)}\left(\be_i^{(m)}\right)^{1/p}},
        \qquad
        \widehat z_{i,r}^{(m)}
        =
        \sum_{j:\,i\text{ sampled at }j}
        \frac{v_i(j)}
        {p_{ij}^{(m)}\left(\be_i^{(m)}\right)^{1/p}}
        \]
        \State $\displaystyle
        \widehat q_{i,r}^{(m)}
        \gets
        h\left(\widehat x_{i,r}^{(m)},\widehat z_{i,r}^{(m)}\right)$
    \EndFor
    \State For every $i$, set
    \[
    \widetilde q_i^{(m)}
    \gets
    \operatorname{median}_{r\in[R]}\widehat q_{i,r}^{(m)}
    \]
    \State $\displaystyle
    \widetilde M_\alpha^{(m)}\gets\max_{i\in[n]}\widetilde q_i^{(m)}$
\EndFor
\State \textbf{Return:}
$\displaystyle
Y_\alpha
\gets
\frac{1}{C_{\text{geo}}}
\prod_{m=1}^3
\left(\widetilde M_\alpha^{(m)}\right)^{\frac{1}{3}}$
\end{algorithmic}
\end{algorithm}

In \Cref{alg:static_difference_oracle}, the two endpoint estimates use the same sample, and $h$ is applied before the
median.  
Thus the subtraction is coupled within every repetition. 
Note that using a similar variance analysis as in \Cref{sec:static_oracle} gives good error bounds for both endpoints.
However, this does not directly imply the correctness of our algorithm, as $h(x,z)$ incurs nonlinear terms in the error.
Despite the complicated algebraic calculation in the rest of this section, the idea is pretty intuitive: we use the mean value theorem and the triangle inequality to control the nonlinear terms, so the main goal is to bound the partial derivatives of $h$.
To begin with, the next lemma shows the scalar inequalities needed to pass from endpoint error to difference error.

\begin{lemma}[Auxiliary inequalities]
\label{lem:static_difference_map}
For all $x,z\ge0$, the following statements hold.
\begin{itemize}
    \item \textbf{Part 1:}
    \[
    h(x,z)\asymp_p x^{p-1}z+z^p.
    \]

    \item \textbf{Part 2:}
    \[
    h_x(x,z)^2x^{2-p}\le\O{h(x,z)}.
    \]

    \item \textbf{Part 3:}
    \[
    h_z(x,z)^2z^{2-p}
    \le
    \O{\left(x^p\right)^{p-1}h(x,z)^{2-p}+h(x,z)}.
    \]

    \item \textbf{Part 4:} If $0\le x'\le16x$, then
    \[
    \left|h(x',z)-h(x,z)\right|^2
    \le\O{x^ph(x,z)}.
    \]

    \item \textbf{Part 5:} If $0\le z'\le16z$, then
    \[
    \left|h(x,z')-h(x,z)\right|\le\O{h(x,z)},
    \]
    and
    \[
    h(x,z)^2
    \le
    \O{z^p\left(
    \left(x^p\right)^{p-1}h(x,z)^{2-p}+h(x,z)
    \right)}.
    \]
\end{itemize}
\end{lemma}

\begin{proof}
The identity
\[
h(x,z)=p\int_0^z\left(x+t\right)^{p-1}\,dt
\]
implies
\[
h(x,z)\ge p x^{p-1}z,
\qquad
h(x,z)\ge z^p,
\qquad
h(x,z)\le p x^{p-1}z+z^p,
\]
where the upper bound uses
$\left(x+t\right)^{p-1}\le x^{p-1}+t^{p-1}$.  This proves \textbf{Part 1}.  We prove
the remaining parts by considering the two possible orders of $x$ and $z$;
the boundary cases follow directly.

Suppose first that $z\le x$.  By \textbf{Part 1},
\[
h(x,z)\asymp_p x^{p-1}z,
\qquad
h_x(x,z)\le\O{x^{p-2}z},
\qquad
h_z(x,z)\le\O{x^{p-1}}.
\]
Consequently,
\[
h_x(x,z)^2x^{2-p}
\le\O{x^{p-2}z^2}
\le\O{x^{p-1}z}
\le\O{h(x,z)},
\]
and
\[
h_z(x,z)^2z^{2-p}
\le\O{x^{2p-2}z^{2-p}}
\asymp_p
\left(x^p\right)^{p-1}h(x,z)^{2-p}.
\]
This proves \textbf{Parts 2} and \textbf{3} in this case.  If $x'\le16x$, \textbf{Part 1} gives
$h(x',z)\le\O{h(x,z)}$.  Since $h(x,z)\le\O{x^p}$, this proves \textbf{Part 4}.
Likewise, $z'\le16z$ implies $h(x,z')\le\O{h(x,z)}$, which proves the
first claim in \textbf{Part 5}.  Finally,
\[
z^p\left(x^p\right)^{p-1}h(x,z)^{2-p}
\asymp_p x^{2p-2}z^2
\asymp_p h(x,z)^2,
\]
which proves the second claim in \textbf{Part 5}.

Suppose next that $z>x$.  \textbf{Part 1} gives $h(x,z)\asymp_p z^p$, while
\[
h_x(x,z)\le\O{z^{p-1}}
\qquad\text{and}\qquad
h_z(x,z)\le\O{z^{p-1}}.
\]
Therefore,
\[
h_x(x,z)^2x^{2-p}
\le\O{z^p\left(\frac{x}{z}\right)^{2-p}}
\le\O{h(x,z)},
\]
and $h_z(x,z)^2z^{2-p}\le\O{h(x,z)}$.  This proves \textbf{Parts 2} and \textbf{3}.
For \textbf{Part 4}, concavity of $s\mapsto s^{p-1}$ implies
\[
h_x(s,z)
=p\left(\left(s+z\right)^{p-1}-s^{p-1}\right)
\le pz^{p-1}
\]
for every $s\ge0$.  The mean value theorem therefore gives
\[
\left|h(x',z)-h(x,z)\right|
\le\O{xz^{p-1}},
\]
and hence
\[
\left|h(x',z)-h(x,z)\right|^2
\le\O{x^2z^{2p-2}}
\le\O{x^pz^p}
\le\O{x^ph(x,z)}.
\]
If $z'\le16z$, then both $h(x,z')$ and $h(x,z)$ are at most
$h(x,16z)=\O{h(x,z)}$, proving the first claim in \textbf{Part 5}.  Its second claim
follows from
\[
h(x,z)^2\asymp_p z^{2p}\asymp_p z^ph(x,z).
\]
\end{proof}

We next analyze one exponential copy.  
The entry-wise variance calculation is separated from the nonlinear argument so that it follows from the analysis in \Cref{sec:static_oracle}.

\begin{lemma}[Entry-wise endpoint estimates]
\label{lem:static_difference_endpoint_variance}
Fix one exponential vector $\be$, one repetition, and one coordinate $i$.
The endpoint estimates are unbiased and satisfy
\[
\Var\left(\widehat x_i\mid\be\right)
\le\O{\frac{\alpha^2F^p}{\gamma}x_i^{2-p}},
\qquad
\Var\left(\widehat z_i\mid\be\right)
\le\O{\alpha^2F^pz_i^{2-p}}.
\]
\end{lemma}

\begin{proof}
Recall that
\[
x_i(j)=\frac{u_i(j)}{\be_i^{1/p}},
\qquad
x_i=\sum_jx_i(j),
\qquad
z_i(j)=\frac{v_i(j)}{\be_i^{1/p}},
\qquad
z_i=\sum_jz_i(j).
\]
Write $p_{ij}$ for the sampling probability in the fixed exponential copy.  Directly
from the $L_1$-of-$L_p$ sampling construction,
\[
\Ex{\widehat x_i\mid\be}
=\sum_jp_{ij}\frac{x_i(j)}{p_{ij}}
=x_i,
\qquad
\Ex{\widehat z_i\mid\be}=z_i.
\]
Next, the variance computation gives
\[
\Var\left(\widehat x_i\mid\be\right)
\le
\sum_{j:p_{ij}<1}\frac{x_i(j)^2}{p_{ij}}
\le
\frac{W}{\lambda\gamma}\be_i^{1-2/p}
\sum_{j=1}^k u_i(j)^{2-p}.\]
By \Cref{lem:power_sum} with $q=2-p$,
\[
\sum_j u_i(j)^{2-p}\le k^{p-1}u_i^{2-p}.
\]
Moreover,
$\be_i^{1-2/p}u_i^{2-p}=x_i^{2-p}$.  Consequently,
\[
\Var\left(\widehat x_i\mid\be\right)
\le
\frac{Wk^{p-1}}{\lambda\gamma}x_i^{2-p}
\le\O{\frac{\alpha^2F^p}{\gamma}x_i^{2-p}},
\]
where the last inequality follows from $W\le2\gamma F^p$ and
$\lambda=\Theta\left(\frac{\gamma k^{p-1}}{\alpha^2}\right)$.
For the estimate $z_i$, we have the same calculation:
\[\Var\left(\widehat z_i\mid\be\right)
\le
\sum_{j:p_{ij}<1}\frac{z_i(j)^2}{p_{ij}}
\le
\frac{W}{\lambda}\be_i^{1-2/p}
\sum_{j=1}^k v_i(j)^{2-p}.\]
The same application of \Cref{lem:power_sum} and
$\be_i^{1-2/p}v_i^{2-p}=z_i^{2-p}$ now imply
\[
\Var\left(\widehat z_i\mid\be\right)
\le
\frac{Wk^{p-1}}{\lambda}z_i^{2-p}
\le\O{\alpha^2F^pz_i^{2-p}},
\]
where the last inequality uses the definitions of $W$ and $\lambda$.
\end{proof}

\paragraph{Outline for analyzing the nonlinear term.}
Recall that our estimator of the scaled coordinate-wise difference $q_i=h(x_i,z_i)$ is $\widehat q_i=h(\widehat x_i,\widehat z_i)$, where both endpoint estimates are computed from the same sample, and they satisfy \Cref{lem:static_difference_endpoint_variance}.
Ultimately, we aim to give a second moment bound on $\widehat q_i$.
To control its error, we change one endpoint at a time and decompose
\[
h\left(\widehat x_i,\widehat z_i\right)-h(x_i,z_i)
=\underbrace{\left[h\left(\widehat x_i,\widehat z_i\right)-h\left(x_i,\widehat z_i\right)\right]}_{\text{prefix error}}
+\underbrace{\left[h\left(x_i,\widehat z_i\right)-h(x_i,z_i)\right]}_{\text{suffix error}},
\]
so that it suffices to bound each term separately and combine them by $|a+b|^2\le2a^2+2b^2$.
Ideally, by the mean value theorem, each term behaves as the corresponding partial derivative of $h$ times the error of the endpoint estimate, so that by \Cref{lem:static_difference_endpoint_variance}, its square should be roughly
\[
\frac{\alpha^2F^p}{\gamma}\,h_x(x_i,z_i)^2\,x_i^{2-p}
\qquad\text{and}\qquad
\alpha^2F^p\,h_z(x_i,z_i)^2\,z_i^{2-p},
\]
respectively.
Note that the prefix estimate is noisier by a factor of $\frac{1}{\gamma}$, since the prefix only receives weight $\gamma$ in the score $w_{ij}$.
By \textbf{Parts 2} and \textbf{3} of \Cref{lem:static_difference_map}, these two quantities are at most $\O{\frac{\alpha^2F^p}{\gamma}q_i}$ and $\O{\alpha^2F^p\left[\left(x_i^p\right)^{p-1}q_i^{2-p}+q_i\right]}$, respectively.
At a high level, max-stability of exponential variables lets us replace $q_i$ by its scale $D$ and $x_i^p$ by its scale $F^p$, since $\max_iq_i\stackrel{d}{=}\frac{D}{E}$ and $\max_ix_i^p\stackrel{d}{=}\frac{F^p}{E'}$.
Thus, the prefix error becomes $\frac{\alpha^2F^pD}{\gamma}$, which is at most $\alpha^2F^{2p}$ by $D\le\gamma F^p$.
In other words, the $\frac{1}{\gamma}$ loss from down-weighting the prefix is compensated by the small increment.
Likewise, the suffix error becomes $\alpha^2F^p\left[F^{p(p-1)}D^{2-p}+D\right]$, which is also at most $\O{\alpha^2F^{2p}}$ since $D\le\gamma F^p=\O{F^p}$.
Hence both terms are of the order $\alpha^2F^{2p}$, which is precisely the mean-squared error required of the oracle at accuracy $\alpha$ by our bias-reduction framework.

The above procedure is made formal in \Cref{lem:static_difference_coupling}.
Before that, we still need to take care of the failure events as \Cref{lem:static_difference_endpoint_variance} only gives a variance bound.
For one fixed exponential copy, we sum the bounds on the prefix and suffix errors and define
\[
B_i
=
\underbrace{\frac{q_i}{\gamma}}_{\text{prefix error}}
+\underbrace{\left(x_i^p\right)^{p-1}q_i^{2-p}+q_i}_{\text{suffix error}}.
\]
Fix a sufficiently large constant $C_p$.  In repetition $r$, the \emph{good event} for coordinate $i$ is that both error terms are within their expected scale, i.e.,
\[
\mathcal E_{i,r}
=
\left\{
\left|\widehat q_{i,r}-q_i\right|^2
\le C_p\alpha^2F^p B_i
\right\}.
\]
Let $\mathcal G^{(m)}$ be the event that, for every coordinate $i$, a
majority of the $R$ repetitions in exponential copy $m$ satisfy
$\mathcal E_{i,r}^{(m)}$.  Finally, define
\[
\mathcal G_\star=\bigcap_{m=1}^3\mathcal G^{(m)}.
\]
These are the \emph{good events} used throughout the rest of the proof.  
We aim to show that these events happen with high probability; and in the failure case, the polynomial degree in their failure probability is chosen sufficiently large that its product with every polynomial numerical bound arising from the
paper's precision convention is at most $\O{\alpha^2}$, so we can control the second moment of our estimation.
We first bound the probability of one-repetition good event $\mathcal E_{i,r}$.

\begin{lemma}[One-repetition nonlinear error]
\label{lem:static_difference_one_repetition}
For every fixed $\be$, coordinate $i$, and repetition $r$,
\[
\PPr{\mathcal E_{i,r}\mid\be}\ge\frac{7}{8}.
\]
\end{lemma}

\begin{proof}
Fix $i$ and $r$, and recall that
\[
x_i=\frac{u_i}{\be_i^{1/p}},
\qquad
z_i=\frac{v_i}{\be_i^{1/p}},
\qquad
q_i=h(x_i,z_i)=\frac{d_i}{\be_i}.
\]
Define $t_x=\frac{\alpha^2F^p}{\gamma}$ and $t_z=\alpha^2F^p$.

\paragraph{Endpoint localization.}
Conditioned on $\be$, consider a non-negative estimate $\widehat a$ satisfying
\[
\Ex{\widehat a\mid\be}=a,
\qquad
\Var\left(\widehat a\mid\be\right)\le\O{t a^{2-p}}.
\]
If $a^p\ge C_p^2t$, for a sufficiently large constant $C_p$, Chebyshev's inequality gives,
\[
\PPr{\left.
\left|\widehat a-a\right|^2\le C_pt a^{2-p}
\ \text{ and }\
\frac{a}{2}\le\widehat a\le2a
\,\right|\,\be}
\ge\frac{15}{16}.
\]
If $a^p<C_p^2t$, Markov's inequality gives
\[
\PPr{\left.0\le\widehat a\le16a\,\right|\,\be}
\ge\frac{15}{16}.
\]
When $a=0$, non-negativity and conditional unbiasedness imply that
$\widehat a=0$ with probability one.

Apply these statements to $(x_i,\widehat x_i,t_x)$ and
$(z_i,\widehat z_i,t_z)$, using
\Cref{lem:static_difference_endpoint_variance}.  A union bound shows that,
conditioned on $\be$, with probability at least $\frac{7}{8}$, all of the
following endpoint guarantees hold simultaneously:
\[
0\le\widehat x_i\le16x_i,
\qquad
0\le\widehat z_i\le16z_i,
\]
\[
x_i^p\ge C_p^2t_x
\quad\Longrightarrow\quad
\left\{
\begin{aligned}
\left|\widehat x_i-x_i\right|^2&\le C_pt_xx_i^{2-p},\\
\frac{x_i}{2}&\le\widehat x_i\le2x_i,
\end{aligned}
\right.
\]
and
\[
z_i^p\ge C_p^2t_z
\quad\Longrightarrow\quad
\left\{
\begin{aligned}
\left|\widehat z_i-z_i\right|^2&\le C_pt_zz_i^{2-p},\\
\frac{z_i}{2}&\le\widehat z_i\le2z_i.
\end{aligned}
\right.
\]
Conditioned on these endpoint guarantees, split the error term as
\[h\left(\widehat x_i,\widehat z_i\right)-h(x_i,z_i)
=\left[h\left(\widehat x_i,\widehat z_i\right)
-h\left(x_i,\widehat z_i\right)\right]+
\left[h\left(x_i,\widehat z_i\right)-h(x_i,z_i)\right].\]

\paragraph{The first term.}
In the high-signal case $x_i^p\ge C_p^2t_x$, let $\xi$ lie between $x_i$ and
$\widehat x_i$.
Then $\xi\asymp x_i$, and the mean value theorem and
\textbf{Part 2} of \Cref{lem:static_difference_map} give
\[\left|h\left(\widehat x_i,\widehat z_i\right)
-h\left(x_i,\widehat z_i\right)\right|^2\le
\O{h\left(\xi,\widehat z_i\right)\xi^{p-2}
t_xx_i^{2-p}}
\le\O{t_xq_i}.
\]
The last inequality uses
$h\left(\xi,\widehat z_i\right)\le\O{h(x_i,z_i)}=\O{q_i}$, which follows
from $\xi\le2x_i$, $\widehat z_i\le16z_i$, and
\textbf{Part 1} of \Cref{lem:static_difference_map}.  
In the low-signal case $x_i^p<C_p^2t_x$, \textbf{Parts 4 and 5} of
\Cref{lem:static_difference_map} give
\[
\left|h\left(\widehat x_i,\widehat z_i\right)
-h\left(x_i,\widehat z_i\right)\right|^2
\le\O{x_i^ph\left(x_i,\widehat z_i\right)}
\le\O{t_xq_i}.
\]

\paragraph{The second term.}
In the high-signal case $z_i^p\ge C_p^2t_z$, let $\zeta$ lie between $z_i$ and
$\widehat z_i$.  Since $\zeta\asymp z_i$, the mean value theorem and
\textbf{Part 3} of \Cref{lem:static_difference_map} imply
\[
\left|h\left(x_i,\widehat z_i\right)-h(x_i,z_i)\right|^2
\le
\O{t_zz_i^{2-p}\zeta^{p-2}\left[
\left(x_i^p\right)^{p-1}h(x_i,\zeta)^{2-p}
+h(x_i,\zeta)\right]}.
\]
Here $h(x_i,\zeta)\asymp_p h(x_i,z_i)=q_i$ and
$z_i^{2-p}\zeta^{p-2}=\O{1}$.  Therefore,
\[
\left|h\left(x_i,\widehat z_i\right)-h(x_i,z_i)\right|^2
\le
\O{t_z\left[
\left(x_i^p\right)^{p-1}q_i^{2-p}+q_i
\right]}.
\]
In the low-signal case,
$z_i^p\le C_p^2t_z$.  The two inequalities in
\textbf{Part 5} of \Cref{lem:static_difference_map} give
\[\left|h\left(x_i,\widehat z_i\right)-h(x_i,z_i)\right|^2\le\O{q_i^2}\le\O{t_z\left[
\left(x_i^p\right)^{p-1}q_i^{2-p}+q_i
\right]}.
\]
Combining the above
bounds with $|a+b|^2\le2a^2+2b^2$ and substituting $t_x,t_z$ proves
$\mathcal E_{i,r}$. 
These guarantees
hold, conditioned on $\be$, with probability at least $\frac{7}{8}$, which
completes the proof.
\end{proof}

We show that the good event $\mathcal G_\star$ holds with high probability.
\begin{lemma}[Probability of the good event]
\label{lem:static_difference_good_probability}
For each exponential copy $m$,
\[
\PPr{\left(\mathcal G^{(m)}\right)^c\mid\be^{(m)}}
\le\frac{1}{\poly(n)},
\]
and hence
\[
\PPr{\mathcal G_\star^c\mid
\be^{(1)},\be^{(2)},\be^{(3)}}\le\frac{1}{\poly(n)}.
\]
\end{lemma}

\begin{proof}
For fixed $i$ and $m$, the events $\mathcal E_{i,r}^{(m)}$ are independent
over $r$ and each has probability at least $\frac{7}{8}$ by
\Cref{lem:static_difference_one_repetition}.  A Chernoff bound gives
\[
\PPr{\left|\left\{r:\mathcal E_{i,r}^{(m)}\right\}\right|
\le\frac{R}{2}\,\middle|\,\be^{(m)}}
\le\exp\left(-\Omega{R}\right).
\]
The hidden constant in
$R=\Theta\left(\log\left(\frac{2n\gamma}{\alpha}\right)\right)$ is chosen
so that a union bound over $i\in[n]$ proves the first claim. 
A second union
bound over the three exponential copies gives the second claim.
\end{proof}

We next show the coordinate-wise error bound conditioned on the good event
$\mathcal G_\star$.
\begin{lemma}[Coordinate and maximum error conditioned on the good event]
\label{lem:static_difference_good_max}
Fix one exponential copy and suppress its copy superscript, so that
$\mathcal G=\mathcal G^{(m)}$.  Define
\[
M=\max_iq_i,
\qquad
P=\max_i x_i^p,
\qquad
\widetilde M=\max_i\widetilde q_i.
\]
Conditioned on $\mathcal G$, the following statements hold.
\begin{itemize}
    \item \textbf{Part 1:} For every $i$,
    \[
    \left|\widetilde q_i-q_i\right|^2
    \le C_p\alpha^2F^p B_i.
    \]

    \item \textbf{Part 2:} The maximum error satisfies:
    \[
    \left|\widetilde M-M\right|^2
    \le
    \O{\alpha^2F^p\left[
    \frac{M}{\gamma}+P^{p-1}M^{2-p}+M
    \right]}.
    \]
\end{itemize}
\end{lemma}

\begin{proof}
Conditioned on $\mathcal G$, a majority of the scores for every
coordinate lie in the interval specified by $\mathcal E_{i,r}$.  Their median
therefore lies in the same interval, which proves \textbf{Part 1}.  Finally,
\[
\left|\max_i\widetilde q_i-\max_iq_i\right|
\le\max_i\left|\widetilde q_i-q_i\right|,
\]
and recall that we define $B_i=\frac{q_i}{\gamma}
+\left(x_i^p\right)^{p-1}q_i^{2-p}
+q_i$, so we have
\[
\max_iB_i
\le\frac{M}{\gamma}+P^{p-1}M^{2-p}+M.
\]
These two inequalities prove \textbf{Part 2}.
\end{proof}

For the three exponential copies, define
\[
M^{(m)}=\max_{i\in[n]}\frac{d_i}{\be_i^{(m)}},
\qquad
Y
=
\frac{1}{C_{\text{geo}}}
\prod_{m=1}^3\left(M^{(m)}\right)^{\frac{1}{3}}.
\]
We next prove the second moment bound on the estimation $Y_\alpha$.
\begin{lemma}[Three-copy coupling]
\label{lem:static_difference_coupling}
Conditioned on $\calR$, for the three independent exponential copies,
\[
\Ex{\left|Y_\alpha-Y\right|^2\mid\calR}
\le\O{\alpha^2F^{2p}}.
\]
\end{lemma}

\begin{proof}
If $D=0$, non-negativity implies $v=0$, every nonlinear score is zero, and
$Y_\alpha=Y=0$.  Hence assume $D>0$.
Let $\rho=\PPr{\calR^c}$.  
By \Cref{rem:exp:tail},
$\rho\le\frac{1}{\poly(n)}$, with a sufficiently large polynomial degree.
All max-stability usages below are under the original, unconditioned
exponential distribution.  
For every non-negative random variable $Z$,
\[
\Ex{Z\mid\calR}
\le
\frac{\Ex{Z}}{\PPr{\calR}}
\le\O{\Ex{Z}}.
\]
Consequently, every upper bound obtained from an unconditional max-stability
moment remains valid, up to a constant factor, conditioned on $\calR$.

\paragraph{Conditioned on $\mathcal G_\star$.}
For one exponential copy, recall
\[
M=\max_iq_i,
\qquad
P=\max_i x_i^p,
\qquad
\widetilde M=\max_i\widetilde q_i.
\]
Max-stability gives the marginal identities
\[
M\stackrel{d}{=}\frac{D}{E},
\qquad
P\stackrel{d}{=}\frac{F^p}{E'},
\]
although $M$ and $P$ need not be independent.  
Choose $r>1$ such that
$r(p-1)<1$ and let $s=\frac{r}{r-1}$.  H\"older's inequality and the
standard exponential moments give
\[
\begin{aligned}
\Ex{P^{p-1}M^{\frac{2}{3}-p}}
&\le
\Ex{P^{r(p-1)}}^{\frac{1}{r}}
\Ex{M^{-s\left(p-\frac{2}{3}\right)}}^{\frac{1}{s}}
\le\O{F^{p(p-1)}D^{\frac{2}{3}-p}},\\
\Ex{P^{\frac{p-1}{3}}M^{\frac{2-p}{3}}}
&\le
\Ex{P^{\frac{1}{3}}}^{p-1}
\Ex{M^{\frac{1}{3}}}^{2-p}
\le\O{F^{\frac{p(p-1)}{3}}D^{\frac{2-p}{3}}}.
\end{aligned}
\]
The second line is generalized H\"older, using
$(p-1)+(2-p)=1$.
The condition $r(p-1)<1$ ensures that the required exponential moment is
finite.  In particular,
\[
\Ex{P^{r(p-1)}}
=F^{rp(p-1)}\Ex{E^{-r(p-1)}}
=\O{F^{rp(p-1)}}.
\]
The other exponential moments follow similarly.

Conditioned on $\mathcal G$, \textbf{Part 2} of
\Cref{lem:static_difference_good_max} and $\left|a^{\frac{1}{3}}-b^{\frac{1}{3}}\right|^2\le \frac{|a-b|^2}{b^{\frac{4}{3}}}$ imply
\[
\Ex{\left.\mathbf 1_{\mathcal G}
\left|\widetilde M^{\frac{1}{3}}-M^{\frac{1}{3}}\right|^2
\,\right|\,\calR}
\le
\O{\alpha^2F^p\left[
\frac{1}{\gamma}\Ex{M^{-\frac{1}{3}}}
+\Ex{P^{p-1}M^{\frac{2}{3}-p}}
+\Ex{M^{-\frac{1}{3}}}
\right]}.
\]
Using the preceding H\"older bound and
$\Ex{M^{-\frac{1}{3}}}=\Gamma\left(\frac{4}{3}\right)D^{-\frac{1}{3}}$,
we obtain
\[
\Ex{\left.\mathbf 1_{\mathcal G}
\left|\widetilde M^{\frac{1}{3}}-M^{\frac{1}{3}}\right|^2
\,\right|\,\calR}
\le
\O{\alpha^2F^p\left[
\frac{D^{-\frac{1}{3}}}{\gamma}
+F^{p(p-1)}D^{\frac{2}{3}-p}
+D^{-\frac{1}{3}}
\right]}.
\]
Consequently,
\[
D^{\frac{4}{3}}
\Ex{\left.\mathbf 1_{\mathcal G}
\left|\widetilde M^{\frac{1}{3}}-M^{\frac{1}{3}}\right|^2
\,\right|\,\calR}
\le
\O{\alpha^2F^p\left[
\frac{D}{\gamma}+F^{p(p-1)}D^{2-p}+D
\right]}
\le\O{\alpha^2F^{2p}},
\]
where the last inequality uses $D\le\gamma F^p=\O{F^p}$.

For later use, concavity of the cube root and
\textbf{Part 2} of \Cref{lem:static_difference_good_max} also give
\[
\begin{aligned}
\Ex{\left.\mathbf 1_{\mathcal G}\widetilde M^{\frac{2}{3}}
\,\right|\,\calR}
&\le
\O{\Ex{M^{\frac{2}{3}}}
+\left(\frac{\alpha^2F^p}{\gamma}\right)^{\frac{1}{3}}
\Ex{M^{\frac{1}{3}}}}\\
&\quad+
\O{\left(\alpha^2F^p\right)^{\frac{1}{3}}
\Ex{P^{\frac{p-1}{3}}M^{\frac{2-p}{3}}}
+\left(\alpha^2F^p\right)^{\frac{1}{3}}
\Ex{M^{\frac{1}{3}}}}.
\end{aligned}
\]
Substituting the max-stability moments and the second H\"older bound yields
\[\Ex{\left.\mathbf 1_{\mathcal G}\widetilde M^{\frac{2}{3}}
\,\right|\,\calR}\le
\O{D^{\frac{2}{3}}
+\left(\frac{\alpha^2F^pD}{\gamma}\right)^{\frac{1}{3}}
+\left(\alpha^2F^{p^2}D^{2-p}\right)^{\frac{1}{3}}}+
\O{\left(\alpha^2F^pD\right)^{\frac{1}{3}}}.\]
Here we used
$\Ex{M^a}=\Gamma(1-a)D^a$ for $a\in\left\{\frac{1}{3},\frac{2}{3}\right\}$.

Suppose first that $D\ge\alpha F^p$.  Then
$\Ex{\left.\mathbf 1_{\mathcal G}\widetilde M^{\frac{2}{3}}
\,\right|\,\calR}\le\O{D^{\frac{2}{3}}}$, since
\[
\frac{\alpha^2F^pD}{\gamma}\le D^2,
\qquad
\alpha^2F^{p^2}D^{2-p}\le D^2,
\qquad
\alpha^2F^pD\le D^2,
\]
where the middle inequality uses
$D\ge\alpha F^p\ge\alpha^{2/p}F^p$.  
Conditioned on $\calR$, the three exponential scaled vectors, including their good events, remain independent. 
Apply the three-copy product calculation from the proof of \Cref{thm:oracle}, with
$a_m=\left(\widetilde M_\alpha^{(m)}\right)^{1/3}$ and
$b_m=\left(M^{(m)}\right)^{1/3}$.  The preceding two one-copy bounds give
\[
\Ex{\left.\mathbf 1_{\mathcal G_\star}
\left|Y_\alpha-Y\right|^2\,\right|\,\calR}
\le\O{\alpha^2F^{2p}}.
\]

If instead $D<\alpha F^p$, independence and
\[
\left|Y_\alpha-Y\right|^2
\le
\O{\prod_{m=1}^3\widetilde M_m^{\frac{2}{3}}
+\prod_{m=1}^3M_m^{\frac{2}{3}}}
\]
show that cubing the one-copy second-moment bound, i.e., $\Ex{\prod_{m=1}^3\widetilde M_m^{\frac{2}{3}}} = \prod_{m=1}^3 \Ex{\widetilde M_m^{\frac{2}{3}}}$, gives
\[
\Ex{\left.\mathbf 1_{\mathcal G_\star}
\left|Y_\alpha-Y\right|^2\,\right|\,\calR}\le
\O{D^2+\frac{\alpha^2F^pD}{\gamma}
+\alpha^2F^{p^2}D^{2-p}+\alpha^2F^pD}\le\O{\alpha^2F^{2p}}.
\]
Here $D<\alpha F^p$ bounds the first term, $D\le\gamma F^p$ bounds the second,
and $D=\O{F^p}$ bounds the last two.

\paragraph{Conditioned on $\mathcal G_\star^c$ and $\calR$.}
Conditioned on all exponential vectors generated in the execution,
\Cref{lem:static_difference_good_probability} gives
\[
\PPr{\mathcal G_\star^c\mid
\be^{(1)},\be^{(2)},\be^{(3)}}
\le\frac{1}{\poly(n)}.
\]
Conditioned on $\calR$, every exponential lies in the regular range from \Cref{rem:exp:tail}.  
By the paper's polynomial-precision convention, every positive $p_{ij}$ is at least
$\frac{1}{\poly(n)}$. 
Moreover,
\[
u_i\le F,
\qquad
v_i\le F_p(v)^{1/p}\le\O{F}.
\]
It follows directly from the inverse-probability sums that
\[
\widehat x_{i,r},\widehat z_{i,r}
\le\poly(n)F.
\]
Therefore,
\[
\widehat q_{i,r}\le\poly(n)F^p,
\qquad
Y_\alpha\le\poly(n)F^p.
\]
Also, conditioned on $\calR$, $\be_i\ge\frac{1}{\poly(n)}$, and hence
$Y\le\poly(n)F^p$.  Thus
\[
\left|Y_\alpha-Y\right|^2\le\poly(n)F^{2p}
\]
conditioned on $\calR$.  Choosing the polynomial degree in
\Cref{lem:static_difference_good_probability} sufficiently large yields
\[
\Ex{\left.\mathbf 1_{\mathcal G_\star^c}
\left|Y_\alpha-Y\right|^2\,\right|\,\calR}
\le\O{\alpha^2F^{2p}}.
\]
Adding the contributions conditioned on $\mathcal G_\star$ and
$\mathcal G_\star^c$ proves the lemma.
\end{proof}

Now, we bound the communication of \Cref{alg:static_difference_oracle}.

\begin{lemma}[Communication of one oracle call]
\label{lem:static_difference_communication}
After the one-time computation and broadcast of $W$, one call to
\Cref{alg:static_difference_oracle} communicates
$\tO{\frac{\gamma k^{p-1}}{\alpha^2}}$ bits in expectation.
\end{lemma}

\begin{proof}
For every $w_{ij}>0$, put $q_{ij}=\frac{w_{ij}}{W}$.  These values form a
probability distribution.  In one repetition and one exponential copy, entry $(i,j)$
is sampled with probability
$\min\left\{1,\frac{\lambda q_{ij}}{\be_i}\right\}$.  By
\Cref{lem:exp:min:1} and the entropy calculation in the proof of
\Cref{lem:oracle_comm}, the expected number of reports is
$\O{\lambda\log(2nk)}$.
There are three exponential copies and
$R=\Theta\left(\log\left(\frac{2n\gamma}{\alpha}\right)\right)$
repetitions.  Each report uses only polylogarithmically many bits under the
paper's precision convention.  Substituting
$\lambda=\Theta\left(\frac{\gamma k^{p-1}}{\alpha^2}\right)$ proves the lemma.
\end{proof}

We now collect the guarantees of the scale-$\alpha$ oracle in
\Cref{alg:static_difference_oracle}.
\begin{theorem}[Static difference oracle]
\label{thm:static_difference_oracle}
Suppose $D\le\gamma F^p$ and $0<\alpha\le\gamma$.
\Cref{alg:static_difference_oracle} has the following guarantees.
\begin{itemize}
    \item \textbf{Part 1:} Under the original, unconditioned exponential distribution, the exact
    estimator satisfies $\Ex{Y}=D$ and
    $\Ex{\left(Y\right)^2}\le\O{D^2}$.

    \item \textbf{Part 2:} Conditioned on $\calR$, the approximate estimator satisfies
    \[
    \Ex{\left|Y_\alpha-Y\right|^2\mid\calR}
    \le\O{\alpha^2F^{2p}}.
    \]
    Consequently,
    $\left|\Ex{Y_\alpha\mid\calR}-D\right|\le\O{\alpha F^p}$
    and $\Ex{Y_\alpha^2\mid\calR}\le\O{D^2+\alpha^2F^{2p}}$.

    \item \textbf{Part 3:} After the one-time $\tO{k}$ computation and broadcast of $W$, one
    oracle call uses $\tO{\frac{\gamma k^{p-1}}{\alpha^2}}$ bits in expected
    communication.
\end{itemize}
\end{theorem}

\begin{proof}
Apply \Cref{thm:fp_geometric_mean_est} with $p=1$ to the vector
$\left(d_i\right)_{i\in[n]}$.  Its geometric-mean estimator is exactly
$Y$, so the theorem proves \textbf{Part 1}.

If $D=0$, then both estimators are zero.  Otherwise,
\Cref{lem:static_difference_coupling} proves the first claim in
\textbf{Part 2}.  Let $\rho=\PPr{\calR^c}$.  Unconditional max-stability and
Cauchy--Schwarz give
\[
\begin{aligned}
\left|\Ex{Y\mid\calR}-D\right|
&\le
\frac{D\rho+\Ex{Y\mathbf 1_{\calR^c}}}{1-\rho}\\
&\le
\frac{D\rho+\sqrt{\Ex{\left(Y\right)^2}\rho}}{1-\rho}
\le\O{D\sqrt{\rho}}.
\end{aligned}
\]
The polynomial degree in \Cref{rem:exp:tail} is chosen so that
$D\sqrt{\rho}\le\alpha F^p$.  Combining this bound with Cauchy--Schwarz and
\Cref{lem:static_difference_coupling} gives the conditional bias bound.  Also,
\[
Y_\alpha^2
\le2\left|Y_\alpha-Y\right|^2+2\left(Y\right)^2
\]
and
\[
\Ex{\left(Y\right)^2\mid\calR}
\le
\frac{\Ex{\left(Y\right)^2}}{\PPr{\calR}}
\le\O{D^2}
\]
give its conditioned second-moment consequence.  Finally,
\Cref{lem:static_difference_communication} proves \textbf{Part 3}.
\end{proof}

\paragraph{Bias reduction via telescoping.}
\label{sec:static_difference_bias_reduction}
As we mentioned in \Cref{sec:robust_technical_overview}, the approximate-max oracle for the difference term introduced above can also be combined with our bias-reduction framework to provide $\tO{k+\frac{\gamma k^{p-1}}{\eps^2}}$ communication.
Particularly, \textbf{Part 2} of \Cref{thm:static_difference_oracle} is exactly the one-level guarantee needed by the bias reduction in \Cref{alg:static_difference_bias_reduction}. 
Within one correction, the fine and coarse oracle calls use the same three exponential vectors and hence the same exact random variable $Y$.
Below, we fix a sufficiently small constant $c_p>0$ and a sufficiently large constant
$C_p>0$.

\begin{algorithm}[!ht]
\caption{Algorithm for bias reduction via telescoping (static difference estimator)}
\label{alg:static_difference_bias_reduction}
\begin{algorithmic}[1]
\State \textbf{Input:} Local vectors $u(j),v(j)$ satisfying
$D_p(u,v)\le\gamma F_p(u)$ and target error $0<\eps\le\gamma$
\State \textbf{Output:} An additive-$\eps F^p$ estimate $\widehat D$ of
$D_p(u,v)$
\State Each server computes its local scores; compute and broadcast $W$ once
\State Set $\alpha_\ell\gets\gamma2^{-\ell}$ for $\ell\ge0$
\State $\displaystyle
L\gets\min\left\{\ell\ge0:\alpha_\ell\le c_p\eps\right\}$
\State $\displaystyle
N_0\gets\left\lceil\frac{C_p\alpha_0^2}{\eps^2}\right\rceil$ and
$\displaystyle
N_\ell\gets\left\lceil
\frac{C_pL\alpha_{\ell-1}^2}{\eps^2}
\right\rceil$ for $\ell\in\{1,\ldots,L\}$
\State Run $N_0$ independent copies of
\Cref{alg:static_difference_oracle} at accuracy $\alpha_0$ to obtain
$Y_{\alpha_0}^{(1)},\ldots,Y_{\alpha_0}^{(N_0)}$
\For{$\ell\in\{1,\ldots,L\}$}
    \For{$s\in[N_\ell]$}
        \State Generate a fresh independent exponential triple for this pair
        $(\ell,s)$
        \State Run fine and coarse copies at accuracies $\alpha_\ell$ and
        $\alpha_{\ell-1}$ using that same exponential triple and independent
        sampling randomness
        \State $\displaystyle
        \Delta_\ell^{(s)}
        \gets
        Y_{\alpha_\ell}^{(s)}-Y_{\alpha_{\ell-1}}^{(s)}$
    \EndFor
\EndFor
\State $\displaystyle
\widehat D_0
\gets
\frac{1}{N_0}\sum_{s=1}^{N_0}Y_{\alpha_0}^{(s)}
+\sum_{\ell=1}^L
\frac{1}{N_\ell}\sum_{s=1}^{N_\ell}\Delta_\ell^{(s)}$
\State \textbf{Return:}
$\displaystyle
\widehat D
\gets
\min\left\{k^{p-1}W,\max\left\{0,\widehat D_0\right\}\right\}$
\end{algorithmic}
\end{algorithm}

To obtain the high-probability guarantee in
\Cref{def:robust_difference_estimator}, we run
\Cref{alg:static_difference_bias_reduction} independently $\Theta(\log n)$ times and return the median of its outputs.

\begin{theorem}[Static difference estimator]
\label{thm:static_difference_bias_reduction}
Let $1<p<2$ and $0<\eps\le\min\{1,\gamma\}$, where $\gamma$ is bounded by a
fixed absolute constant. 
Suppose the fixed non-negative vectors satisfy
$D_p(u,v)\le\gamma F_p(u)$ and $F_p(v)\le\gamma F_p(u)$.
The amplified version of \Cref{alg:static_difference_bias_reduction} has the following
guarantees.
\begin{itemize}
    \item \textbf{Part 1:} With high probability,
    $\left|\widehat D-D_p(u,v)\right|\le\eps F^p$.

    \item \textbf{Part 2:} Its expected communication is
    $\tO{k+\frac{\gamma k^{p-1}}{\eps^2}}$.
\end{itemize}
\end{theorem}
\begin{proof}
We condition throughout the accuracy analysis on the joint event $\calR$.
Because $\calR$ factors over independently generated exponential triples,
the correction samples remain independent after conditioning.
For $\ell\ge1$, the fine and coarse estimators in one correction share the
same exact $Y$.  Thus \textbf{Part 2} of
\Cref{thm:static_difference_oracle} gives
\[
\Ex{\left|\Delta_\ell\right|^2\mid\calR}\le
2\Ex{\left|Y_{\alpha_\ell}-Y\right|^2\mid\calR}
+2\Ex{\left|Y_{\alpha_{\ell-1}}-Y\right|^2\mid\calR}\le\O{\alpha_\ell^2F^{2p}},
\]
where we used $\alpha_{\ell-1}=2\alpha_\ell$.  For the base level, \textbf{Parts 1} and \textbf{2}
of the same theorem and $D\le\gamma F^p$ give
\[
\Ex{Y_{\alpha_0}^2\mid\calR}
\le\O{D^2+\alpha_0^2F^{2p}}
\le\O{\alpha_0^2F^{2p}}.
\]
Next, we control the estimator's bias. The correction means telescope, so
\[
\Ex{\widehat D_0\mid\calR}=\Ex{Y_{\alpha_L}\mid\calR}.
\]
\textbf{Part 2} of \Cref{thm:static_difference_oracle} and the choice of $L$ imply
\[
\left|\Ex{\widehat D_0\mid\calR}-D\right|
\le\O{\alpha_LF^p}
\le\frac{\eps F^p}{4}.
\]
All correction samples are independent across levels and repetitions.
The choice of the sufficiently large constant $C_p$ gives
\[
\Var(\widehat D_0\mid\calR)\le
\frac{\Ex{Y_{\alpha_0}^2\mid\calR}}{N_0}
+\sum_{\ell=1}^L
\frac{\Ex{\left|\Delta_\ell\right|^2\mid\calR}}{N_\ell}
\le\frac{\eps^2F^{2p}}{16}.
\]
By \textbf{Part 3} of \Cref{lem:static_difference_mass}, the final projection
is onto an interval containing $D$ and cannot increase the error.
Conditioned on $\calR$, Chebyshev's inequality gives failure probability at
most $\frac{1}{4}$.  Therefore,
\[
\begin{aligned}
\PPr{\left|\widehat D-D\right|>\eps F^p}
&\le
\PPr{\calR^c}
+\PPr{\left.\left|\widehat D-D\right|>\eps F^p\,\right|\,\calR}\\
&\le\frac{1}{\poly(n)}+\frac{1}{4}\le\frac{1}{3}.
\end{aligned}
\]
Thus one copy succeeds with probability at least $\frac{2}{3}$.  A Chernoff
bound shows that the median of $\Theta(\log n)$ independent copies fails with
probability at most $\frac{1}{\poly(n)}$.  This proves \textbf{Part 1}.

It remains to prove the communication bound.  By \textbf{Part 3} of
\Cref{thm:static_difference_oracle}, and because
$\alpha_\ell\ge\alpha_L=\Theta(\eps)$, one sample at level $\ell$ costs $\tO{\frac{\gamma k^{p-1}}{\alpha_\ell^2}}$,
where the fine call dominates the coarse call.  
The base level contributes
\[
N_0\cdot\tO{\frac{\gamma k^{p-1}}{\alpha_0^2}}
=\tO{\frac{\gamma k^{p-1}}{\eps^2}}.
\]
The correction levels contribute
\[
\sum_{\ell=1}^L
N_\ell\cdot\tO{\frac{\gamma k^{p-1}}{\alpha_\ell^2}}
=\sum_{\ell=1}^L
\tO{\frac{L\alpha_{\ell-1}^2}{\eps^2}
\frac{\gamma k^{p-1}}{\alpha_\ell^2}}
=\tO{\frac{\gamma k^{p-1}}{\eps^2}},
\]
where $\alpha_{\ell-1}=2\alpha_\ell$ and
$L=\O{\log\left(\frac{2\gamma}{\eps}\right)}$ is absorbed by
$\tO{\cdot}$.  Adding the one-time
$\tO{k}$ cost for computing and broadcasting $W$, and absorbing the outer
$\Theta(\log n)$ amplification into $\tO{\cdot}$, proves \textbf{Part 2}.
Hence the amplified protocol is a $(\gamma,\eps)$-static difference
estimator for $F_p$.
\end{proof}

\subsection{A Continuous Difference Estimator at Equal Granularity}
\label{sec:continuous_difference_estimator}

We now give the continuous difference estimator used at the bottom level of the robust difference-estimator framework, which is mainly a continuous extension of the algorithm in \Cref{sec:static_difference_estimator}. 
Here the granularity and target accuracy have the same scale, so one oracle level is sufficient and no additional telescoping across accuracy levels is needed.

Fix $0<\eps\le1$ and a splitting time $t_0$.  Server $j$ holds the fixed prefix
vector $u(j)$, and $v^{(t)}(j)$ contains the unit insertions after $t_0$ and
through time $t$.  Let
\[
u_i=\sum_j u_i(j),
\qquad
v_i^{(t)}=\sum_jv_i^{(t)}(j),
\qquad
F^p=F_p(u)=\sum_i u_i^p,
\]
and define
\[
d_i^{(t)}
=\left(u_i+v_i^{(t)}\right)^p-u_i^p,
\qquad
D^{(t)}=\sum_i d_i^{(t)}.
\]
The estimator is active only while
\[
D^{(t)}\le\eps F^p.
\]
Since $d_i^{(t)}\ge\left(v_i^{(t)}\right)^p$, this also implies
$F_p\left(v^{(t)}\right)\le\eps F^p$.  
For one fixed exponential vector $\be$, we use
\[
x_i(j)=\frac{u_i(j)}{\be_i^{1/p}},
\qquad
x_i=\sum_jx_i(j)=\frac{u_i}{\be_i^{1/p}},
\]
and, at time $t$,
\[
z_i^{(t)}(j)=\frac{v_i^{(t)}(j)}{\be_i^{1/p}},
\qquad
z_i^{(t)}=\sum_jz_i^{(t)}(j)
=\frac{v_i^{(t)}}{\be_i^{1/p}},
\qquad
q_i^{(t)}=h\left(x_i,z_i^{(t)}\right)
=\frac{d_i^{(t)}}{\be_i}.
\]
The copy and repetition superscripts are restored whenever they are needed.

Recall that the stream has length $m=\poly(n)$.
In the difference-estimator framework, each instance of the difference estimator is only revealed once, so the input stream is fixed independently of the fresh block randomness.  
Thus the theorem below is oblivious.  
Although there is no need for bias reduction via telescoping, what must be handled instead is that the suffix vector now evolves, so the sampling scale changes as updates arrive.
Following \Cref{sec:continuous}, we charge the frozen prefix once through a baseline score and sample every subsequent unit update according to its marginal $p$-mass, so that no sampled entry is ever refreshed, and we maintain the sampling scale by a weighted analogue of the doubling tracker used there.
For every server-coordinate pair, define
\[
w_{ij}^{(t)}
=
\eps u_i(j)^p
+\left(u_i(j)+v_i^{(t)}(j)\right)^p-u_i(j)^p,
\qquad
W^{(t)}=\sum_{i,j}w_{ij}^{(t)}.
\]
The term $\eps u_i(j)^p$ is charged once, as a baseline score.  It is not
added to every arriving update.  If an update increases a local frequency
from $a$ to $a+1$, its update score is $\Delta_p(a)$.
The baseline scores and all update scores through time $t$ have total score
exactly $W^{(t)}$.

\begin{lemma}[Continuous score mass]
\label{lem:continuous_difference_mass}
At every active time $t$, the following statements hold.
\begin{itemize}
    \item \textbf{Part 1:} The update scores telescope:
    \[
    \sum_{a=u_i(j)}^{u_i(j)+v_i^{(t)}(j)-1}\Delta_p(a)
    =
    \left(u_i(j)+v_i^{(t)}(j)\right)^p-u_i(j)^p.
    \]

    \item \textbf{Part 2:}
    \[
    W^{(t)}\le2\eps F^p.
    \]

    \item \textbf{Part 3:}
    \[
    \eps F^p\le k^{p-1}W^{(t)},
    \qquad
    D^{(t)}\le k^{p-1}W^{(t)}.
    \]

    \item \textbf{Part 4:} If $W^{(t_0)}$ is the initial score, then
    \[
    \frac{W^{(t)}}{W^{(t_0)}}\le2k^{p-1}.
    \]
\end{itemize}
\end{lemma}

\begin{proof}
\textbf{Part 1} follows from \textbf{Part 1} of
\Cref{lem:inverse_marginal}.  Applying
\textbf{Part 1} of \Cref{lem:static_difference_mass} at time $t$ gives
\[
W^{(t)}\le\eps F^p+D^{(t)}\le2\eps F^p,
\]
which proves \textbf{Part 2}.  \textbf{Part 3} is
\textbf{Part 3} of the same lemma with $\gamma=\eps$.  Finally,
\[
W^{(t_0)}
=\eps\sum_{i,j}u_i(j)^p
\ge\frac{\eps F^p}{k^{p-1}},
\]
while \textbf{Part 2} gives $W^{(t)}\le2\eps F^p$.  This proves
\textbf{Part 4}.
\end{proof}

The following deterministic protocol defines the current sampling scale.
It is the weighted analogue of the locally additive doubling tracker used in
the monitoring algorithm.

\begin{lemma}[Weighted score tracker]
\label{lem:continuous_score_tracker}
One continuous block can be partitioned into score epochs, each with a fixed
scale $\overline W$, so that the following statements hold.
\begin{itemize}
    \item \textbf{Part 1:} At every query time in the epoch,
    \[
    \overline W\le W^{(t)}<\frac{7}{4}\overline W.
    \]

    \item \textbf{Part 2:} Apart from the one update ending the epoch, the update scores in
    the epoch have total score $\O{\overline W}$.

    \item \textbf{Part 3:} One epoch uses $\O{k}$ tracking and synchronization messages, and
    one block has $\O{\log(2k)}$ epochs.
\end{itemize}
An old sampled entry always retains its original sampling probability and
inverse-probability weight.
\end{lemma}

\begin{proof}
At an epoch boundary, all servers send their current local scores.  The
coordinator sets $\overline W$ to their exact sum and broadcasts it.  Each
server reports whenever its accumulated unreported score reaches
$\frac{\overline W}{4k}$ and resets its local counter after the report.  When
the total reported increase reaches $\frac{\overline W}{2}$, the coordinator
polls all servers, resets all counters, and starts the next epoch.

Before the trigger, the reported increase is less than
$\frac{\overline W}{2}$ and the unreported increase is less than
$\frac{\overline W}{4}$.  This proves \textbf{Parts 1 and 2}.  Each nonfinal
report accounts for at least $\frac{\overline W}{4k}$ score, so there are
$\O{k}$ reports before the poll.  At a boundary the score has grown by a
constant factor; \textbf{Part 4} of
\Cref{lem:continuous_difference_mass} bounds the number of epochs.  This
proves \textbf{Part 3}.

The update that triggers a boundary is sampled using the old scale.  The poll
and broadcast finish before the next query, and the new scale is used only
for future updates.  Thus no old sampled contribution is reweighted.
\end{proof}

We present our formal algorithm in \Cref{alg:continuous_difference_oracle}. 


\begin{algorithm}[!ht]
\caption{Continuous difference-aware $L_1$-of-$L_p$ sampling oracle}
\label{alg:continuous_difference_oracle}
\begin{algorithmic}[1]
\State \textbf{Input:} Fixed prefix vectors $u(j)$, evolving vectors
$v^{(t)}(j)$, and accuracy $\eps$
\State \textbf{Output:} A coordinator-internal estimate $Y_\alpha^{(t)}$ of
$D^{(t)}$ after each update
\State $\displaystyle
\lambda\gets\Theta\left(\frac{\eps k^{p-1}}{\alpha^2}\right)$ and let $R$ be
an odd integer in $\Theta\left(\log(2nk)\right)$
\State Compute $W^{(t_0)}$ and initialize the shared weighted score tracker
\For{$m\in\{1,2,3\}$}
    \State Generate a shared vector
    $\be^{(m)}\sim\operatorname{Exp}(1)^n$, hidden from the stream adversary
    \For{$r\in[R]$}
        \State Initialize $\widehat x_{i,r}^{(m)}$ and
        $\widehat z_{i,r}^{(m)}$ to zero
        \State Independently for every $(i,j)$, sample $u_i(j)$ with
        probability
        $\displaystyle
        \pi_{ij}^{(m),0}
        =\min\left\{1,
        \frac{\lambda\eps u_i(j)^p}
        {W^{(t_0)}\be_i^{(m)}}\right\}$
        \State If sampled, add
        $\displaystyle
        \frac{u_i(j)}
        {\pi_{ij}^{(m),0}\left(\be_i^{(m)}\right)^{1/p}}$
        to $\widehat x_{i,r}^{(m)}$
    \EndFor
\EndFor
\For{each update at server $j$ changing coordinate $i$ from $a$ to $a+1$}
    \State Let $\overline W$ be the current epoch scale before processing
    this update
    \State In every exponential copy $m$ and repetition $r$, independently sample the
    update with probability
    $\displaystyle
    \pi_{j,a}^{(m)}
    =\min\left\{1,
    \frac{\lambda\Delta_p(a)}
    {\overline W\be_i^{(m)}}\right\}$
    \State If sampled, add
    $\displaystyle
    \frac{1}{\pi_{j,a}^{(m)}
    \left(\be_i^{(m)}\right)^{1/p}}$
    to $\widehat z_{i,r}^{(m)}$; retain all previous contributions
    \State Feed $\Delta_p(a)$ to the shared score tracker; process every
    resulting threshold message and complete any boundary poll and broadcast
    before the next query
\EndFor
\State At a query time, set for every $i,m,r$,
$\displaystyle
\widehat q_{i,r}^{(m),(t)}
\gets h\left(\widehat x_{i,r}^{(m)},
\widehat z_{i,r}^{(m),(t)}\right)$
\State For every $i,m$, set
\[
\widetilde q_i^{(m),(t)}
=
\operatorname{median}_{r\in[R]}\widehat q_{i,r}^{(m),(t)},
\qquad
\widetilde M_\alpha^{(m),(t)}=\max_i\widetilde q_i^{(m),(t)}
\]
\State \textbf{Return:}
$\displaystyle
Y_\alpha^{(t)}
\gets
\frac{1}{C_{\text{geo}}}
\prod_{m=1}^3
\left(\widetilde M_\alpha^{(m),(t)}\right)^{\frac{1}{3}}$
\end{algorithmic}
\end{algorithm}

The analysis is essentially the same as the one in \Cref{sec:static_difference_estimator}.
We keep the full analysis for completeness.
We next give the guarantee for endpoint estimates.

\begin{lemma}[Continuous entry-wise endpoint estimates]
\label{lem:continuous_difference_endpoint_variance}
Fix a time $t$, one exponential vector $\be$, one repetition, and one
coordinate $i$.  The endpoint estimates are unbiased and satisfy
\[
\Var\left(\widehat x_i\mid\be\right)
\le\O{\frac{\alpha^2F^p}{\eps}x_i^{2-p}},
\qquad
\Var\left(\widehat z_i^{(t)}\mid\be\right)
\le\O{\alpha^2F^p\left(z_i^{(t)}\right)^{2-p}}.
\]
\end{lemma}

\begin{proof}
Recall that
\[
x_i(j)=\frac{u_i(j)}{\be_i^{1/p}},
\qquad
x_i=\sum_jx_i(j),
\qquad
z_i^{(t)}(j)=\frac{v_i^{(t)}(j)}{\be_i^{1/p}},
\qquad
z_i^{(t)}=\sum_jz_i^{(t)}(j).
\]
Each sampled term is an unbiased inverse-probability estimate of its
endpoint payload.  Thus,
\[
\Ex{\widehat x_i\mid\be}=x_i,
\qquad
\Ex{\widehat z_i^{(t)}\mid\be}=z_i^{(t)}.
\]
Write $\pi_{ij}^0$ for the baseline sampling probability.  Removing saturated
entries and substituting the sampling probability give
\[
\Var\left(\widehat x_i\mid\be\right)
\le
\sum_{j:\,\pi_{ij}^0<1}\frac{x_i(j)^2}{\pi_{ij}^0}
\le
\frac{W^{(t_0)}}{\lambda\eps}\be_i^{1-2/p}
\sum_j u_i(j)^{2-p}.
\]
By \Cref{lem:power_sum} with $q=2-p$,
$\sum_j u_i(j)^{2-p}\le k^{p-1}u_i^{2-p}$.  Moreover,
$\be_i^{1-2/p}u_i^{2-p}=x_i^{2-p}$.  Hence
\[
\Var\left(\widehat x_i\mid\be\right)
\le
\frac{W^{(t_0)}k^{p-1}}{\lambda\eps}x_i^{2-p}
\le\O{\frac{\alpha^2F^p}{\eps}x_i^{2-p}},
\]
where the last inequality uses $W^{(t_0)}\le\eps F^p$ and
$\lambda=\Theta\left(\frac{\eps k^{p-1}}{\alpha^2}\right)$.

For an update created when the local value is $a$, let
$\pi_{j,a}$ be its sampling probability and let $\overline W_{j,a}$ be its
frozen arrival-time scale.  Removing saturated updates, substituting their
sampling probabilities, and using $\overline W_{j,a}\le W^{(t)}$ give
\[
\Var\left(\widehat z_i^{(t)}\mid\be\right)
\le
\frac{1}{\be_i^{2/p}}
\sum_j\sum_{a:\,\pi_{j,a}<1}\frac{1}{\pi_{j,a}}
\le
\frac{W^{(t)}}{\lambda}\be_i^{1-2/p}
\sum_j
\sum_{a=u_i(j)}^{u_i(j)+v_i^{(t)}(j)-1}
\frac{1}{\Delta_p(a)}.
\]
By \textbf{Part 2} of \Cref{lem:inverse_marginal}, the inner sum is
$\O{\left(v_i^{(t)}(j)\right)^{2-p}}$.  Applying
\Cref{lem:power_sum} with $q=2-p$ gives
\[
\sum_j\left(v_i^{(t)}(j)\right)^{2-p}
\le k^{p-1}\left(v_i^{(t)}\right)^{2-p}.
\]
Therefore,
\[
\Var\left(\widehat z_i^{(t)}\mid\be\right)
\le
\O{\frac{W^{(t)}k^{p-1}}{\lambda}
\left(z_i^{(t)}\right)^{2-p}}
\le\O{\alpha^2F^p\left(z_i^{(t)}\right)^{2-p}}.
\]
The last inequality uses $W^{(t)}\le2\eps F^p$ and the definition of
$\lambda$.  This proves both claims.
\end{proof}

Similarly, at a fixed time $t$, define
\[
B_i^{(t)}
=
\underbrace{\frac{q_i^{(t)}}{\eps}}_{\text{prefix error}}
+\underbrace{\left(x_i^p\right)^{p-1}\left(q_i^{(t)}\right)^{2-p}+q_i^{(t)}}_{\text{suffix error}}.
\]
For one exponential copy and repetition, let
\[
\mathcal E_{i,r}^{(t)}
=
\left\{
\left|\widehat q_{i,r}^{(t)}-q_i^{(t)}\right|^2
\le C_p\alpha^2F^p B_i^{(t)}
\right\}.
\]
Let $\mathcal G^{(m),(t)}$ be the event that, for every $i$, a strict majority
of repetitions in exponential copy $m$ satisfy $\mathcal E_{i,r}^{(m),(t)}$, and put
\[
\mathcal G_\star^{(t)}
=\bigcap_{m=1}^3\mathcal G^{(m),(t)}.
\]

\begin{lemma}[Continuous good-event probability]
\label{lem:continuous_difference_good_probability}
For each fixed active time $t$,
\[
\PPr{\left(\mathcal G^{(m),(t)}\right)^c\mid\be^{(m)}}
\le\frac{1}{\poly(n)},
\]
and hence
\[
\PPr{\left(\mathcal G_\star^{(t)}\right)^c\mid
\be^{(1)},\be^{(2)},\be^{(3)}}
\le\frac{1}{\poly(n)}.
\]
\end{lemma}

\begin{proof}
Fix $i,m,t$ and recall
\[
x_i=\frac{u_i}{\left(\be_i^{(m)}\right)^{1/p}},
\qquad
z_i^{(t)}=\frac{v_i^{(t)}}{\left(\be_i^{(m)}\right)^{1/p}},
\qquad
q_i^{(t)}=h\left(x_i,z_i^{(t)}\right).
\]
Put
\[
t_x=\frac{\alpha^2F^p}{\eps},
\qquad
t_z=\alpha^2F^p.
\]
The two bounds in
\Cref{lem:continuous_difference_endpoint_variance} are exactly the endpoint
bounds in \Cref{lem:static_difference_endpoint_variance} after substituting
$\gamma=\eps$.  Therefore the endpoint-localization argument in the proof of
\Cref{lem:static_difference_one_repetition} shows that, conditioned on
$\be^{(m)}$, with probability at least $\frac{7}{8}$,
\[
0\le\widehat x_{i,r}^{(m)}\le16x_i,
\qquad
0\le\widehat z_{i,r}^{(m),(t)}\le16z_i^{(t)},
\]
\[
x_i^p\ge C_p^2t_x
\quad\Longrightarrow\quad
\left\{
\begin{aligned}
\left|\widehat x_{i,r}^{(m)}-x_i\right|^2
&\le C_pt_xx_i^{2-p},\\
\frac{x_i}{2}&\le\widehat x_{i,r}^{(m)}\le2x_i,
\end{aligned}
\right.
\]
and
\[
\left(z_i^{(t)}\right)^p\ge C_p^2t_z
\quad\Longrightarrow\quad
\left\{
\begin{aligned}
\left|\widehat z_{i,r}^{(m),(t)}-z_i^{(t)}\right|^2
&\le C_pt_z\left(z_i^{(t)}\right)^{2-p},\\
\frac{z_i^{(t)}}{2}
&\le\widehat z_{i,r}^{(m),(t)}\le2z_i^{(t)}.
\end{aligned}
\right.
\]
Conditioned on these endpoint guarantees, the baseline-error and
increment-error calculations in the proof of
\Cref{lem:static_difference_one_repetition}, with $\gamma=\eps$, prove
$\mathcal E_{i,r}^{(m),(t)}$.  Hence
\[
\PPr{\mathcal E_{i,r}^{(m),(t)}\mid\be^{(m)}}\ge\frac{7}{8}.
\]
Chernoff's inequality and a union bound over $i$ now give the first claim for
the chosen odd $R=\Theta\left(\log(2nk)\right)$, whose hidden constant is
large enough to obtain the required inverse-polynomial degree.  A union bound
over the three exponential copies gives the second.
\end{proof}

The next statement controls the error conditioned on the good event.
\begin{lemma}[Continuous error conditioned on the good event]
\label{lem:continuous_difference_good_max}
Fix one exponential copy and suppress its copy superscript, so that
$\mathcal G^{(t)}=\mathcal G^{(m),(t)}$.  Define
\[
M^{(t)}=\max_iq_i^{(t)},
\qquad
P=\max_i x_i^p,
\qquad
\widetilde M^{(t)}=\max_i\widetilde q_i^{(t)}.
\]
Conditioned on $\mathcal G^{(t)}$, the following statements hold.
\begin{itemize}
    \item \textbf{Part 1:} For every $i$,
    \[
    \left|\widetilde q_i^{(t)}-q_i^{(t)}\right|^2
    \le C_p\alpha^2F^p B_i^{(t)}.
    \]

    \item \textbf{Part 2:}
    \[
    \left|\widetilde M^{(t)}-M^{(t)}\right|^2
    \le
    \O{\alpha^2F^p\left[
    \frac{M^{(t)}}{\eps}
    +P^{p-1}\left(M^{(t)}\right)^{2-p}
    +M^{(t)}
    \right]}.
    \]
\end{itemize}
\end{lemma}

\begin{proof}
Conditioned on $\mathcal G^{(t)}$, the median argument is identical to
\textbf{Part 1} of \Cref{lem:static_difference_good_max}, and proves
\textbf{Part 1}.  The Lipschitz property of the maximum and
\[
\max_i B_i^{(t)}
\le
\frac{M^{(t)}}{\eps}
+P^{p-1}\left(M^{(t)}\right)^{2-p}
+M^{(t)}
\]
prove \textbf{Part 2}.
\end{proof}

For the three exponential copies, define
\[
M^{(m),(t)}
=\max_i\frac{d_i^{(t)}}{\be_i^{(m)}},
\qquad
Y^{(t)}
=
\frac{1}{C_{\text{geo}}}
\prod_{m=1}^3
\left(M^{(m),(t)}\right)^{\frac{1}{3}}.
\]

\begin{lemma}[Continuous oracle coupling]
\label{lem:continuous_difference_coupling}
At every active time $t$,
\[
\Ex{\left|Y_\alpha^{(t)}-Y^{(t)}\right|^2\mid\calR}
\le\O{\alpha^2F^{2p}}.
\]
\end{lemma}

\begin{proof}
If $D^{(t)}=0$, non-negativity implies $v^{(t)}=0$, every nonlinear score is
zero, and $Y_\alpha^{(t)}=Y^{(t)}=0$.  Hence assume $D^{(t)}>0$.

\paragraph{Conditioned on $\mathcal G_\star^{(t)}$.}
\textbf{Part 2} of
\Cref{lem:continuous_difference_good_max} is the hypothesis used in
the $\mathcal G_\star$ calculation in the proof of
\Cref{lem:static_difference_coupling}, with
\[
\gamma=\eps,
\qquad
D=D^{(t)},
\qquad
M=M^{(t)}.
\]
Consequently,
\[
\Ex{\left.\mathbf 1_{\mathcal G_\star^{(t)}}
\left|Y_\alpha^{(t)}-Y^{(t)}\right|^2\,\right|\,\calR}
\le\O{\alpha^2F^{2p}}.
\]

\paragraph{Conditioned on $\left(\mathcal G_\star^{(t)}\right)^c$ and
$\calR$.}
Conditioned further on all exponential vectors generated in the execution,
$\calR$ is determined, while the sampling variables of this basic instance remain
independent of the other vectors.  Hence
\Cref{lem:continuous_difference_good_probability} gives failure probability
at most $\frac{1}{\poly(n)}$.  Conditioned on $\calR$, the polynomial
stream-length and precision convention implies that every positive sampling
probability is at least $\frac{1}{\poly(n)}$.  There are at most
$\poly(n)$ sampled terms, so the inverse-probability sums satisfy
\[
\widehat x_i,\widehat z_i^{(t)}
\le\poly(n)F.
\]
Consequently,
\[
\widehat q_{i,r}^{(t)}\le\poly(n)F^p,
\qquad
Y_\alpha^{(t)}\le\poly(n)F^p.
\]
Also, $d_i^{(t)}\le D^{(t)}\le\eps F^p$ and
$\be_i\ge\frac{1}{\poly(n)}$ conditioned on $\calR$, and therefore
\[
Y^{(t)}\le\poly(n)F^p.
\]
Thus,
\[
\Ex{\left.\mathbf 1_{\left(\mathcal G_\star^{(t)}\right)^c}
\left|Y_\alpha^{(t)}-Y^{(t)}\right|^2\,\right|\,\calR}
\le
\frac{1}{\poly(n)}\poly(n)F^{2p}
\le\O{\alpha^2F^{2p}},
\]
where the hidden constant in the repetition count is chosen so that the
failure probability has sufficiently large polynomial degree.  Combining the
two conditioned contributions proves the lemma.
\end{proof}

We next calculate the communication cost of \Cref{alg:continuous_difference_oracle}.
\begin{lemma}[Communication of one continuous block]
\label{lem:continuous_difference_communication}
One amplified continuous block \Cref{alg:continuous_difference_oracle} uses
$\tO{k+\frac{k^{p-1}}{\eps}}$ expected communication.
\end{lemma}

\begin{proof}
First consider one exponential copy and one repetition in one score epoch.
In every epoch, \textbf{Part 2} of
\Cref{lem:continuous_score_tracker} gives noncrossing update scores
$s_1,\ldots,s_N$ with
\[
S=\sum_{a=1}^Ns_a\le\O{\overline W}.
\]
The first epoch also contains the baseline scores, whose total is
$W^{(t_0)}=\overline W$.  Thus, after including them among the $s_a$ in the
first epoch, there is an absolute constant $C$ such that
$S\le C\overline W$ in every epoch.

Put $q_a=\frac{s_a}{C\overline W}$ and add one remainder value
$q_0=1-\sum_{a=1}^Nq_a$.  The values $q_0,q_1,\ldots,q_N$ form a probability
distribution, and $\frac{\lambda s_a}{\overline W}=C\lambda q_a$.
Applying \Cref{lem:exp:min:1} and the entropy calculation in the proof of
\Cref{lem:oracle_comm} to this distribution bounds the expected number of
reports in the epoch by $\O{\lambda\log(2N+2)}$.
Here $N\le nk+m$.  The single update crossing the epoch boundary may have
arbitrary score but contributes at most one report per exponential copy and
repetition.
Thus the three exponential copies and $R$ repetitions use $\tO{\lambda}$ sampling
communication per epoch.

By \textbf{Part 4} of \Cref{lem:continuous_difference_mass}, there are only
$\O{\log(2k)}$ epochs.  The block-start notification, exact initial score,
weighted tracker, boundary polls, and broadcasts use $\tO{k}$ communication
in total by \textbf{Part 3} of \Cref{lem:continuous_score_tracker}.  Since
$\lambda=\Theta\left(\frac{k^{p-1}}{\eps}\right)$ and the constant averaging
and high-probability amplification add only polylogarithmic factors, the
claimed bound follows.
\end{proof}

We next present the full guarantee of \Cref{alg:continuous_difference_oracle}.

\begin{theorem}[One-level continuous difference oracle]
\label{thm:continuous_difference_one_level}
For the choice $0<\alpha=\Theta(c\eps)\le\eps$ above and every active time $t$,
one basic copy of
\Cref{alg:continuous_difference_oracle} has the following properties.
\begin{itemize}
    \item \textbf{Part 1:} Under the original, unconditioned exponential distribution,
    the exact estimator satisfies
    \[
    \Ex{Y^{(t)}}=D^{(t)},
    \qquad
    \Ex{\left(Y^{(t)}\right)^2}
    \le\O{\left(D^{(t)}\right)^2}.
    \]

    \item \textbf{Part 2:} Conditioned on $\calR$,
    $\Ex{|Y_\alpha^{(t)}-Y^{(t)}|^2\mid\calR}\le\O{\alpha^2F^{2p}}$.
    Consequently, for $\alpha=\Theta(\eps)$, the conditional bias is
    $\O{\eps F^p}$ and the conditional mean-squared error is
    $\O{\eps^2F^{2p}}$.
\end{itemize}
\end{theorem}

\begin{proof}
Apply \Cref{thm:fp_geometric_mean_est} with $p=1$ to the vector
$\left(d_i^{(t)}\right)_{i\in[n]}$ to prove
\textbf{Part 1}.
\Cref{lem:continuous_difference_coupling} proves the first claim in
\textbf{Part 2}.  Let $\rho=\PPr{\calR^c}$.  As in the proof of
\Cref{thm:static_difference_oracle}, unconditional max-stability and
Cauchy--Schwarz give
\[
\left|\Ex{Y^{(t)}\mid\calR}-D^{(t)}\right|
\le\O{D^{(t)}\sqrt{\rho}}
=o(\alpha F^p).
\]
Combining this with \Cref{lem:continuous_difference_coupling} gives the
conditional bias consequence.  Also, unconditional max-stability gives
\[
\Ex{\left|Y^{(t)}-D^{(t)}\right|^2\mid\calR}
\le
\frac{\Ex{\left|Y^{(t)}-D^{(t)}\right|^2}}
{\PPr{\calR}}
\le\O{\left(D^{(t)}\right)^2}.
\]
Finally,
\[
\begin{aligned}
\Ex{\left|Y_\alpha^{(t)}-D^{(t)}\right|^2\mid\calR}
&\le
2\Ex{\left|Y_\alpha^{(t)}-Y^{(t)}\right|^2\mid\calR}\\
&\quad+2\Ex{\left|Y^{(t)}-D^{(t)}\right|^2\mid\calR}
\le\O{\eps^2F^{2p}}.
\end{aligned}
\]
Here $D^{(t)}\le\eps F^p$ was used in the last line.
\end{proof}


We next present a variation of the above theorem, which treats the constant term more carefully, and hence can be directly applied in the difference-estimator framework.

\begin{theorem}[Continuous difference estimator]
\label{thm:continuous_difference_estimator}
Let $1<p<2$ and $0<\eps\le1$, and let $c$ be a fixed constant satisfying $\frac{1}{c}=\tO{1}$.  
Let an oblivious unit-insertion suffix of length
$m=\poly(n)$ be fixed independently of the block randomness, and suppose
$D^{(t)}\le\eps F^p$ at every queried time.  The amplified continuous oracle
satisfies the following statements.
\begin{itemize}
    \item \textbf{Part 1:} With high probability, simultaneously at every active time $t$,
    $\left|\widehat D^{(t)}-D^{(t)}\right|\le c\eps F^p$.

    \item \textbf{Part 2:} Its expected communication over one continuous block is
    $\tO{k+\frac{k^{p-1}}{\eps}}$.
\end{itemize}
Thus this is an $(\eps,c\eps)$-continuous difference estimator for $F_p$.
\end{theorem}

\begin{proof}
Conditioned on the fixed suffix and $\calR$, the shared tracker is
deterministic, and the groups remain independent because $\calR$ factors over
the independently generated exponential vectors.

Fix a time $t$.  \textbf{Part 2} of
\Cref{thm:continuous_difference_one_level} gives squared error
$\O{\eps^2F^{2p}}$ for one basic copy and bias at most
$\frac{c\eps F^p}{4}$ by the choice of $\alpha$.  Averaging
$\Theta\left(c^{-2}\right)$ copies and applying Chebyshev's inequality gives
error at most $c\eps F^p$ with probability at least $\frac{3}{4}$.
The $\Theta\left(c^{-2}\right)$ copies only incur a $\tO{1}$ multiplicative overhead to the communication.
The median of $\Theta\left(\log\left(2n(m+1)\right)\right)$ groups reduces the failure
probability below $\frac{1}{\poly(n(m+1))}$.  A union bound over the at most
$m$ post-update query times proves \textbf{Part 1}.
Adding $\PPr{\calR^c}\le\frac{1}{\poly(n)}$ preserves the claimed
unconditional high-probability guarantee.
\Cref{lem:continuous_difference_communication} proves \textbf{Part 2}.
\end{proof}

\subsection{Adversarial Robustness via the Difference Estimator Framework}
\label{sec:robust_algorithm}

In this section, we combine the above subroutines with the difference-estimator framework to achieve an adversarially robust algorithm.
It remains to provide the double detector, which is based on our distributed monitoring algorithm in \Cref{sec:continuous}.

\begin{lemma}[Double detector for $F_p$]
\label{lem:fp_double_detector}
For $1<p<2$ and $0<\eta<1$, there is an $\eta$-double detector for $F_p$ with
expected communication $\tO{k+\frac{k^{p-1}}{\eta^2}}$.
\end{lemma}

\begin{proof}
Note that taking the $p$-th power of the estimate in \Cref{thm:main_continuous} with constant accuracy would give a constant-factor estimate of the $F_p$ moment.
So for the double detector, we run a fresh copy of
\Cref{thm:main_continuous} with a sufficiently small constant accuracy
$\xi>0$ and raise its output to the power of $p$.
We keep this estimate internal and flag when it first crosses
the next power of two.  Suppose the triggering unit update increases one
global coordinate from $x$ to $x+1$.  Then
\[
F_p^{(t)}-F_p^{(t-1)}
=\left(x+1\right)^p-x^p
\le p\left(x+1\right)^{p-1}
\le p\left(F_p^{(t)}\right)^{1-1/p}.
\]
Above a constant threshold depending only on $p$ and $\xi$, this increment is
at most $\xi F_p^{(t)}$; the finitely many smaller values are tracked exactly.
Conditioned on the success of the hidden tracker, if its first crossing of
$2^a$ occurs at time $t$, then
\[
\frac{2^a}{1+\xi}
\le F_p^{(t)}
\le\frac{2^a}{\left(1-\xi\right)^2}.
\]
For sufficiently small constant $\xi$, this interval is contained in
$[0.99\cdot2^a,1.01\cdot2^a]$.

At a flag, freeze the current vector and run a fresh copy of the static
protocol from \Cref{thm:main_static} with accuracy $\frac{\eta}{2p}$ and raise its output to the $p$-th power, which gives a $(1+\eta)$-estimation of the $F_p$.  
Taking the median
of $\Theta(\log n)$ independent copies makes its estimate correct with high
probability.  Retire the hidden tracker at this flag and initialize a fresh,
independent tracker from the frozen vector for the next factor-two round.
The stream has only $\O{\log n}$ relevant powers of two under
the polynomial-precision convention, so a union bound gives the detector
guarantee.  All restarted constant-accuracy trackers together cost
$\tO{k+k^{p-1}}$, and all polylogarithmically many frozen estimates together cost
$\tO{k+\frac{k^{p-1}}{\eta^2}}$.  This proves the claimed bound.
\end{proof}

Finally, we present the formal guarantee of our adversarially robust algorithm.
\begin{theorem}[Adversarially robust distributed $F_p$ monitoring]
\label{thm:robust_fp}
Let $1<p<2$, let $0<\eps<1$, and let an insertion-only distributed stream of
length $m=\poly(n)$ be chosen by an adaptive adversary.  There is a protocol
that, with high probability, maintains a $(1+\eps)$-approximation to the
global $F_p$-moment at every time.  Its expected communication is
$\tO{\frac{k}{\eps}+\frac{k^{p-1}}{\eps^2}}$.
\end{theorem}

\begin{proof}
\medskip\noindent\textbf{The three framework primitives.}
It suffices to consider $\eps\le\frac{1}{2}$, since for larger $\eps$ we may
run the protocol with accuracy $\frac{1}{2}$.
For every parameter $\eta=\Theta\left(\frac{\varepsilon}{\log(1/\varepsilon)}\right)$, by \Cref{thm:continuous_difference_estimator} with $c=\frac{\eta}{\eps}$, we
have an $(\eps,\eta)$-continuous difference estimator with expected
communication
\[
\tO{k+\frac{k^{p-1}}{\eta}}
=\frac{1}{\eta}\,\tO{k^{p-1}}+\tO{k}.
\]
By \Cref{thm:static_difference_bias_reduction}, for every $\eta\le\gamma$ with
$\gamma$ bounded by a fixed absolute constant, we have a
$(\gamma,\eta)$-static difference estimator with expected communication
\[
\tO{k+\frac{\gamma k^{p-1}}{\eta^2}}
=\frac{\gamma}{\eta^2}\,\tO{k^{p-1}}+\tO{k}.
\]
Finally, \Cref{lem:fp_double_detector} gives an $\eta$-double detector with
expected communication
\[
\tO{k+\frac{k^{p-1}}{\eta^2}}
=\frac{1}{\eta^2}\,\tO{k^{p-1}}+\tO{k}.
\]

\medskip\noindent\textbf{Freshness and validity of the block promises.}
For completeness, we verify that the oblivious guarantees of the difference estimators can be used at the adaptive stopping times of the framework.
Fix a deterministic adaptive adversary and condition on the output transcript
observed by the adversary and on all randomness other than the fresh seed of a
new continuous instance.  Continue the interaction counterfactually while
never revealing that instance.  This defines a complete suffix independent of
its seed.  The actual and counterfactual streams agree through the first time
the instance is revealed and retired.  Therefore the oblivious,
simultaneous-in-time guarantee of
\Cref{thm:continuous_difference_estimator} applies at every query time through
that stopping time.
The same hidden-seed argument applies to the tracker inside the double
detector.
For a static interval, both endpoints are frozen before its fresh randomness
is generated.

Conditioned on the success of the already queried subroutines, the stopping
argument in \cite[Lemma~3.7]{Lin0W0Z26} retires every level-$r$ interval while
its increment is at most an absolute constant times
$\gamma_r F_p\left(u_{\mathrm{round}}\right)$.  The prefix of the interval
contains the round prefix, so monotonicity gives
\[
F_p\left(u_{\mathrm{interval}}\right)
\ge F_p\left(u_{\mathrm{round}}\right).
\]
We therefore obtain the first promise by invoking the estimator with a
constant multiple of $\gamma_r$ as its granularity.  This parameter remains
$\O{1}$ by the round decomposition.  Moreover, for non-negative vectors and
$p>1$,
\[
F_p(v)\le F_p(u+v)-F_p(u),
\]
so the second promise in \Cref{def:robust_difference_estimator} follows from
the first.  The transition test is processed before an old estimator is used
at the next public query.  Thus every subroutine is queried only while both
difference-estimator promises hold.

\medskip\noindent\textbf{Applying the framework.}
For insertion-only $F_p$, the factor-two flip number is $\O{\log n}$ under
the polynomial-precision convention.  Up to polylogarithmic factors, the
three primitives above instantiate \Cref{thm:robust_difference_framework} with
\[
G_1=H_1=k^{p-1},
\qquad
G_2=H_2=k.
\]
The double-detector part of the framework costs
$\tO{k+\frac{k^{p-1}}{\eps^2}}$; the continuous and static difference estimators
cost $\tO{\frac{k}{\eps}+\frac{k^{p-1}}{\eps^2}}$; and the freeze-time
notifications cost $\tO{\frac{k}{\eps}}$.  Substituting these bounds into
\Cref{thm:robust_difference_framework} gives
\[
\tO{\frac{k}{\eps}+\frac{k^{p-1}}{\eps^2}}
\]
expected communication.  The framework's fresh-randomness argument and a
union bound over all its subroutines give the stated high-probability accuracy
against the adaptive adversary.
\end{proof}

\section*{Disclosure of AI Usage}

The authors used GPT 5.6-Sol during the development of the bias-reduction framework of \Cref{sec:static}, where it contributed to exploring the possible constructions, and during the development of the difference-estimator construction of \Cref{sec:rob}, where it was used to check candidate arguments and to identify errors in intermediate versions.
All definitions, theorem statements, and proofs in this paper were subsequently rewritten and verified by the authors, who take full responsibility for the correctness of the results and for the content of the paper.

\def\shortbib{0}
\bibliographystyle{alpha}
\bibliography{references}

\newpage
\appendix

\section{A Base-Level Lower Bound for Difference Estimators}
\label{app:base_difference_lower_bound}

In this appendix, we show that the additive $k$ term in our difference estimator cannot be removed, even at the bottom granularity used by the difference-estimator framework.
We construct the hard instance based on the $\mathsf{UniqueOR}_k$ problem.
In $\mathsf{UniqueOR}_k$, server $j$ receives a bit $b_j$, with the promise
that $\sum_jb_j\in\{0,1\}$, and the coordinator must distinguish the two
cases.

\begin{lemma}[Unique-OR]
\label{lem:unique_or_lower_bound}
Every randomized coordinator protocol that solves $\mathsf{UniqueOR}_k$ with
probability at least $\frac{2}{3}$ uses $\Omega(k)$ expected bits on some
promised input.
\end{lemma}

\begin{proof}
By Yao's principle, it suffices to consider a deterministic protocol under
the distribution that assigns probability $\frac{1}{2}$ to $0^k$ and
probability $\frac{1}{2k}$ to each unit vector.  Any protocol with
distributional error at most $\frac{1}{3}$ must output zero on $0^k$;
otherwise this input alone contributes error $\frac{1}{2}$.

Let $J$ be the set of indices $j$ for which the protocol outputs one on the
unit vector having its one in position $j$.  The error contributed by the
unit vectors is $\frac{k-|J|}{2k}$, and hence $|J|\ge\frac{k}{3}$.  For every
$j\in J$, the transcript on that unit vector must differ from the transcript
on $0^k$.  Since all inputs except that of server $j$ are identical, the
first difference must involve the channel of server $j$.  Thus the transcript
on $0^k$ communicates with every server in $J$.  In the self-delimiting
coordinator model, this costs at least one bit per such server.  The cost on
$0^k$ is therefore at least $\frac{k}{3}$, and the expected cost under the
above distribution is at least $\frac{k}{6}$.  Yao's principle proves the
claim.
\end{proof}

We use the notation from \Cref{def:robust_difference_estimator}: a static
$(\gamma,\eta)$-difference estimator approximates
$D=F_p(u+v)-F_p(u)$ to additive error $\eta F_p(u)$, under the promises
$D\le\gamma F_p(u)$ and $F_p(v)\le\gamma F_p(u)$.

\begin{theorem}[Communication at the bottom granularity]
\label{thm:base_difference_lower_bound}
Fix $p>1$ and $0<\eps\le\frac{1}{4}$, and put
$\eta=\frac{\eps}{10}$.  Every randomized static
$(\eps,\eta)$-difference estimator for $F_p$ that succeeds with probability
at least $\frac{2}{3}$ has worst-case expected communication $\Omega(k)$.
This holds already for a universe of size one.
\end{theorem}

\begin{proof}
We reduce $\mathsf{UniqueOR}_k$.  There is one coordinate.  Give server $1$
the prefix value $u_1(1)=1$, give every other server prefix value zero, and
write $F_p(u)=1$.  Define
\[
\delta=\left(1+4\eta\right)^{1/p}-1,
\qquad
v_1(j)=b_j\delta.
\]
Under the unique-OR promise, the global suffix is either zero or $\delta$.
Consequently,
\[
D=F_p(u+v)-F_p(u)
=\begin{cases}
0,&\sum_jb_j=0,\\
4\eta F_p(u),&\sum_jb_j=1.
\end{cases}
\]
Both inputs satisfy the difference-estimator promises.  Indeed,
$4\eta F_p(u)\le\eps F_p(u)$, and concavity of $x^{1/p}$ gives
\[
F_p(v)=\delta^pF_p(u)
\le\left(4\eta\right)^pF_p(u)
\le\eps F_p(u).
\]
If the estimator succeeds, its output has magnitude at most
$\eta F_p(u)$ in the zero case and is at least $3\eta F_p(u)$ in the
unique-one case.  Comparing the output with $2\eta F_p(u)$ therefore solves
$\mathsf{UniqueOR}_k$ with the same success probability.  The claim follows
from \Cref{lem:unique_or_lower_bound}.
\end{proof}

As we mentioned in \Cref{sec:robust_technical_overview}, the difference-estimator framework of \cite{WoodruffZ21b,Lin0W0Z26} creates
$\Theta(1/\eps)$ bottom-level instances in a factor-two round and treats them
as separate black-box estimators.  \Cref{thm:base_difference_lower_bound}
shows that the additive term $G_2=k$ charged to each such instance is
necessary.  Hence the $\tO{k/\eps}$ term in our robust upper bound is tight
for this black-box implementation of the framework.  Together with the
standard non-robust lower bound for $F_p$ monitoring
\cite{WoodruffZ12}, this accounts for both terms in
$\tO{k/\eps+k^{p-1}/\eps^2}$ up to logarithmic factors.

This is not a general $\Omega(k/\eps)$ lower bound for adversarially robust monitoring.  
A protocol based on the difference-estimator framework could share state among different blocks, or avoid separately instantiated difference estimators.
However, we believe an entirely new idea or framework is needed to bypass this obstacle, and hence it is an important future direction.

\section{A Max-Stable Streaming Estimator via Telescoping for \texorpdfstring{$p>2$}{p greater than 2}}
\label{app:streaming_bias_reduction}

In this appendix, we give a second application of our bias-reduction framework, in the classical turnstile streaming model, where the frequency vector is defined by a stream consisting of $m$ updates $(i,\Delta)$ over $[n]$, either addition or deletion, and our objective is to minimize the space usage.
Our aim is to illustrate that the framework is not specific to the distributed setting, and that it applies whenever a cheap constant-accuracy estimator is available but its high-accuracy version is expensive.

The starting point is the max-stable sketch of \cite{Andoni17}, which scales each coordinate by an inverse exponential variable and estimates the resulting $L_\infty$ norm, thereby embedding $L_p$ into $L_\infty$ for $p>2$.
This construction is stated for constant approximation, where its dimension $\O{n^{1-2/p}\log n}$ is optimal for linear sketches \cite{AndoniNPW13}.
The natural way to obtain a $(1+\eps)$-approximation from it is to average $\Theta\left(\frac{1}{\eps^2}\right)$ independent copies of the geometric mean estimator, and to recover each scaled maximum by \textsc{CountSketch}.
This is precisely the situation described in \Cref{sec:static_technical_overview}: the point estimates of \textsc{CountSketch} have error decaying as $\frac{1}{\sqrt B}$ in the number $B$ of buckets, so a coarse sketch may introduce a large bias due to mis-classification of the first max, while running all copies at $\eps$ accuracy costs $\eps^{-4}$ space.
Coupling the levels on shared exponential scalings and telescoping over the accuracy of \textsc{CountSketch} removes this bias and recovers an $\eps^{-2}$ dependence, up to logarithmic factors.

Concretely, we obtain a one-pass turnstile algorithm using $\O{n^{1-2/p}\eps^{-2}\log^2 n\log^2\frac{1}{\eps}}$ bits of space, which is optimal in both $n$ and $\eps$ and is within a $\log n\log^2\frac1\eps$ factor of the lower bound of \cite{li2013tight}.
We do not claim an improvement over the best known bounds, since the specialized polynomial estimator of \cite{Ganguly15} achieves better logarithmic factors.
What we find notable is that this bound is obtained from the max-stable estimator and \textsc{CountSketch} alone, without invoking the complicated polynomial moment estimator, which suggests that our bias-reduction framework is useful more broadly as a way of turning simple constant-accuracy randomized estimators into high-accuracy ones, without paying for high precision on every repetition.
We illustrate the comparison in \Cref{fig:streaming_countsketch_comparison}
.

\begin{figure}[!ht]
\centering
\small
\renewcommand{\arraystretch}{1.45}
\resizebox{\textwidth}{!}{%
\begin{tabular}{|c|c|c|c|}
\hline
\textbf{Range} & \textbf{LB} & \textbf{Prior UB} &
\textbf{Our max-stable telescoping UB} \\
\hline
$p>2$
& $\Omega(n^{1-2/p}\eps^{-2}\log n)$ \cite{li2013tight}
& $\O{n^{1-2/p}(\eps^{-2}\log n+\eps^{-4/p}\log^2n)}$
  \cite{Ganguly15}
& $\O{n^{1-2/p}\eps^{-2}\log^2n\log^2(1/\eps)}$ \\
\hline
\end{tabular}}
\caption{Comparison of one-pass turnstile space bounds.  We assume
$m,|\Delta|,1/\eps=\poly(n)$ and constant success probability.  UB and LB
denote upper and lower bounds, respectively.}
\label{fig:streaming_countsketch_comparison}
\end{figure}

\subsection{The \texorpdfstring{\textsc{CountSketch}}{CountSketch} level oracle}
For an exponential vector $\be\sim\operatorname{Exp}(1)^n$, define
\[
z_i=\frac{f_i}{\be_i^{1/p}},
\qquad
X=\|z\|_\infty.
\]
For three independent copies, let
\[
Y=\prod_{a=1}^3X_a^{1/3}.
\]
By \Cref{lem:max_stability},
\[
\Ex{Y}=C_{\text{root}}F,
\qquad
\Ex{\left(Y\right)^2}
=\Gamma\left(1-\frac{2}{3p}\right)^3F^2
=\O{F^2}.
\]

We first recall the standard residual-error guarantee of \textsc{CountSketch}
\cite{CharikarCFC02}.  For a vector $x$, let
$\operatorname{tail}_B(x)$ be the vector obtained after setting its $B$
largest coordinates in magnitude to zero.

\begin{lemma}[\textsc{CountSketch} maximum]
\label{lem:streaming_countsketch_max}
For any $x\in\mathbb R^n$ and integer $B\ge1$, \textsc{CountSketch} with
$\O{B}$ buckets and $\O{\log n}$ rows returns point estimates
$\widehat x_i$ such that, with probability at least
$1-1/\poly(n)$,
\[
\max_i\left|\widehat x_i-x_i\right|^2
\le\frac{\O{1}}{B}\left\|\operatorname{tail}_B(x)\right\|_2^2.
\]
Consequently, if $\widetilde X=\max_i|\widehat x_i|$, then the same
right-hand side bounds $|\widetilde X-\|x\|_\infty|^2$.  The sketch uses
$\O{B\log^2n}$ bits under the polynomial-precision convention.
\end{lemma}

Implementing \textsc{CountSketch} on the scaled vector gives the following result.
\begin{lemma}[Scaled-tail moments]
\label{lem:streaming_scaled_tail}
Let $z_i=f_i/\be_i^{1/p}$ and $X=\|z\|_\infty$.  Under the original,
unconditioned exponential distribution,
\[
\Ex{\|z\|_2^2X^{-4/3}}
\le\O{n^{1-2/p}F^{2/3}}.
\]
The bound remains valid, up to a constant factor, conditioned on $\calR$
from \Cref{rem:exp:tail}.
\end{lemma}

\begin{proof}
We may assume $F>0$.  Put
$w_i=|f_i|^p/F^p$ and $r_i=\be_i/w_i$, ignoring coordinates with $w_i=0$.
Then the $r_i$ are independent exponential clocks with respective rates
$w_i$, whose rates sum to one.  If $T=\min_i r_i$, then
\[
|z_i|=Fr_i^{-1/p},
\qquad
X=FT^{-1/p},
\qquad
T\sim\operatorname{Exp}(1).
\]

Put $q=2/p<1$ and $a=4/(3p)$.  Conditioned on $T$ and on the
winning clock, each remaining clock has the form $T+S_i$, where
$S_i\sim\operatorname{Exp}(w_i)$ is independent of $T$.  The winning term
has expectation $\Ex{T^{a-q}}=\Gamma(1-2/(3p))$.  For every other term,
\[
\Ex{T^a(T+S_i)^{-q}}
\le\Ex{T^a}\Ex{S_i^{-q}}
=\Gamma(1+a)\Gamma(1-q)w_i^q.
\]
Since $\sum_iw_i^q\le n^{1-q}$, we obtain
\[
\Ex{\|z\|_2^2X^{-4/3}}
\le\O{F^{2/3}\left(1+\sum_iw_i^{2/p}\right)}
\le\O{n^{1-2/p}F^{2/3}}.
\]
Finally, the random variable being averaged is non-negative and
$\PPr{\calR}=1-o(1)$.  Dividing its unconditional expectation by
$\PPr{\calR}$ proves the conditional statement.
\end{proof}

\begin{algorithm}[!ht]
\caption{Max-stable \textsc{CountSketch} level oracle}
\label{alg:streaming_countsketch_oracle}
\begin{algorithmic}[1]
\State \textbf{Input:} Vector $f$ induced by a turnstile stream and an accuracy
$\alpha\in(0,1/4]$
\State \textbf{Output:} Estimate $Y_\alpha$ of $Y$
\State Set $B\gets\Theta(n^{1-2/p}\alpha^{-2})$
\State Generate three independent exponential vectors
$\be^{(a)}\sim\operatorname{Exp}(1)^n$
\For{$a\in\{1,2,3\}$}
    \State Maintain a \textsc{CountSketch} with $\Theta(B)$ buckets and
    $\Theta(\log n)$ rows
    \State For update $(i,\Delta)$, add
    $\Delta/\left(\be_i^{(a)}\right)^{1/p}$ to coordinate $i$ of the sketch
    \State At query time, form all point estimates
    $\widehat z_i^{(a)}$ and set
    $\widetilde X_a\gets\max_i|\widehat z_i^{(a)}|$
\EndFor
\State \textbf{Return:}
$\displaystyle Y_\alpha\gets\prod_{a=1}^3\widetilde X_a^{1/3}$
\end{algorithmic}
\end{algorithm}

We next show that a similar approximate-max guarantee is achieved by exponential scaling and \textsc{CountSketch} in \Cref{alg:streaming_countsketch_oracle}.

\begin{theorem}[Max-stable level oracle]
\label{thm:streaming_countsketch_oracle}
Conditioned on $\calR$, \Cref{alg:streaming_countsketch_oracle} satisfies
\[
\Ex{|Y_\alpha-Y|^2\mid\calR}\le\O{\alpha^2F^2}.
\]
It uses $\O{n^{1-2/p}\alpha^{-2}\log^2n}$ bits.
\end{theorem}

\begin{proof}
Consider one exponential family and abbreviate
$\widetilde U=\widetilde X^{1/3}$.  Conditioned on the \textsc{CountSketch} event in
\Cref{lem:streaming_countsketch_max},
\[
|\widetilde U-X^{1/3}|^2
\le\frac{|\widetilde X-X|^2}{X^{4/3}}
\le\frac{\O{1}}{B}
\|z\|_2^2X^{-4/3}.
\]
By \Cref{lem:streaming_scaled_tail} and
$B=\Theta(n^{1-2/p}\alpha^{-2})$,
\[
\Ex{|\widetilde U-X^{1/3}|^2\mid\calR}
\le\O{\frac{n^{1-2/p}}{B}F^{2/3}}
\le\O{\alpha^2F^{2/3}}.
\]

Conditioned on $\calR$, all scaled values and counters are polynomially
bounded.  Thus the $1/\poly(n)$ \textsc{CountSketch} failure contribution is
negligible after choosing the hidden constant in the number of rows
sufficiently large.  Moreover,
\[
\Ex{\widetilde U^2\mid\calR}
\le\O{\Ex{X^{2/3}\mid\calR}+\alpha^2F^{2/3}}
\le\O{F^{2/3}}.
\]

Write $a_j=\widetilde X_j^{1/3}$ and $b_j=X_j^{1/3}$.  Changing the three
factors one at a time gives
\[
a_1a_2a_3-b_1b_2b_3
=(a_1-b_1)a_2a_3+b_1(a_2-b_2)a_3+b_1b_2(a_3-b_3).
\]
Conditioned on $\calR$, the three families remain independent.  The preceding
one-family estimates and $|x+y+z|^2\le3(x^2+y^2+z^2)$ therefore give
$\Ex{|Y_\alpha-Y|^2\mid\calR}\le\O{\alpha^2F^2}$.
Finally, \textsc{CountSketch} stores $\O{B\log n}$ counters, each using
$\O{\log n}$ bits, which proves the space bound.
\end{proof}

\subsection{Bias Reduction via Telescoping}

Given the approximate-max oracle in the previous section, we are able to use our bias-reduction framework to obtain a space-efficient algorithm.

\begin{algorithm}[!ht]
\caption{One-pass algorithm for bias reduction via telescoping}
\label{alg:streaming_maxstable_bias_reduction}
\begin{algorithmic}[1]
\State \textbf{Input:} Vector $f$ induced by a turnstile stream and an accuracy
$\eps\in(0,1/4]$
\State \textbf{Output:} Estimate $\widehat F_p$ of the $F_p$ moment
\State Define accuracy levels $\alpha_\ell=2^{-\ell-3}$, and let $L$ be minimal such that
$\alpha_L\le c_p\eps$, for a sufficiently small constant $c_p>0$.  Put $N_0=\left\lceil\frac{C_p}{\eps^2}\right\rceil$ and $N_\ell=\left\lceil
\frac{C_pL\alpha_{\ell-1}^2}{\eps^2}
\right\rceil\quad(\ell\ge1)$,
where $C_p>0$ is a sufficiently large constant.
\State Maintain $N_0$ independent level-$0$ oracles
\For{$\ell\in[L]$}
    \State Maintain $N_\ell$ independent fine--coarse pairs at accuracies
    $\alpha_\ell$ and $\alpha_{\ell-1}$
    \State Within each pair, use the same three exponential vectors for the
    fine and coarse oracles
\EndFor
\State Process every stream update in all maintained \textsc{CountSketches}
\State At query time, let the base outputs be $Y_{\alpha_0}^{(r)}$ and set
$\Delta_\ell^{(r)}=Y_{\alpha_\ell}^{(r)}-
Y_{\alpha_{\ell-1}}^{(r)}$
\State Put
$\displaystyle \widehat\mu=\frac{1}{N_0}\sum_{r=1}^{N_0}
Y_{\alpha_0}^{(r)}+\sum_{\ell=1}^L\frac{1}{N_\ell}
\sum_{r=1}^{N_\ell}\Delta_\ell^{(r)}$
\State \textbf{Return:}
$\displaystyle \widehat F_p=
\left(\max\left\{0,\frac{\widehat\mu}{C_{\text{root}}}\right\}\right)^p$
\end{algorithmic}
\end{algorithm}

\begin{theorem}[Streaming consequence]
\label{thm:streaming_countsketch_results}
For fixed $p>2$ and $n^{-1/p}\le\eps<1/2$, there is a one-pass turnstile
algorithm that returns a $(1\pm\eps)$-approximation to $F_p$ with constant
probability and uses
$\O{n^{1-2/p}\eps^{-2}\log^2n\log^2(1/\eps)}$ bits.
\end{theorem}

\begin{proof}
We condition throughout on $\calR$.  Because $\calR$ factors over the
independently generated exponential triples, the samples used by
\Cref{alg:streaming_maxstable_bias_reduction} remain independent after
conditioning.  The correction means telescope, and hence
\[
\Ex{\widehat\mu\mid\calR}
=\Ex{Y_{\alpha_0}\mid\calR}
+\sum_{\ell=1}^L\Ex{Y_{\alpha_\ell}-Y_{\alpha_{\ell-1}}\mid\calR}
=\Ex{Y_{\alpha_L}\mid\calR}.
\]
By \Cref{thm:streaming_countsketch_oracle} and Cauchy--Schwarz,
\[
\left|\Ex{Y_{\alpha_L}-Y\mid\calR}\right|
\le\O{\alpha_LF}\le\frac{\eps F}{20}.
\]
As in the proofs in Sections~\ref{sec:static} and~\ref{sec:continuous},
unconditional max-stability and \Cref{rem:exp:tail} imply
$|\Ex{Y\mid\calR}-C_{\text{root}}F|=o(\eps F)$.  Thus
$|\Ex{\widehat\mu\mid\calR}-C_{\text{root}}F|\le\eps F/10$.

Within every fine--coarse pair, both endpoints use the same $Y$.
Therefore, for $\ell\ge1$,
\[
\Ex{|\Delta_\ell|^2\mid\calR}
\le2\Ex{|Y_{\alpha_\ell}-Y|^2\mid\calR}
+2\Ex{|Y_{\alpha_{\ell-1}}-Y|^2\mid\calR}
\le\O{\alpha_{\ell-1}^2F^2}.
\]
The level-oracle guarantee and max-stability also give
$\Ex{Y_{\alpha_0}^2\mid\calR}=\O{F^2}$.  Independence across samples and
the chosen sample counts now imply
\[
\Var(\widehat\mu\mid\calR)
\le\O{\frac{F^2}{N_0}
+\sum_{\ell=1}^L\frac{\alpha_{\ell-1}^2F^2}{N_\ell}}
\le\frac{\eps^2F^2}{100}.
\]

It remains to bound the space.  Since $\alpha_0$ is a constant, the base
level uses
\[
N_0\cdot\O{n^{1-2/p}\alpha_0^{-2}\log^2n}
=\O{n^{1-2/p}\eps^{-2}\log^2n}
\]
bits.  At correction level $\ell$, the fine oracle dominates the coarse
oracle.  The one compulsory pair introduced by the ceiling contributes
\[
\sum_{\ell=1}^L\O{n^{1-2/p}\alpha_\ell^{-2}\log^2n}
=\O{n^{1-2/p}\eps^{-2}\log^2n},
\]
where $\alpha_L=\Theta(\eps)$ and the sum is geometric.  The remaining
pairs contribute
\[
\sum_{\ell=1}^L
\O{\frac{L\alpha_{\ell-1}^2}{\eps^2}
n^{1-2/p}\alpha_\ell^{-2}\log^2n}
=\O{n^{1-2/p}\eps^{-2}L^2\log^2n},
\]
because $\alpha_{\ell-1}=2\alpha_\ell$.  Finally,
$L=\Theta(\log(1/\eps))$, so the total space is
$\O{n^{1-2/p}\eps^{-2}\log^2n\log^2(1/\eps)}$ bits.

Conditioned on $\calR$, Chebyshev's inequality gives an additive
$\O{\eps F}$ estimate of $F$.  Choosing $c_p$ sufficiently small and taking
the $p$-th power gives a $(1\pm\eps)$-approximation to $F_p$.  The event
$\calR^c$ is included in the final failure probability.
\end{proof}

\end{document}